\documentclass[journal,onecolumn,11pt]{IEEEtran}

\usepackage[T1]{fontenc}

\usepackage{amsmath,amssymb,amsthm}
\usepackage{cite}

\usepackage{booktabs}
\usepackage{threeparttable}
\usepackage{graphicx}
\usepackage{siunitx}
\usepackage[hidelinks]{hyperref}
\hypersetup{pdftitle={Sixteen-Point Quantizers of the Standard Gaussian: Symmetric Codes and Certified Bounds},
  pdfauthor={Yutong Gou and Cheng Long}}
\usepackage{url}

\newtheorem{theorem}{Theorem}
\newtheorem{proposition}[theorem]{Proposition}
\newtheorem{lemma}[theorem]{Lemma}
\newtheorem{corollary}[theorem]{Corollary}
\newtheorem{conjecture}{Conjecture}
\theoremstyle{remark}
\newtheorem{observation}{Observation}
\theoremstyle{plain}
\newcommand{\R}{\mathbb{R}}
\newcommand{\E}{\mathbb{E}}
\newcommand{\rtri}{r_\ast}
\newcommand{\Cf}{C^{\mathrm{4D}}}
\newcommand{\Cfp}{C^{\mathrm{4D}}_{+}}
\newcommand{\Ct}{C^{\mathrm{2D}}}
\DeclareMathOperator*{\argmin}{arg\,min}


\newcommand{\AlignRelErr}{1.11\%}
\newcommand{\AlignRelErrPP}{0.81\%}
\newcommand{\AlignRelErrTwo}{5.6\%}
\newcommand{\AlignedBoxes}{2341}
\newcommand{\AlignedMinLower}{0.342040}
\newcommand{\BoundCapDiff}{4\times10^{-5}}
\newcommand{\BoundCapOpt}{0.33558}
\newcommand{\BqPubOne}{0.363380}
\newcommand{\BqPubTwo}{0.107485}
\newcommand{\BqPubTwoGap}{\num{1.1e-04}}
\newcommand{\BqPubTwoGapFinite}{\num{4e-06}}
\newcommand{\CapCertMinutes}{7}
\newcommand{\CapIntervalsFour}{3148}
\newcommand{\CapIntervalsTwo}{19\,588}
\newcommand{\CapKnotsFour}{61}
\newcommand{\CapKnotsTwo}{81}
\newcommand{\CapMeanFour}{1.960115}
\newcommand{\CapMeanTwo}{0.399091}
\newcommand{\CapPrec}{96}
\newcommand{\CapSlack}{\num{1e-05}}
\newcommand{\CapSpacingFour}{0.15}
\newcommand{\CapSpacingTwo}{0.1}
\newcommand{\CapSupFour}{0.0388220}
\newcommand{\CapSupTwo}{0.0116573}
\newcommand{\CapTFour}{13}
\newcommand{\CapTTwo}{12}
\newcommand{\CbDim}{200}
\newcommand{\CbHoldN}{2^{24}}
\newcommand{\CbHoldReps}{16}
\newcommand{\CbMaxIter}{2000}
\newcommand{\CbStarts}{8}
\newcommand{\CbTrain}{2^{22}}
\newcommand{\CertDFour}{0.3415635451}
\newcommand{\CertDTwo}{0.10759830274}
\newcommand{\CertLowerFour}{0.33474}
\newcommand{\CertLowerFourGap}{2.00\%}
\newcommand{\CertLowerTwo}{0.10628}
\newcommand{\CertLowerTwoGap}{1.23\%}
\newcommand{\CertMaxCoreHours}{23}
\newcommand{\CrossGradGapCoin}{\num{4e-9}}
\newcommand{\CrossGradGapOpt}{\num{6e-10}}
\newcommand{\CrossGradMiss}{two}
\newcommand{\CrossPairsAl}{5}
\newcommand{\CrossPairsFam}{12}
\newcommand{\CrossPairsMc}{five}
\newcommand{\CrossZHi}{1.6}
\newcommand{\CrossZLo}{0.5}
\newcommand{\DsixUpper}{0.34156354508676}
\newcommand{\DspecTwoLloyd}{\num{1.1e-06}}
\newcommand{\FamDHi}{0.3415635450868}
\newcommand{\FamDLo}{0.3415635450825}
\newcommand{\FamExcess}{4.2\times10^{-12}}
\newcommand{\FamGammaHi}{1.2080096562}
\newcommand{\FamGammaLo}{1.2080096544}
\newcommand{\FamRhoHi}{1.6978502331}
\newcommand{\FamRhoLo}{1.6978502321}
\newcommand{\FarAmaxHi}{3.95}
\newcommand{\FarAmaxLo}{3.9499}
\newcommand{\FarAminHi}{0.0860935}
\newcommand{\FarAminLo}{0.086}
\newcommand{\FarBmaxHi}{3.85}
\newcommand{\FarBmaxLo}{3.8499}
\newcommand{\FarBminHi}{0.0956594}
\newcommand{\FarBminLo}{0.0956}
\newcommand{\FarCellHi}{5}
\newcommand{\FarCellLo}{0.05}
\newcommand{\FarGamma}{2.633745}
\newcommand{\FarIntervals}{28}
\newcommand{\FarNeedA}{0.4328}
\newcommand{\FarNeedP}{0.7372}
\newcommand{\FarOutAhi}{0.4303}
\newcommand{\FarOutAlo}{0.4122}
\newcommand{\FarOutPhi}{0.7178}
\newcommand{\FarOutPlo}{0.6870}
\newcommand{\FarSupA}{1.896486}
\newcommand{\FarSupP}{2.200921}
\newcommand{\FarU}{0.3415635450912317}
\newcommand{\FarUShort}{0.3415635450912}
\newcommand{\FiniteBasinSixteen}{36.5\%}
\newcommand{\FiniteCompetitorSixteen}{\num{8.7e-04}}
\newcommand{\FiniteEigHi}{0.001941}
\newcommand{\FiniteEigLo}{0.001876}
\newcommand{\FiniteMoveGamma}{\num{6.6e-4}}
\newcommand{\FiniteMoveRho}{\num{7.3e-4}}
\newcommand{\FiniteSearchRuns}{619}
\newcommand{\FixedTwoLloyd}{\num{-3.2e-06}}
\newcommand{\FourHessCube}{8}
\newcommand{\FourHessFacetOrbits}{5}
\newcommand{\FourHessFacetPairs}{78}
\newcommand{\FourHessIntegrals}{672}
\newcommand{\FourHessOrbits}{8}
\newcommand{\FourHessPivot}{\num{2.5e-2}}
\newcommand{\FourHessPrec}{128}
\newcommand{\FourHessRadius}{\num{1.5e-6}}
\newcommand{\FullHessPivot}{\num{9.1e-3}}
\newcommand{\GainOverScalar}{6.0\%}
\newcommand{\GainTwoScalar}{8.4\%}
\newcommand{\GlobalBoxes}{435}
\newcommand{\GlobalInner}{16}
\newcommand{\GlobalMargin}{2.7\times10^{-9}}
\newcommand{\GlobalRootGrid}{8}
\newcommand{\GlobalVertices}{551}
\newcommand{\HessD}{0.341563545085}
\newcommand{\HessEigHi}{0.0297940}
\newcommand{\HessEigLo}{0.0018749}
\newcommand{\HessGamma}{1.208009655}
\newcommand{\HessIdentities}{10^{-15}}
\newcommand{\HessRho}{1.697850233}
\newcommand{\HessRuleDiff}{\num{1e-14}}
\newcommand{\HessZero}{\num{2e-16}}
\newcommand{\KCapKnotsEight}{91}
\newcommand{\KCapKnotsFifteen}{101}
\newcommand{\KCapMeanEight}{5.817391}
\newcommand{\KCapMeanFifteen}{12.813925}
\newcommand{\KCapMinutes}{2}
\newcommand{\KCapSupEight}{0.0681868}
\newcommand{\KCapSupFifteen}{0.0858401}
\newcommand{\KCapTEight}{14}
\newcommand{\KCapTFifteen}{16}
\newcommand{\KCrossD}{0.6024502}
\newcommand{\KCrossRadius}{1.7833671}
\newcommand{\KHessPivotCross}{0.0311}
\newcommand{\KHessPivotSimplex}{0.0415}
\newcommand{\KHessPrec}{128}
\newcommand{\KLowerEight}{0.59080}
\newcommand{\KLowerEightGap}{1.94\%}
\newcommand{\KLowerFifteen}{0.76269}
\newcommand{\KLowerSixteen}{0.77753}
\newcommand{\KLowerSixteenGap}{1.84\%}
\newcommand{\KMaxGap}{2.00\%}
\newcommand{\KRotDimCross}{28}
\newcommand{\KRotDimSimplex}{120}
\newcommand{\KSimplexDSixteen}{0.7920850}
\newcommand{\KSimplexRadius}{1.8239081}
\newcommand{\LloydEightKept}{16}
\newcommand{\LloydEightNear}{255}
\newcommand{\LloydEightRuns}{256}
\newcommand{\LloydEightSe}{\num{4.0e-05}}
\newcommand{\LloydEightSpread}{\num{1.4e-04}}
\newcommand{\LloydEightTest}{0.6024342}
\newcommand{\LloydEightTestExp}{26}
\newcommand{\LloydEightTrainExp}{24}
\newcommand{\LloydFourAlign}{0.74\%}
\newcommand{\LloydFourExcess}{\num{4.12e-06}}
\newcommand{\LloydFourExcessCi}{[3.79,\,4.46]\times10^{-6}}
\newcommand{\LloydTwoExcessCb}{\num{7.20e-07}}
\newcommand{\LloydTwoExcessCbCi}{[6.06,\,8.35]\times10^{-7}}
\newcommand{\LocBoxMargin}{9\times10^{-8}}
\newcommand{\LocCentreOmega}{1.00620397}
\newcommand{\LocCentreOmegaTen}{1.0062039750}
\newcommand{\LocCentreRho}{1.69785022}
\newcommand{\LocCentreRhoTen}{1.6978502237}
\newcommand{\LocDetLower}{0.0407}
\newcommand{\LocRadius}{\num{9e-07}}
\newcommand{\LocRefineRadius}{\num{5e-8}}
\newcommand{\PiCentre}{(1.69785023262,\,1.00620396616)}
\newcommand{\PiDetLo}{0.0192}
\newcommand{\PiHaa}{[0.367334,0.390215]}
\newcommand{\PiHaaLo}{0.367334}
\newcommand{\PiHab}{[0.365747,0.400070]}
\newcommand{\PiHabAbs}{0.400070}
\newcommand{\PiHbb}{[0.488067,0.533421]}
\newcommand{\PiHbbLo}{0.488067}
\newcommand{\PiLamLo}{0.0207}
\newcommand{\PiRadius}{\num{4e-04}}
\newcommand{\PiTrace}{0.923636}
\newcommand{\PlCoverPrec}{64}
\newcommand{\PlCoverSlack}{\num{1.9e-6}}
\newcommand{\PlCoverTFive}{299\,868}
\newcommand{\PlCoverTOneSTwo}{246\,524}
\newcommand{\PlCoverTThreeSOne}{1\,007\,489}
\newcommand{\PlFarF}{0.004586}
\newcommand{\PlFarMargin}{0.0092}
\newcommand{\PlFarMarginThm}{0.009}
\newcommand{\PlInnerBoxes}{32\,768}
\newcommand{\PlInnerInB}{32}
\newcommand{\PlInnerLeaves}{417\,026}
\newcommand{\PlInnerPivot}{\num{4.5e-2}}
\newcommand{\PlInnerSlack}{\num{9.9e-10}}
\newcommand{\PlanarBoxCentre}{-0.8914807758,\ 0.9563480687,\ 2.0030054705,\ 1.4447072160,\ 1.1815106604}
\newcommand{\PlanarBoxRadius}{\num{9.9e-07}}
\newcommand{\PlanarDHi}{0.10759830273802}
\newcommand{\PlanarDLo}{0.10759830273792}
\newcommand{\PlanarEigHi}{0.0826799}
\newcommand{\PlanarEigLo}{0.0037561}
\newcommand{\PlanarEnclDist}{\num{5e-11}}
\newcommand{\PlanarEnclWidth}{\num{2e-12}}
\newcommand{\PlanarFamEigHi}{0.2114}
\newcommand{\PlanarFamEigLo}{0.0301}
\newcommand{\PlanarFamStarts}{24}
\newcommand{\PlanarGap}{2.3\times10^{-14}}
\newcommand{\PlanarKrawczykRadius}{10^{-6}}
\newcommand{\PlanarLossLargeUp}{\num{1.1e-5}}
\newcommand{\PlanarLossOneTwentyEight}{\num{1.0e-05}}
\newcommand{\PlanarLossSixteen}{\num{7.4e-04}}
\newcommand{\PlanarLossSixtyFour}{\num{4.2e-05}}
\newcommand{\PlanarNextA}{0.1085755}
\newcommand{\PlanarNextB}{0.1086058}
\newcommand{\PlanarNextC}{0.1095347}
\newcommand{\PlanarQAngle}{39.28}
\newcommand{\PlanarQNorm}{1.866319}
\newcommand{\PlanarSearchHits}{2172}
\newcommand{\PlanarSearchRuns}{3400}
\newcommand{\PlanarTFive}{0.1267861}
\newcommand{\PlanarTOneSTwo}{0.1078056}
\newcommand{\PlanarU}{0.1075984}
\newcommand{\PlanarUInner}{0.1075983028}
\newcommand{\PpGap}{\num{5.0e-06}}
\newcommand{\PpGapHi}{5.5}
\newcommand{\PpGapLo}{4.4}
\newcommand{\PpNormInner}{1.698}
\newcommand{\PpNormOrigin}{0.0056}
\newcommand{\PpNormOuter}{1.708}
\newcommand{\PpPlanarAlign}{0.25\%}
\newcommand{\PpPlanarGap}{\num{1.3e-06}}
\newcommand{\PpPlanarGrad}{\num{8.7e-05}}
\newcommand{\RDGapEight}{17.0\%}
\newcommand{\RDGapFour}{26.8\%}
\newcommand{\RDGapMax}{41.9\%}
\newcommand{\RDGapMin}{10.7\%}
\newcommand{\RDGapSixteen}{10.7\%}
\newcommand{\RDGapTwo}{41.9\%}
\newcommand{\RadiiLossLarge}{\num{5.2e-10}}
\newcommand{\RadiiLossOneTwentyEight}{\num{2.0e-09}}
\newcommand{\RadiiLossSixteen}{\num{9.1e-08}}
\newcommand{\RadiiRuleDiff}{\num{1.5e-11}}
\newcommand{\RadiiRuleDiffExcess}{\num{4.8e-12}}
\newcommand{\RefRuleChangeCoin}{\num{6.4e-9}}
\newcommand{\RefRuleChangeOpt}{\num{7.4e-10}}
\newcommand{\RqmcDiff}{\num{9.09e-08}}
\newcommand{\RqmcHi}{9.36}
\newcommand{\RqmcLo}{8.82}
\newcommand{\RqmcPoints}{2^{24}}
\newcommand{\RqmcScrambles}{64}
\newcommand{\RslmExcessCb}{\num{1.34e-05}}
\newcommand{\RslmExcessCbCi}{[1.24,\,1.43]\times10^{-5}}
\newcommand{\RslmTwoExcessCb}{\num{4.22e-04}}
\newcommand{\RslmTwoExcessCbCi}{[4.19,\,4.26]\times10^{-4}}
\newcommand{\RslmTwoGapPct}{0.39\%}
\newcommand{\ScalarLossOneTwentyEight}{\num{2.4e-06}}
\newcommand{\ScalarLossSixteen}{\num{1.6e-04}}
\newcommand{\SearchClusters}{244}
\newcommand{\SearchFamilies}{48}
\newcommand{\SearchFollowC}{one}
\newcommand{\SearchFollowFail}{four}
\newcommand{\SearchFollowM}{13}
\newcommand{\SearchFollowRuns}{42}
\newcommand{\SearchHop}{576}
\newcommand{\SearchMinimaRuns}{4929}
\newcommand{\SearchOtherMinExcess}{\num{1.7e-4}}
\newcommand{\SearchOtherPoints}{14}
\newcommand{\SearchOtherRuns}{36}
\newcommand{\SearchPolished}{80}
\newcommand{\SearchRandomFamilies}{eight}
\newcommand{\SearchRandomHits}{2223}
\newcommand{\SearchRandomPerFamily}{400}
\newcommand{\SearchRandomRuns}{3200}
\newcommand{\SearchRestart}{5060}
\newcommand{\SearchRuns}{5636}
\newcommand{\SearchUnpolClusters}{164}
\newcommand{\SearchUnpolMin}{0.3459}
\newcommand{\SearchUnpolRuns}{671}
\newcommand{\TolAligned}{\num{1e-03}}
\newcommand{\TolHess}{\num{1e-05}}
\newcommand{\TolPoint}{\num{1e-10}}
\newcommand{\TolThird}{\num{1e-02}}
\newcommand{\TolVertexHi}{\num{1e-03}}
\newcommand{\TolVertexLo}{\num{5.7e-9}}
\newcommand{\WithinFour}{\num{1.5e-5}}
\newcommand{\WithinFourPct}{0.005\%}

\newcommand{\tablenote}[1]{\begin{tablenotes}[flushleft]\footnotesize\item[] #1\end{tablenotes}}

\title{Sixteen-Point Quantizers of the Standard Gaussian: Symmetric Codes and Certified Bounds}
\author{Yutong~Gou and Cheng~Long\thanks{Y.~Gou and C.~Long are with Nanyang Technological University, Singapore (e-mail: yutong003@e.ntu.edu.sg; c.long@ntu.edu.sg).
Section~\ref{sec:triangle} restates the dual bound and the three-point theorem of the paper~\cite{gou2026threepoint}.}}

\begin{document}
\maketitle

\begin{abstract}
Sixteen-point codebooks are the four-bit codebooks of vector compression.
For the standard Gaussian in dimensions $2$, $4$, $8$ and $16$, the optimal sixteen-point quantizers are not known.
We bound the optimal distortion from both sides.
From above, we give one explicit symmetric code in each dimension.
The two in dimensions $2$ and $4$, named C16\nobreakdash-2D and C16\nobreakdash-4D, are built from equilateral triangles and lie close to published numerical tables.
The other two, in dimensions $8$ and $16$ and named C16\nobreakdash-8D and C16\nobreakdash-16D, are the cross-polytope and the regular simplex.
We prove, in part by validated computation, that each code is the unique optimum among the codebooks of sixteen distinct points with its symmetry, up to orthogonal transformations.
It is also a strict local minimizer among all codebooks, modulo rotations.
From below, we use a dual bound in which each codeword contributes one term that depends only on its norm.
It gives certified lower bounds for every sixteen-point codebook.
Our certified lower bounds show that no sixteen-point codebook can reduce the distortion by more than \KMaxGap{} relative to our code in any of the four dimensions.
For comparison, the classical rate--distortion bound lies about \RDGapMin{} to \RDGapMax{} below the distortion of our codes.

\end{abstract}


\section{Introduction}
\label{sec:intro}

A $K$-point quantizer, or codebook, $C=\{\mathbf c_1,\dots,\mathbf c_K\}\subset\R^p$ maps an input $\mathbf x$ to a nearest codeword $Q_C(\mathbf x)\in\argmin_{\mathbf c\in C}\|\mathbf x-\mathbf c\|^2$, where $\|\cdot\|$ is the Euclidean norm.
The codewords need not be distinct.
For $\mathbf X\sim N(0,I_p)$, we call $\E\|\mathbf X-Q_C(\mathbf X)\|^2$ the \emph{squared error} of $C$.
A codebook is \emph{optimal} if no codebook with the same number of points has a smaller squared error.
Rotations and reflections leave $N(0,I_p)$, and hence the squared error, unchanged.
So an optimal codebook can be unique only up to orthogonal transformations.

We call a codebook a \emph{Lloyd fixed point} if every codeword is the centroid of its Voronoi cell.
In one dimension, if the logarithm of the density is concave, there is a unique Lloyd fixed point with $K$ distinct codewords~\cite{fleischer1964,trushkin1982,kieffer1983}.
The standard Gaussian satisfies this condition because its log-density is $-x^2/2$ plus a constant.
Since every optimal codebook is a Lloyd fixed point~\cite{lloyd1982,max1960,gershogray1992}, this unique fixed point is the optimal $K$-point codebook.
In higher dimensions, a Lloyd fixed point is not necessarily optimal: Gray and Karnin found several locally optimal Gaussian quantizers in two and three dimensions~\cite{graykarnin1982}.
Numerically optimized Gaussian quantizers are tabulated~\cite{pagesprintems2003}, but proofs are rare.
The two-point case is known in every dimension because it reduces to finding the optimal two-point codebook for a one-dimensional standard Gaussian~\cite[Theorem~2]{flury1990}, \cite[Example~4.20]{grafluschgy2000}.
For three points in the plane, an equilateral triangle centered at the origin was the candidate.
Iyengar and Solomon~\cite{iyengar1983} found it as a Lloyd fixed point, as reported by Tarpey~\cite{tarpey1998}, and Flury~\cite{flury1990} found it by numerical minimization.
Tarpey~\cite[Section~5.1]{tarpey1998} conjectured that, in every dimension $p$, the vertices of a regular simplex centered at the origin are the optimal $p+1$ points of $N(0,I_p)$.
The planar case is now a theorem: for every $p\ge2$, the triangle of circumradius $\rtri=3\sqrt3/(2\sqrt{2\pi})$ is the unique optimal three-point codebook of $N(0,I_p)$, up to orthogonal transformations~\cite{gou2026threepoint}.
Beyond these cases, we are not aware of any proof of optimality for the standard Gaussian.

Sixteen-point codebooks arise in vector compression.
Many methods apply a random rotation before quantizing~\cite{gao2024rabitq,ann2026blocksphere}.
After the rotation, a block of a few coordinates of a normalized vector is nearly Gaussian in high dimensions, whatever the data~\cite{ann2026blocksphere}.
Sixteen-point codebooks use four bits.
The fast-scan technique~\cite{andre2015fastscan,andre2021quickeradc} then computes distances to a query from sixteen-entry lookup tables held in processor registers.
On blocks of $p=2$, $4$, $8$ and $16$ coordinates, sixteen-point codebooks give two, one, one half and one quarter of a bit per dimension.
Two recent codecs use numerically optimized sixteen-point tables: BlockQuant~\cite{ann2026blocksphere} for $p=2$, and RSLM~\cite{lenhardt2026rslm} for $p=2$ and $p=4$.
The structure of these tables has not been described.
It is not clear how far they are from optimal, because lower bounds that hold for every codebook of a fixed size are scarce for the Gaussian (Section~\ref{sec:related-gauss}).
This paper asks for the optimal sixteen-point codebooks of $N(0,I_p)$ in these four dimensions.
We give explicit codes and ask how far any codebook can improve on them.
We compare sixteen-point codes by their \emph{distortion}, the squared error divided by the dimension $p$ (Section~\ref{sec:problem}).

For the lower bounds we use a dual bound (Lemma~\ref{lem:dual}), which comes from the proof of the three-point theorem~\cite{gou2026threepoint}.
It bounds the squared error of every $K$-point codebook from below.
Each codeword contributes one term, which depends only on its norm.
The bound holds for every threshold function $\lambda$, which sets a threshold $\lambda(\|\mathbf x\|)$ on the squared distance from each input $\mathbf x$ to the codewords.
For three points, one explicit $\lambda$ makes the bound tight at the triangle~\cite{gou2026threepoint}.
For sixteen points we know no $\lambda$ that makes the bound tight.
Already for four points, no $\lambda$ makes it tight at the regular tetrahedron, and in the plane, for every $\lambda$, the bound that holds for all four-point codebooks at once is smaller than the squared error of the numerically optimal square~\cite[Section~V]{gou2026threepoint}.
With optimized $\lambda$ the bound still gives certified lower bounds for all sixteen-point codebooks, within \KMaxGap{} of our codes in each of the four dimensions.
Their proof uses validated computation~\cite{tucker2011}, that is, interval arithmetic with rigorous error bounds.

The optimal distortion for sixteen points lies in the remaining gap.
We approach it from above, with explicit symmetric codes.
A family of codebooks with a given symmetry has only a few parameters.
A critical point of such a family is a zero of the gradient of its distortion with respect to these parameters.
A form of the principle of symmetric criticality~\cite{palais1979} (Theorem~\ref{thm:symcrit}) shows that, for the families we use, a critical point with distinct codewords is a Lloyd fixed point of the unrestricted problem, the minimization over all codebooks.
We then prove that each of the four codes is optimal within its symmetry class (the codebooks of sixteen distinct points with the symmetry of the code) and locally optimal in the unrestricted problem.
We conjecture that our codes in two and four dimensions, C16\nobreakdash-2D and C16\nobreakdash-4D, are optimal (Conjecture~\ref{conj:global}).

\textbf{Contributions.} Here ``certified'' marks a result whose proof uses validated computation, and ``observed'' marks a numerical result without guarantee (Section~\ref{sec:computer}).
\begin{itemize}
  \item \textbf{Sixteen-point codes.} Section~\ref{sec:construction} gives one code for each of $p=2,4,8,16$.
    For $p=2$ and $p=4$ it gives the structure of codes close to published numerical tables.
    C16\nobreakdash-2D belongs to a five-parameter family with triangular symmetry, and C16\nobreakdash-4D to a two-radius family built from two equilateral triangles and their product.
    After alignment, the tables of Pag\`es and Printems~\cite{pagesprintems2003} lie within \PpPlanarAlign{} of C16\nobreakdash-2D and within \AlignRelErrPP{} of C16\nobreakdash-4D.
    Those of RSLM~\cite{lenhardt2026rslm} lie within \AlignRelErrTwo{} of C16\nobreakdash-2D and within \AlignRelErr{} of C16\nobreakdash-4D.
    These are Frobenius distances relative to the norm of each table (Section~\ref{sec:tables}).
    For $N(0,I_p)$, C16\nobreakdash-2D has \GainTwoScalar{} lower distortion than scalar quantization at two bits per dimension, as does our two-dimensional sixteen-point codebook from Lloyd's algorithm.
    C16\nobreakdash-4D has \GainOverScalar{} lower distortion than scalar quantization at one bit per dimension, as do the other four-dimensional sixteen-point codebooks we compare (Appendix~\ref{sec:experiments}).
    C16\nobreakdash-8D and C16\nobreakdash-16D are the cross-polytope and the regular simplex, each with an explicit radius.
    Both are self-consistent patterns of Tarpey~\cite{tarpey1998}, that is, Lloyd fixed points.
  \item \textbf{Lower bounds for every sixteen-point codebook.} Certified lower bounds (Theorem~\ref{thm:cert-lower}) from the dual bound show that no sixteen-point codebook, whether designed or learned by $k$-means, is more than \CertLowerTwoGap{}, \CertLowerFourGap{}, \KLowerEightGap{} and \KLowerSixteenGap{} below C16\nobreakdash-2D, C16\nobreakdash-4D, C16\nobreakdash-8D and C16\nobreakdash-16D in distortion.
    For comparison, the rate--distortion bound is about \RDGapMin{} to \RDGapMax{} below them.
  \item \textbf{Optimality within the symmetry class.} Each of the four codes is, up to orthogonal transformations, the unique optimal codebook among those of sixteen distinct points with its symmetry (Theorem~\ref{thm:symopt}).
    For C16\nobreakdash-2D and C16\nobreakdash-4D, validated computation certifies that the code attains the global minimum of its family and that the other families with its symmetry are worse.
    For C16\nobreakdash-8D and C16\nobreakdash-16D, a short proof without computation suffices.
  \item \textbf{Local optimality.} All four codes are certified strict local minimizers of the unrestricted problem, modulo rotations (Theorem~\ref{thm:local}).
    Multistart searches with \PlanarSearchRuns{} local optimizations in two dimensions and \SearchRuns{} in four found no better codebook (Observations~\ref{obs:planar} and~\ref{obs:search}).
    A multistart search with \LloydEightRuns{} local optimizations in eight dimensions found no codebook that is better than C16\nobreakdash-8D beyond sampling error (Observation~\ref{obs:search8}).
  \item \textbf{Higher dimensions and equal norms.} C16\nobreakdash-16D, embedded in $\R^p$, remains a strict local minimizer, modulo rotations, for every $p\ge16$ (Corollary~\ref{cor:simplex-allp}), while C16\nobreakdash-8D, embedded in $\R^p$, is a saddle point for every $p\ge9$ (Proposition~\ref{prop:cross-saddle} and Section~\ref{sec:higher}).
    Conditional on a recent preprint~\cite{mulgund2026simplex}, the regular simplex of $K$ points is optimal among codebooks whose codewords have equal norm (Corollary~\ref{cor:mulgund}).
\end{itemize}
Table~\ref{tab:optimality} summarizes the status of the results for each code.

Section~\ref{sec:related} reviews related work, and Section~\ref{sec:problem} fixes the notation, defines the labels of computer-assisted statements and states what the validated computations rely on.
Section~\ref{sec:triangle} restates the dual bound and the three-point theorem of~\cite{gou2026threepoint}, Section~\ref{sec:construction} presents the sixteen-point codes and their relationships to published numerical tables and to a known spherical configuration, and Section~\ref{sec:optimality} analyzes their optimality.
Section~\ref{sec:discussion} discusses the results and the open problems, and concludes.
Appendixes~\ref{app:proofs} and~\ref{app:certified} contain the proofs and the validated computations for sixteen points.
Appendixes~\ref{app:family} and~\ref{app:computation} give the floating-point computations behind the numerical observations, including the protocols of the multistart searches, and the checks of the validated computation.
Appendix~\ref{app:ballinger} relates C16\nobreakdash-4D to a known spherical configuration.
Appendixes~\ref{sec:experiments} and~\ref{app:experiments} compare the distortion of C16\nobreakdash-2D and C16\nobreakdash-4D with that of other codebooks, for the Gaussian source and after a random rotation.
Appendix~\ref{sec:finite-d} measures the loss of using the Gaussian parameters at finite dimensions.

\section{Related Work}
\label{sec:related}

\subsection{Optimal Quantization of the Gaussian}
\label{sec:related-gauss}
For every $K$, the minimum of the distortion over all $K$-point codebooks is attained, so optimal quantizers exist~\cite{grafluschgy2000,pollard1982}.
High-resolution theory describes the limit of many points~\cite{gershogray1992,grafluschgy2000} and does not determine codebooks with few points.
Flury showed that $K$ optimal points and the mean lie in an affine subspace of dimension at most $K-1$~\cite[Theorem~3]{flury1990}, so three optimal points lie in a plane through the mean.
For some other planar distributions, optimal sets of a few points have been derived under symmetry assumptions.
An example is the uniform distribution on an equilateral triangle, where the optimal sets of up to four points are derived for configurations that share a symmetry of the triangle~\cite{dettmann2017triangle}.
For the standard Gaussian, the three-point theorem (Theorem~\ref{thm:triangle}) of~\cite{gou2026threepoint} establishes that a centered equilateral triangle is optimal among all three-point codebooks; its proof assumes no symmetry.

Two restricted versions of the three-point problem are covered by known results.
For $p+1$ codewords of equal norm in $\R^p$, the optimality of the regular simplex is equivalent to the simplex mean width conjecture~\cite{litvak2018simplex,kabluchko2017meanwidth}.
Its three-point case is elementary (among triangles inscribed in a circle, the equilateral one has the largest perimeter).
According to preprints, the four-point case~\cite{sun2020meanwidth,goldsmith2021meanwidth} and the general case~\cite{mulgund2026simplex} hold.
For three cells of equal mass, the optimality of the triangle follows from a theorem of Khot and Naor~\cite{khot2009kernel} on partitions of the plane~\cite[Section~V]{gou2026threepoint}.
Their propeller conjecture extends this theorem to every dimension and every number of cells.
It was proved in $\R^3$~\cite{heilman2013propeller} and, according to recent manuscripts, in every dimension~\cite{openai2026propeller,heilman2026propeller}.
A general codebook need not have codewords of equal norm or cells of equal mass.

Lower bounds that hold for every codebook of a fixed size are scarce for the Gaussian.
A $K$-point codebook conveys at most $\log_2K$ bits, so the rate--distortion bound shows that its distortion is at least $K^{-2/p}$.
Finite-blocklength converses based on sphere covering give bounds on the probability that a code with $K$ codewords exceeds a given distortion~\cite[Theorem~36]{kostina2012fixed}.
The ball packing theorem gives a lower bound for every number of points, but only for uniform distributions~\cite[Theorem~4.16]{grafluschgy2000}.
Fejes T\'oth's sum-of-moments theorem concerns uniform distributions on convex polygons with at most six sides~\cite{gruber2004}.
Convex relaxations of clustering problems come with dual certificates of optimality for finite point sets~\cite{awasthi2015relax,iguchi2017probably}.
The dual bound of Section~\ref{sec:dual} is a lower bound of this kind for a continuous, rotation-invariant source.
Section~\ref{sec:lower} certifies lower bounds from it for sixteen points and compares them with the rate--distortion bound.

\subsection{Computer-Assisted Proofs}
Our computer-assisted proofs rely on validated computation, also called validated numerics~\cite{tucker2011,rump2010}.
Interval arithmetic encloses a function over a box of parameters, and a branch-and-bound search covers a compact parameter set.
Proofs of this kind have settled other extremal problems in discrete geometry, such as the Kepler conjecture on sphere packings~\cite{hales2005} and the five-electron case of Thomson's problem~\cite{schwartz2013}.
The closest precedent is the proof of the propeller conjecture in $\R^3$~\cite{heilman2013propeller}, which reduces a problem on Gaussian partitions to finitely many inequalities and verifies them in interval arithmetic.
According to a recent preprint~\cite{heilman2026propeller}, this case can be proved without computer assistance.
Our computer-assisted proofs for sixteen points follow the pattern of the computer-assisted proof in $\R^3$, with inequalities in a few parameters.
The three-point proof~\cite{gou2026threepoint} needs validated computation only for one-dimensional integrals.

\subsection{Symmetric Quantizers}
Symmetry has been used both to compute Gaussian quantizers and to design them.
Tarpey~\cite{tarpey1998} computed symmetric Lloyd fixed points of bivariate normal distributions with three to seven points.
For $N(0,I_2)$ he also tabulated ring patterns of up to ten points, with one point at the origin and the others equally spaced on a circle.
He used the symmetry to reduce the number of unknowns.
Our symmetric families start from the same idea.
We use a form of the principle of symmetric criticality~\cite{palais1979} for Lloyd fixed points (Theorem~\ref{thm:symcrit}).
We add a classification of the symmetric codebooks and, in two and four dimensions, computer-assisted proofs of the family optimum.

Other planar designs impose circular structure.
Polar quantizers quantize magnitude and phase separately, with a different number of phases per ring~\cite{wilson1980polar}.
Swaszek and Thomas~\cite{swaszek1982circular} derived optimal circularly symmetric quantizers whose codewords lie on rings.
C16\nobreakdash-2D (Section~\ref{sec:planar}) also has an inner and an outer group of points, but it is not circularly symmetric.
It has only the six symmetries of a triangle, and its nine outer points lie at two different radii.
Also in the plane, Fejes T\'oth's sum-of-moments theorem shows that hexagonal partitions attain the optimal mean squared error asymptotically~\cite{gruber2004,newman1982hexagon}.
No analogue is known in three or more dimensions, and we expect a proof of Conjecture~\ref{conj:global} for C16\nobreakdash-4D to need one (Section~\ref{sec:conjecture}).

\subsection{Vector Compression After a Random Rotation}
\label{sec:related-vc}
After a random rotation, the coordinates of any fixed unit vector follow a known distribution.
A quantizer can therefore be designed for that distribution instead of for the data.
Distributed mean estimation used random rotations early~\cite{suresh2017dme}.
DRIVE~\cite{vargaftik2021drive} and EDEN~\cite{vargaftik2022eden} design the quantizer for the distribution of the rotated coordinates and add a scale that makes the estimate unbiased.
Structured transforms such as randomized Hadamard matrices make the rotation fast~\cite{ailon2009fast}.
In approximate nearest-neighbor search, sign random projections~\cite{charikar2002similarity} and Super-Bit locality-sensitive hashing~\cite{ji2012superbit} estimate angles from binarized projections.
Hamming embedding~\cite{jegou2008hamming} combines an inverted file index with binary quantization, a combination later adopted for nearest-neighbor search~\cite{jegou2011pq}.
RaBitQ~\cite{gao2024rabitq} gave, for nearest-neighbor search, a bound on the error of the estimated inner product that holds with high probability for every vector.
Extended RaBitQ~\cite{gao2025extended} adds bits per dimension.
In the quantization of large language models, rotations remove outliers~\cite{ashkboos2024quarot,liu2025spinquant} and make the weights incoherent~\cite{tseng2024quipsharp}.

Methods that rotate first differ in the codebook they apply to the rotated coordinates.
TurboQuant~\cite{zandieh2025turboquant} applies optimal scalar quantizers to the coordinates, and HIGGS~\cite{malinovskii2025higgs} uses numerically optimized Gaussian grids~\cite{pagesprintems2003}.
BlockQuant~\cite{ann2026blocksphere} quantizes blocks of a few coordinates with codebooks designed for the block marginal.
RSLM~\cite{lenhardt2026rslm} uses sixteen-point tables in two and four dimensions.
Section~\ref{sec:tables} compares them with C16\nobreakdash-2D and C16\nobreakdash-4D.
Block quantization after a random rotation is product quantization~\cite{jegou2011pq} with a data-independent rotation and one codebook designed for a known distribution.
The fast-scan technique of the introduction keeps its lookup tables in SIMD (single instruction, multiple data) registers.
It is used by RaBitQ, Bolt~\cite{blalock2017bolt}, ScaNN~\cite{guo2020scann} and Faiss~\cite{douze2026faiss}.

\section{Problem Setup}
\label{sec:problem}

Table~\ref{tab:notation} collects the main symbols.

\begin{table}[t]
\centering
\caption{Main Notation}
\label{tab:notation}
\small
\begin{tabular}{ll}
\toprule
Symbol & Meaning \\
\midrule
$p$, $K$, $D$ & dimension of the source; number of codewords; dimension of the vectors (App.~\ref{sec:experiments}) \\
$\mathbf x$, $\mathbf X$ & point of $\R^p$; random input, $N(0,I_p)$ unless stated otherwise \\
$C$, $\mathbf c$, $Q_C$ & codebook; codeword; nearest-codeword map \\
$\Delta_P(C)$, $\Delta(C)$ & distortion (squared error divided by $p$) for source $P$; for $N(0,I_p)$ \\
$\Delta^\ast_{K,p}$ & optimal distortion of a $K$-point codebook \\
$\lambda$, $W_\lambda$ & threshold function; its term for one codeword (Sec.~\ref{sec:triangle}) \\
$\mathbf u_j$, $\mathcal R_j$, $\mathcal F$, $D_3$ & vertices of the unit triangle (Sec.~\ref{sec:construction}); rotation by $2\pi j/3$; reflection; dihedral group \\
$\Ct(\mathbf s,\mathbf w)$, $\delta_2(\mathbf s,\mathbf w)$ & C16\nobreakdash-2D family with $\mathbf s=(s_0,s_1,s_2)$, $\mathbf w\in\R^2$; its distortion \\
$\Cf(a,b)$, $\mathcal A_a$, $\mathcal P_b$ & C16\nobreakdash-4D family; axis orbit; product orbit \\
$\delta(a,b)$; $\gamma$, $\omega$ & distortion of the family in its shell radii $a$ and $b$, also written in $(a,\omega)$; $\gamma=b/\sqrt2$; $\omega=b/a$ \\
$G$ & symmetry group of $\Cf$, order $72$ (a general finite group in Theorem~\ref{thm:symcrit}) \\
$\boldsymbol\theta^\ast$, $\hat{\boldsymbol\theta}$ & minimizer of $\delta_2$ (C16\nobreakdash-2D); its six-decimal rounding \\
$(a^\ast,b^\ast)$, $(\hat a,\hat b)$ & minimizer of $\delta$ (C16\nobreakdash-4D); the point with $a^\ast$ and $\gamma^\ast$ rounded to six decimals \\
$\mathbf v_i$, $H_0$ & directions of the simplex; hyperplane $\mathbf 1^\perp$ of $\R^{16}$ (Sec.~\ref{sec:k16-family}) \\
$s$, $s^\ast$ & radius of C16\nobreakdash-8D and of C16\nobreakdash-16D; its optimal value (Sec.~\ref{sec:k16-family}) \\
$\mathcal V_{\mathbf c}$, $w_{\mathbf c}$, $\mathbf m_{\mathbf c}$ & Voronoi cell of $\mathbf c$; its mass; its first moment $\E[\mathbf X\mathbf 1\{\mathbf X\in \mathcal V_{\mathbf c}\}]$ \\
$R$, $\bar\Delta$ & norm $\|\mathbf X\|$ of the input (Sec.~\ref{sec:triangle}); squared error $p\Delta$ (Sec.~\ref{sec:symcrit}, App.~\ref{app:proofs}) \\
\bottomrule
\end{tabular}
\end{table}

\subsection{The Quantization Problem}
Section~\ref{sec:intro} defines codebooks, their squared error, optimal codebooks and Lloyd fixed points for $N(0,I_p)$.
We use the same terms for a general source $P$ on $\R^p$ in place of $N(0,I_p)$.
To compare dimensions, we divide the squared error by $p$.
The \emph{distortion} of $C$ for $P$ is
\[
\Delta_P(C)=\tfrac1p\,\E_{\mathbf X\sim P}\|\mathbf X-Q_C(\mathbf X)\|^2 .
\]
We call $N(0,I_p)$ the \emph{Gaussian source}, and we write $\Delta$ for $\Delta_{N(0,I_p)}$ when $p$ is clear.
Since $\E\|\mathbf X\|^2=p$ for this source, $\Delta$ is the ratio of the squared error to $\E\|\mathbf X\|^2$.
The optimal value $\Delta^\ast_{K,p}$ is the infimum of $\Delta(C)$ over all codebooks of $K$ points.
We call two codebooks \emph{congruent} if an orthogonal transformation maps one onto the other.

\subsection{Lloyd Fixed Points}
The \emph{Voronoi cell} $\mathcal V_{\mathbf c}$ of a codeword $\mathbf c$ is the set of inputs for which $\mathbf c$ is a nearest codeword.
For distinct codewords, ties form a null set.
The \emph{centroid} of a set of positive mass is the conditional mean of $\mathbf X$ given that $\mathbf X$ lies in the set.
An optimal codebook exists, and every optimal codebook is a Lloyd fixed point with distinct codewords (Lemma~\ref{lem:standard} in Appendix~\ref{app:proofs}).
For distinct codewords, the distortion is continuously differentiable in the codewords.
A Lloyd fixed point is then exactly a stationary point of $\Delta$ as a function of all $Kp$ coordinates.
For a function of the few parameters of a family of codebooks, we call a zero of its gradient a \emph{critical point}.

The minimization of $\Delta$ over all $K$-point codebooks is the \emph{unrestricted problem}.
Rotations leave $\Delta$ unchanged, so for $p\ge2$ no codebook with a nonzero codeword is a strict local minimizer in the usual sense.
A codebook $C$ is a \emph{strict local minimizer modulo rotations} if every codebook near $C$ that is not a rotation of $C$ has larger distortion.

\subsection{Computer-Assisted Statements}
\label{sec:computer}
The paper separates several kinds of statements.
The proof of a statement tagged \emph{computer-assisted} uses validated computation.
A statement tagged \emph{conditional} rests on a cited result that has not been refereed.
\emph{Observations} are numerical and carry no guarantee.
A theorem, proposition, lemma or corollary without a tag has a proof that needs no computer.
The one exception is Theorem~\ref{thm:triangle}, cited from~\cite{gou2026threepoint}, whose proof there uses validated computation.
The numerical value of a constant that is given in closed form can be checked by hand and does not make a statement computer-assisted.
We call the conclusions of computer-assisted statements, and the enclosures and bounds they rest on, \emph{certified}.
We call a validated computation together with its stored output a \emph{certificate}.

All validated computations use the ball arithmetic of Arb~\cite{johansson2017arb}, a standard library.
Arb represents a real number by a ball: a binary floating-point midpoint with an error radius.
For every operation it returns a ball that contains the exact result.
The certificates are C programs (Appendix~\ref{sec:arithmetic}).
Some certificates take floating-point inputs, such as start points and layouts of boxes.
Each such certificate verifies every property of these inputs that the proof uses.
Beyond Arb, the computations rest on the correctness of our programs.
The code, the stored output of every certificate and the run logs are available at \url{https://github.com/gouyt13/c16-quantizers}.

\section{The Dual Bound}
\label{sec:triangle}
\label{sec:dual}

This section states the dual bound of~\cite{gou2026threepoint} and the three-point theorem, whose proof is built on it.
The lower bounds of Section~\ref{sec:lower} rest on the dual bound.

Let $\mathbf X\sim N(0,I_p)$, $R=\|\mathbf X\|$, and $\mathbf e_1=(1,0,\dots,0)$.
Let the threshold function $\lambda$ be measurable on $[0,\infty)$ with $\E|\lambda(R)|<\infty$.
For $t\ge0$ define
\[
W_\lambda(t)=\E\big(\lambda(R)-\|\mathbf X-t\mathbf e_1\|^2\big)_+ ,\quad (y)_+=\max(y,0).
\]
The value $W_\lambda(t)$ is the expected amount by which the squared distance from $\mathbf X$ to a point of norm $t$ falls below $\lambda(R)$.

\begin{lemma}[Dual bound~{\cite[Lemma~1]{gou2026threepoint}}]\label{lem:dual} For every codebook $C$ of $K$ points $\mathbf c_1,\dots,\mathbf c_K$ in $\R^p$,
\[
\E\|\mathbf X-Q_C(\mathbf X)\|^2\ \ge\ \E\lambda(R)-\sum_{i=1}^KW_\lambda(\|\mathbf c_i\|).
\]
\end{lemma}
We repeat the short proof for completeness.
\begin{proof}
Let $d=\|\mathbf X-Q_C(\mathbf X)\|^2=\min_i\|\mathbf X-\mathbf c_i\|^2$.
Then
\begin{align*}
d&\ge\lambda(R)-(\lambda(R)-d)_+ ,\\
(\lambda(R)-d)_+&=\max_i\big(\lambda(R)-\|\mathbf X-\mathbf c_i\|^2\big)_+
\le\sum_{i=1}^K\big(\lambda(R)-\|\mathbf X-\mathbf c_i\|^2\big)_+ .
\end{align*}
Take expectations.
An orthogonal map that sends $\mathbf c_i$ to $\|\mathbf c_i\|\mathbf e_1$ leaves the distribution of $\mathbf X$ and the value of $R$ unchanged, so the $i$th term has expectation $W_\lambda(\|\mathbf c_i\|)$.
\end{proof}

For three points in the plane, one explicit $\lambda$ makes the bound of Lemma~\ref{lem:dual} tight at the equilateral triangle.
Together with the inequality $W_\lambda(t)<W_\lambda(\rtri)$ for $t\ne\rtri$, proved in part by validated computation, this gives the case $p=2$ of the following theorem, and a projection argument of Flury~\cite{flury1990} extends it to every $p>2$~\cite[Sections~III and~IV]{gou2026threepoint}.

\begin{theorem}[Three-point theorem~{\cite[Theorem~1]{gou2026threepoint}}]\label{thm:triangle} Let $p\ge2$ and $\mathbf X\sim N(0,I_p)$.
Up to orthogonal transformations, the unique optimal three-point quantizer of $\mathbf X$ is the equilateral triangle centered at the origin with circumradius
\[
\rtri=\frac{3\sqrt3}{2\sqrt{2\pi}}=1.0364824\ldots
\]
in a plane through the origin.
Its squared error is $p-27/(8\pi)$.
\end{theorem}

\section{Sixteen-Point Codes}
\label{sec:construction}

This section gives one explicit sixteen-point code for each of $p=2,4,8,16$.
Their distortions bound the optimal distortion from above.

The first two codes, for two and four dimensions, are the natural four-bit codebooks at two bits and one bit per dimension.
We found them by analyzing published numerical tables (Section~\ref{sec:tables}) with the expectation that the optimal codebooks are symmetric.
Both codes contain equilateral triangles, the shape of the optimal three-point codebook of Section~\ref{sec:triangle}.
This is an observation, not a consequence of Theorem~\ref{thm:triangle}.
Each code consists of the origin, six codewords that form two equilateral triangles, and nine further codewords.
Each is invariant under the symmetries of an equilateral triangle.
The name C16 refers to the sixteen codewords, and Fig.~\ref{fig:codes} shows the two codes.

From now on, $\mathbf u_0=(1,0)$, $\mathbf u_1=(-\tfrac12,\tfrac{\sqrt3}{2})$ and $\mathbf u_2=(-\tfrac12,-\tfrac{\sqrt3}{2})$ are the vertices of the unit triangle in $\R^2$, and $\mathcal R_j$ is the rotation of $\R^2$ by $2\pi j/3$.

\subsection{C16-2D: A Planar Code With Triangular Symmetry}
\label{sec:planar}
For $\mathbf s=(s_0,s_1,s_2)\in\R^3$ and $\mathbf w=(x,y)\in\R^2$ define the codebook in $\R^2$
\[
\Ct(\mathbf s,\mathbf w)=\{0\}\cup\{s_k\mathbf u_j\}_{k,j<3}\cup\{\mathcal R_j\mathbf w,\ \mathcal R_j\mathcal F\mathbf w\}_{j<3},\qquad \mathcal F(x,y)=(x,-y).
\]
Each $s_k$ gives a triangle, and a negative $s_k$ gives a triangle that points in the opposite direction.
The codebook is invariant under the six symmetries of the triangle $\{\mathbf u_0,\mathbf u_1,\mathbf u_2\}$, which form the dihedral group $D_3$ generated by $\mathcal R_1$ and $\mathcal F$.
The six points $\mathcal R_j\mathbf w$ and $\mathcal R_j\mathcal F\mathbf w$ form one orbit of this group.
The family has five parameters, and its distortion is $\delta_2(\mathbf s,\mathbf w)=\Delta(\Ct(\mathbf s,\mathbf w))$.

We write $\boldsymbol\theta=(\mathbf s,\mathbf w)$.
C16\nobreakdash-2D is $\Ct(\boldsymbol\theta^\ast)$, where, by Theorems~\ref{thm:cert-planar} and~\ref{thm:global-planar}, $\boldsymbol\theta^\ast$ is the only global minimizer of $\delta_2$ in the box of Theorem~\ref{thm:cert-planar}.
This small box contains the six-decimal parameters below.
Every other global minimizer gives the same codebook or its rotation by $\pi$ (Theorem~\ref{thm:global-planar}).
No local optimization over all codebooks ended below C16\nobreakdash-2D (Observation~\ref{obs:planar}).
Table~\ref{tab:k16} gives its certified distortion.

The six-decimal rounding $\hat{\boldsymbol\theta}$ of the parameters of C16\nobreakdash-2D is
\[
\mathbf s=(-0.891481,\ 0.956348,\ 2.003005),\qquad \mathbf w=(1.444707,\ 1.181511),
\]
whose distortion exceeds $\delta_2(\boldsymbol\theta^\ast)$ by at most $\PlanarGap$.
C16\nobreakdash-2D consists of the origin and four orbits (Fig.~\ref{fig:codes}(a)).
Two triangles of circumradii 0.891481 and 0.956348 point in opposite directions and together form a slightly irregular hexagon.
A triangle of circumradius 2.003005 points in the same direction as the second one.
Six points of norm \PlanarQNorm{} lie at angles $\pm\PlanarQAngle^\circ$ around the directions $\mathbf u_j$.
The orbit sizes are $1+3+3+3+6$.
Grouping the two inner triangles and the nine outer points gives $1+6+9$, the orbit sizes of C16\nobreakdash-4D (Section~\ref{sec:c16-4d}).

\subsection{C16-4D: A Triangular Product}
\label{sec:c16-4d}
\begin{figure}[t]
\centering
\begin{tabular}{cc}
\includegraphics[width=0.44\linewidth]{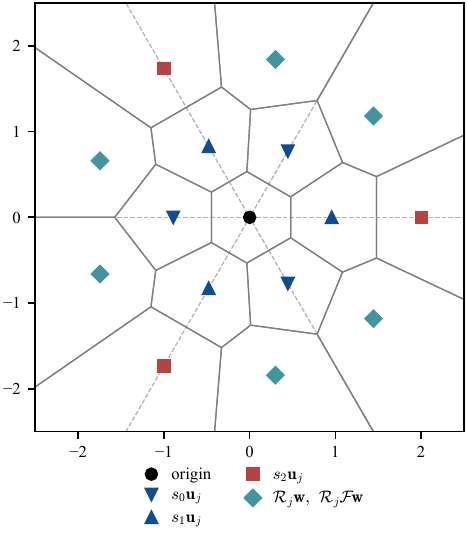} &
\includegraphics[width=0.44\linewidth]{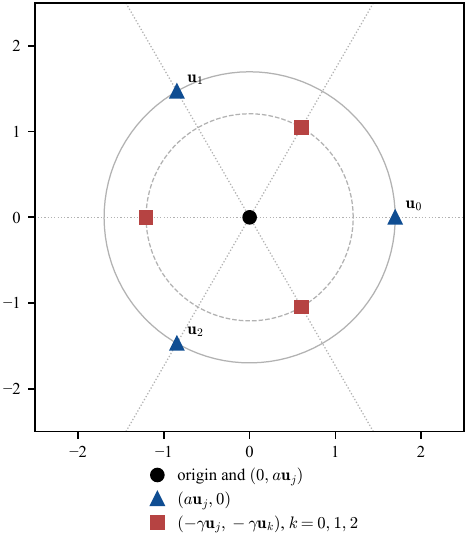} \\
(a) C16\nobreakdash-2D and its Voronoi cells & (b) C16\nobreakdash-4D, projected onto the first plane
\end{tabular}
\caption{The two codes.
(a) C16\nobreakdash-2D.
Markers distinguish the orbits under $D_3$: the origin, the inner triangles $s_0\mathbf u_j$ and $s_1\mathbf u_j$, the outer triangle $s_2\mathbf u_j$ and the six-point orbit of $\mathbf w$.
Dashed lines are the mirror lines.
(b) Projection of C16\nobreakdash-4D onto the first plane of $\R^4=\R^2\oplus\R^2$; the projection onto the second plane looks the same.
The labels $\mathbf u_j$ mark the axis points $(a \mathbf u_j,0)$ of the first plane.
The axis points of the second plane project to the origin, and each red square is the projection of three product points.
The circles have radii $a$ (solid) and $\gamma=b/\sqrt2$ (dashed), and dotted lines are the mirror lines.}
\label{fig:codes}
\end{figure}

For $a,b>0$ define the codebook in $\R^4=\R^2\oplus\R^2$
\[
\Cf(a,b)=\{(0,0)\}
\cup\{(a \mathbf u_j,0)\}_{j<3}
\cup\{(0,a \mathbf u_j)\}_{j<3}
\cup\{(-\gamma \mathbf u_j,-\gamma \mathbf u_k)\}_{j,k<3},
\]
where $\gamma=b/\sqrt2$ and each $0$ in a pair is the zero vector of $\R^2$.
The codebook has three orbits under its symmetry group (Theorem~\ref{thm:sym} in Section~\ref{sec:groups}).
The origin forms one orbit.
The six points $(a \mathbf u_j,0)$ and $(0,a \mathbf u_j)$ form the \emph{axis orbit} $\mathcal A_a$: one triangle of circumradius $a$ in each plane.
The nine points $(-\gamma \mathbf u_j,-\gamma \mathbf u_k)$ form the \emph{product orbit} $\mathcal P_b$.
Each of them pairs a vertex of the negated triangle $\{-\gamma \mathbf u_j\}$ in the first plane with a vertex of the negated triangle in the second plane.
In each plane, the negated triangle has circumradius $\gamma$ and points in the direction opposite to the axis triangle.
Axis points have norm $a$, and product points have norm $\sqrt2\gamma=b$.
Fig.~\ref{fig:codes}(b) shows the projection onto one plane.

We optimize the two parameters for the Gaussian source.
The distortion $\delta(a,b)=\Delta(\Cf(a,b))$ has a unique global minimizer $(a^\ast,b^\ast)$, enclosed in Theorem~\ref{thm:cert-local} and certified in Theorem~\ref{thm:cert-global}.
C16\nobreakdash-4D is the codebook $\Cf(a^\ast,b^\ast)$, and Table~\ref{tab:k16} gives its certified distortion.
The six-decimal rounding of its parameters is
\[
a=1.697850,\qquad\gamma=1.208010.
\]
We write $(\hat a,\hat b)$ for this point, so $\hat b=\sqrt2\times1.208010$.
Its distortion exceeds the family optimum by at most $\FamExcess$.
At these values the axis and product points have almost the same norm.
Because the origin is a codeword, the codebook is still not a spherical code, and normalizing its codewords would change the quantizer.
Floating-point computations with C16\nobreakdash-2D and C16\nobreakdash-4D use the six-decimal parameters, except a few that use floating-point critical points of the family distortion (Appendix~\ref{sec:setup}).

\subsection{Relation to Existing Tables and Configurations}
\label{sec:tables}
Numerical tables that lie close to both codes have appeared before.
To compare a table $B$ with a C16 code $C$, we search from random starts for the permutation, rotation and positive scale that best align $C$ to $B$ in Frobenius norm.
We then report the remaining distance relative to the Frobenius norm of $B$.

In two dimensions, the sixteen-point planar table of the Gaussian quantization database of Pag\`es and Printems~\cite{pagesprintems2003} lies within \PpPlanarAlign{} of C16\nobreakdash-2D.
It is not fully converged: the gradient of its distortion has entries up to \PpPlanarGrad.
The official two-dimensional table of RSLM~\cite{lenhardt2026rslm,rslmnotebook}, which we call RSLM2 for its two bits per dimension, has a point near the origin, six inner points and nine outer points.
It is farther from C16\nobreakdash-2D, at a distance of \AlignRelErrTwo.
BlockQuant~\cite{ann2026blocksphere} does not list its planar table, so we cannot align it.
Section~\ref{sec:conjecture} discusses the distortion that it reports.

In four dimensions, the sixteen-point table of the same database has one codeword near the origin (norm \PpNormOrigin), six of norm about \PpNormInner{} and nine of norm about \PpNormOuter.
It lies within \AlignRelErrPP{} of C16\nobreakdash-4D.
The official four-dimensional table of RSLM is the one-bit counterpart of RSLM2, and we call it RSLM1.
It was obtained by $k$-means on Gaussian samples and lies within \AlignRelErr{} of C16\nobreakdash-4D.
Our own codebook from Lloyd's algorithm, a \emph{Lloyd codebook}, lies within \LloydFourAlign{} of C16\nobreakdash-4D (Appendix~\ref{sec:setup}).
Appendixes~\ref{sec:distortion} and~\ref{sec:distortion-details} compare the distortions of these codebooks.

Codebooks close to C16\nobreakdash-2D and C16\nobreakdash-4D are therefore not new as numerical objects.
However, neither the Pag\`es--Printems database nor the RSLM tables describe the structure of their codebooks.
What we add is the explicit form with five and two parameters and the symmetry properties.
We also add the optimality of both codes within their symmetry classes, their certified local optimality in the unrestricted problem (Section~\ref{sec:optimality}), and certified lower bounds for all sixteen-point codebooks.

The directions of the C16\nobreakdash-4D codewords have appeared before, in work on point configurations on spheres.
Ballinger et al.~\cite{ballinger2009energy} study energy-minimizing configurations and list a fifteen-point configuration in $S^3$ that consists of two orthogonal equilateral triangles and nine further points.
They conjecture it to be optimal for harmonic energy and note that it is not universally optimal and not an optimal spherical code.
Its directions are those of the fifteen nonzero C16\nobreakdash-4D codewords (Appendix~\ref{app:ballinger}).
Its role as a quantizer for the standard Gaussian is not studied by Ballinger et al., and their results do not imply that C16\nobreakdash-4D is an optimal Gaussian quantizer.
We do not know whether the configuration appeared earlier.

\subsection{Eight and Sixteen Dimensions}
\label{sec:k16-family}
Sixteen points also give four-bit codebooks at half and a quarter of a bit per dimension, for blocks of eight and sixteen coordinates.
Two classical configurations fill these cases.
Both have a radius $s>0$, which we choose below.
C16\nobreakdash-8D is the cross-polytope $\{\pm s\mathbf e_i\}_{i\le8}$ in $\R^8$.
C16\nobreakdash-16D is the regular simplex $\{s\mathbf v_i\}_{i\le16}$ in $\R^{16}$, with $\mathbf v_i=(\mathbf e_i-\tfrac1{16}\mathbf 1)/\sqrt{15/16}$, where $\mathbf 1$ is the all-ones vector.
The simplex lies in the hyperplane $H_0=\mathbf 1^\perp\cong\R^{15}$, and the direction of $\mathbf 1$ is not coded: every codeword is orthogonal to $\mathbf 1$.
By a theorem of Flury, sixteen optimal points of $N(0,I_{16})$ also lie in a hyperplane through the origin~\cite[Theorem~3]{flury1990}.
We state the results for C16\nobreakdash-16D in $\R^{16}$, where it is used as a codebook for blocks of sixteen coordinates.

Both codes have one orbit of equal-norm codewords and no codeword at the origin.
In both cases the radius is its optimal value $s^\ast$, which is given by an explicit formula (Proposition~\ref{prop:radius}): $s^\ast=\E\max_i|X_i| =\KCrossRadius$ for C16\nobreakdash-8D and $s^\ast=\E\max_i\langle \mathbf X,\mathbf v_i\rangle=\KSimplexRadius$ for C16\nobreakdash-16D.
With this radius, both codes are self-consistent patterns of Tarpey~\cite[Section~5]{tarpey1998}, that is, Lloyd fixed points: the cross pattern of $2p$ points for $p=8$, and the simplex of $p+1$ points for $p=15$.
Tarpey conjectured this simplex to be optimal for $N(0,I_{15})$.
The formula for the radius of the cross pattern is due to Tarpey~\cite[Section~5.2]{tarpey1998}.
Up to a nonzero factor, each code is the only sixteen-point configuration with its symmetry group, apart from collinear sets on the line $\R\mathbf 1$ in $\R^{16}$ (Theorem~\ref{thm:k16-sym}).
The \LloydEightKept{} best end points of a multistart search in eight dimensions are also cross-polytopes, up to rotation and sampling error (Observation~\ref{obs:search8}).
Table~\ref{tab:k16} lists the four codes and, for comparison, the optimal scalar quantizer with sixteen levels ($p=1$).

\begin{table}[t]
\centering
\caption{Sixteen-Point Codes of the Standard Gaussian}
\label{tab:k16}
\small
\begin{threeparttable}
\begin{tabular}{rrlllrlr}
\toprule
$p$ & Bits/dim & Code & $\Delta$ & Lower bound & Gap & $2^{-8/p}$ & Gap \\
\midrule
1 & 4 & scalar, 16 levels & 0.0095010 & -- & -- & 0.00391 & 58.8\% \\
2 & 2 & C16\nobreakdash-2D & 0.1075983 & 0.10628 & 1.23\% & 0.06250 & 41.9\% \\
4 & 1 & C16\nobreakdash-4D & 0.3415635 & 0.33474 & 2.00\% & 0.25000 & 26.8\% \\
8 & 0.5 & C16\nobreakdash-8D (cross-polytope) & 0.6024502 & 0.59080 & 1.94\% & 0.50000 & 17.0\% \\
16 & 0.25 & C16\nobreakdash-16D (simplex) & 0.7920850 & 0.77753 & 1.84\% & 0.70711 & 10.7\% \\
 
\bottomrule
\end{tabular}
\tablenote{$\Delta$: distortion of the code; for C16\nobreakdash-2D and C16\nobreakdash-4D the value at the certified minimizer of the family, for $p=1$ the optimal scalar quantizer with sixteen levels (floating point).
Lower bound: certified lower bound on the distortion of every sixteen-point codebook (Theorem~\ref{thm:cert-lower}); for $p=1$ the optimal quantizer is known.
$2^{-8/p}$: the rate--distortion bound of the Gaussian source at $4/p$ bits per dimension.
Gap: how far the bound to its left lies below $\Delta$, relative to $\Delta$; rounded up for the lower bound and down for the rate--distortion bound.}
\end{threeparttable}
\end{table}

\section{Optimality of the Sixteen-Point Codes}
\label{sec:optimality}

This section asks whether the codes are optimal sixteen-point quantizers of the Gaussian source, and how close their distortions come to the optimal values $\Delta^\ast_{16,p}$ for $p=2,4,8,16$.
It works from both sides.
Lower bounds need no symmetry: Section~\ref{sec:lower} applies the dual bound of Lemma~\ref{lem:dual} to all sixteen-point codebooks and shows that none of them improves on the codes by more than \KMaxGap{}.
Proving that the codes are optimal is harder.
For three points, the three-point theorem (Theorem~\ref{thm:triangle}) answers the global question without assuming symmetry.
For sixteen points, the unrestricted problem (Section~\ref{sec:problem}) has 31 effective dimensions for $p=2$ and 58 for $p=4$ (the number of coordinates minus the dimension of the rotation group), too many for a validated branch-and-bound search (Section~\ref{sec:conjecture}).
To approach the optimum from above, we therefore restrict the question, for each code, to codebooks of sixteen distinct points with the symmetry of this code.
We call these codebooks the \emph{symmetry class} of the code.
Optimal codebooks have distinct codewords (Lemma~\ref{lem:standard}), so the restriction to distinct points excludes no optimal codebook.
Up to orthogonal transformations, each code is the unique optimum of its symmetry class (Theorem~\ref{thm:symopt}).
It is also a strict local minimizer among all codebooks, modulo rotations (Theorem~\ref{thm:local}).

\subsection{Lower Bounds for All Sixteen-Point Codebooks}
\label{sec:lower}
A lower bound on the optimal distortion limits how much any codebook can improve on the codes.
The rate--distortion bound $\Delta^\ast_{16,p}\ge2^{-8/p}$ gives $\Delta^\ast_{16,2}\ge1/16$ and $\Delta^\ast_{16,4}\ge1/4$.
It lies \RDGapTwo{}, \RDGapFour{}, \RDGapEight{} and \RDGapSixteen{} below the distortion of C16\nobreakdash-2D, C16\nobreakdash-4D, C16\nobreakdash-8D and C16\nobreakdash-16D (Table~\ref{tab:k16}).
It is the reference we compare with, because the other lower bounds for a fixed number of points that Section~\ref{sec:related-gauss} cites are not stated for the mean squared error of the Gaussian source.

A sharper lower bound comes from Lemma~\ref{lem:dual}, in which a codeword of norm $t$ contributes the term $W_\lambda(t)$ (Section~\ref{sec:dual}).
Bounding each term by $\sup_tW_\lambda(t)$ gives, for every threshold function $\lambda$ and every codebook $C$ of sixteen points in $\R^p$,
\[
p\,\Delta(C)\ \ge\ \E\lambda(R)-16\sup_{t\ge0}W_\lambda(t).
\]
Here $R=\|\mathbf X\|$, and $p\,\Delta(C)$ is the squared error of $C$.
For sixteen points we know no $\lambda$ that makes the bound tight, so we optimize $\lambda$ numerically for each case and then certify the resulting bound.

\begin{theorem}[Lower bounds; computer-assisted]\label{thm:cert-lower}
\[
\Delta^\ast_{16,2}\ \ge\ \CertLowerTwo,\qquad \Delta^\ast_{16,4}\ \ge\ \CertLowerFour,\qquad
\Delta^\ast_{16,8}\ \ge\ \KLowerEight,\qquad \Delta^\ast_{16,16}\ \ge\ \KLowerSixteen .
\]
\end{theorem}

The proof is in Appendix~\ref{app:lower}.
It bounds $\E\lambda(R)$ from below and $\sup_{t\ge0}W_\lambda(t)$ from above in Arb, the supremum by bisection in $t$ up to a cutoff and by a tail bound beyond it.
The case $p=16$ reduces to $p=15$ by a projection, as in the proof of Flury's theorem~\cite[Theorem~3]{flury1990}.

By Theorem~\ref{thm:cert-lower}, no sixteen-point codebook is more than \CertLowerTwoGap{}, \CertLowerFourGap{}, \KLowerEightGap{} and \KLowerSixteenGap{} below C16\nobreakdash-2D, C16\nobreakdash-4D, C16\nobreakdash-8D and C16\nobreakdash-16D in distortion (Table~\ref{tab:k16}).
In source-coding terms, a sixteen-point codebook in $\R^p$ is a fixed-rate code of blocklength $p$ for the memoryless standard Gaussian source, at $4/p$ bits per sample.
So the smallest distortion of such a code is now known to within \KMaxGap{} at blocklengths $2$, $4$, $8$ and $16$.

Where does the remaining gap come from?
The bound is the dual form of a shell-wise relaxation (Theorem~\ref{thm:cap} in Appendix~\ref{app:lower}).
The relaxation treats each sphere $\|\mathbf x\|=r$ separately.
It replaces the part of each Voronoi cell on this sphere by a cap of the same area, centered on the direction of the codeword, and optimizes the areas, which sum to the area of the sphere.
So the relaxation depends on the codebook only through the norms of its codewords.
Sakrison's geometric converse for the Gaussian source~\cite[Section~I]{sakrison1968} makes the same replacement on a single sphere, in the limit of long blocks; Theorem~\ref{thm:cap} makes it on every sphere and for a fixed number of points.
In four dimensions, we evaluate the relaxation in floating point at the norms of C16\nobreakdash-4D.
This evaluation is not a bound for all codebooks.
But by weak duality, for every $\lambda$ the bound is at most the exact value of the relaxation.
The evaluation gives about $\BoundCapOpt$ with optimized areas, and only about $\BoundCapDiff$ more with the areas that the cells of C16\nobreakdash-4D have on each sphere.
Both values lie close to the bound $\CertLowerFour$ of Theorem~\ref{thm:cert-lower} and well below the distortion of C16\nobreakdash-4D (Table~\ref{tab:k16}), so most of the remaining gap is due to the cells not being caps.

\subsection{Symmetric Codebooks}
\label{sec:symcrit}
All four codes are unions of orbits of a finite group of orthogonal maps.
One theorem reduces their stationarity to a zero gradient with respect to a few parameters.
For a finite group $G\subset O(p)$ and a point $\mathbf y$, let $G\mathbf y=\{g\mathbf y:g\in G\}$ be the orbit of $\mathbf y$, $G_{\mathbf y}=\{g\in G:g\mathbf y=\mathbf y\}$ the stabilizer of $\mathbf y$ and $\mathrm{Fix}(G_{\mathbf y})=\{\mathbf v\in\R^p:h\mathbf v=\mathbf v\text{ for all }h\in G_{\mathbf y}\}$ its fixed subspace.

\begin{theorem}[Symmetric criticality]\label{thm:symcrit}
Let $G\subset O(p)$ be finite, let $\mathbf X$ have a $G$-invariant density that is positive everywhere and has a finite second moment, and let $C=\bigcup_{j\le n}G\mathbf y^0_j$ be a codebook, written as a union of $n$ distinct $G$-orbits.
For $\mathbf y=(\mathbf y_1,\dots,\mathbf y_n)$ near $\mathbf y^0=(\mathbf y^0_1,\dots,\mathbf y^0_n)$ in $\mathrm{Fix}(G_{\mathbf y^0_1})\times\dots\times\mathrm{Fix}(G_{\mathbf y^0_n})$, let $C(\mathbf y)=\bigcup_jG\mathbf y_j$ and $\bar\Delta(\mathbf y)=\E\min_{\mathbf c\in C(\mathbf y)}\|\mathbf X-\mathbf c\|^2$.
Then $C(\mathbf y)$ is a Lloyd fixed point exactly when $\nabla\bar\Delta(\mathbf y)=0$, where $\nabla$ is the gradient on this product of subspaces.
It is then a stationary point of the squared error as a function of all coordinates of the codewords.
Moreover, the first moment of the Voronoi cell of $\mathbf y_j$ lies in $\mathrm{Fix}(G_{\mathbf y^0_j})$.
\end{theorem}

The theorem is a form of the principle of symmetric criticality~\cite{palais1979}.
The parameters are the generators $\mathbf y_j$.
Each moves near $\mathbf y^0_j$ in the fixed subspace of $G_{\mathbf y^0_j}$, so that its stabilizer stays $G_{\mathbf y^0_j}$ and its orbit keeps its size.
For a codeword whose stabilizer fixes only its line, the parameter is a radius.
Appendix~\ref{app:symmetric} proves the theorem.

The analysis of a code within its symmetry class has three parts.
Section~\ref{sec:groups} determines the symmetry group of the code and its orbits.
It classifies the codebooks of sixteen distinct points with this symmetry into a few families and applies Theorem~\ref{thm:symcrit} to the family of the code.
Section~\ref{sec:critical} locates a critical point of this family.
By Theorem~\ref{thm:symcrit}, the codebook at this critical point is a Lloyd fixed point of the unrestricted problem.
Section~\ref{sec:symclass} shows that this critical point is a global minimizer of the family and that the other families are worse.
For C16\nobreakdash-2D and C16\nobreakdash-4D the last two parts are computer-assisted; all other parts have proofs that need no computer.

The result is Theorem~\ref{thm:symopt}, optimality within the symmetry class.
The theorem covers only codebooks with this symmetry, so global optimality remains open.

\subsection{Symmetry Groups and Symmetric Families}
\label{sec:groups}
The proofs of this subsection are in Appendix~\ref{app:symmetric} for two and four dimensions and in Appendix~\ref{app:k16} for eight and sixteen.
As in Section~\ref{sec:planar}, $D_3\subset O(2)$ is the group of the six isometries of the triangle $\{\mathbf u_0,\mathbf u_1,\mathbf u_2\}$.

\begin{theorem}[Symmetry group, two dimensions]\label{thm:sym2}
Let the sixteen points of $\Ct(\mathbf s,\mathbf w)$ be distinct; equivalently, $s_0,s_1,s_2$ are nonzero and distinct, and $\mathbf w$ lies off the mirror lines of $D_3$.
Then the isometries of $\R^2$ that map $\Ct(\mathbf s,\mathbf w)$ onto itself form the group $D_3$.
Its orbits on the codebook are the origin, the three triangles $\{s_k\mathbf u_j\}_j$ and the six-point orbit of $\mathbf w$.
For a triangle point $\mathbf c$, the subspace fixed by its stabilizer is the line $\R \mathbf c$.
The six-point orbit has trivial stabilizers.
\end{theorem}

Theorem~\ref{thm:symcrit} applies to $\Ct(\mathbf s,\mathbf w)$ with the generators $0$, $s_k\mathbf u_0$ and $\mathbf w$ of its five orbits.
By Theorem~\ref{thm:sym2}, the stabilizer of $s_k\mathbf u_0$ fixes exactly $\R \mathbf u_0$ and that of $\mathbf w$ is trivial, so the parameters are the signed radii $s_k$ and the point $\mathbf w$.
Under the assumptions of Theorem~\ref{thm:sym2}, $\Ct(\mathbf s,\mathbf w)$ is therefore a Lloyd fixed point of $N(0,I_2)$ exactly when $\nabla\delta_2(\mathbf s,\mathbf w)=0$.

\begin{theorem}[Symmetric codebooks, two dimensions]\label{thm:classify2}
Let $Q\in O(2)$.
A set of exactly sixteen points is invariant under $QD_3Q^{-1}$ exactly when it is the image under $Q$ of a member of one of three families: the origin and five triangles $\{s_i\mathbf u_j\}_{j<3}$, $i<5$ (family T5); the origin, three triangles and one six-point orbit (family T3S1, which is $\Ct$); or the origin, one triangle and two six-point orbits (family T1S2).
Here the signed triangle radii are nonzero and distinct, and the generators of the six-point orbits lie off the mirror lines and in distinct orbits.
Each family has five parameters.
\end{theorem}

In four dimensions, let $S(\mathbf x,\mathbf y)=(\mathbf y,\mathbf x)$ exchange the two planes of $\R^4=\R^2\oplus\R^2$.

\begin{theorem}[Symmetry group, four dimensions]\label{thm:sym}
For all $a,b>0$, the isometries of $\R^4$ that map $\Cf(a,b)$ onto itself form the group
\[
G=\{\mathrm{diag}(A,B),\ S\,\mathrm{diag}(A,B): A,B\in D_3\},\qquad |G|=72,\qquad
G\cong D_3\wr S_2 .
\]
Here $D_3\wr S_2$ is the wreath product of $D_3$ by $S_2$: the group $D_3\times D_3$, extended by the exchange $S$ of its two factors.
Its orbits on the codebook are $\{0\}$, $\mathcal A_a$ and $\mathcal P_b$.
The only point fixed by $G$ is the origin.
For every nonzero codeword $\mathbf c$, the subspace fixed by the stabilizer of $\mathbf c$ is the line $\R \mathbf c$.
\end{theorem}

Theorem~\ref{thm:symcrit} applies to $\Cf(a,b)$ with the generators $0$, $(a\mathbf u_0,0)$ and $(-\gamma \mathbf u_0,-\gamma \mathbf u_0)$ of its three orbits.
By Theorem~\ref{thm:sym}, their stabilizers fix exactly $\{0\}$, $\R(\mathbf u_0,0)$ and $\R(\mathbf u_0,\mathbf u_0)$, and the generators depend linearly on $a$ and $b$ with nonzero coefficients.
So, for $N(0,I_4)$, $\Cf(a,b)$ is a Lloyd fixed point exactly when $\nabla\delta(a,b)=0$.

Besides $\Cf$, the symmetric codebooks of sixteen distinct points include those whose product orbit is not negated,
\[
\Cfp(a,b)=\{0\}\cup\mathcal A_a\cup\mathcal P^+_b,\qquad
\mathcal P^+_b=\{(\gamma \mathbf u_j,\gamma \mathbf u_k)\}_{j,k<3},
\]
with $\gamma=b/\sqrt2$ as before.
They form the \emph{aligned} family.

\begin{theorem}[Symmetric codebooks, four dimensions]\label{thm:classify}
Let $Q\in O(4)$.
A set of exactly sixteen points is invariant under $QGQ^{-1}$ exactly when it is the image under $Q$ of some $C\in\{\pm \Cf(a,b),\pm \Cfp(a,b)\}$ for some $a,b>0$.
No member of $\{\pm\Cf\}$ is congruent to a member of $\{\pm\Cfp\}$.
\end{theorem}

In eight and sixteen dimensions, let $B_8$ be the group of the $2^8\,8!$ signed permutation matrices of $\R^8$ and $S_{16}$ the group of the $16\times16$ permutation matrices.
In $\R^{16}$, $S_{16}$ preserves the hyperplane $H_0=\mathbf 1^\perp$; let $\varrho=I-\mathbf 1\mathbf 1^\top/8$ be the reflection in $H_0$.
We include $\varrho$ because $S_{16}$ alone also leaves the translates $\{s\mathbf v_i+\beta\mathbf 1\}_{i\le16}$, $\beta\ne0$, invariant.

\begin{theorem}[Symmetry and classification, eight and sixteen dimensions]\label{thm:k16-sym}
(i) $B_8$ acts transitively on the codewords of C16\nobreakdash-8D, and the stabilizer of a codeword $\mathbf c$ fixes exactly $\R \mathbf c$.
Every $B_8$-invariant set of exactly sixteen points of $\R^8$ is $\{\pm s\mathbf e_i\}$ for some $s>0$.
(ii) $S_{16}\times\{I,\varrho\}$ acts transitively on the codewords of C16\nobreakdash-16D, and the stabilizer of a codeword $\mathbf c$ fixes exactly $\R \mathbf c$.
Every $S_{16}\times\{I,\varrho\}$-invariant set of exactly sixteen points of $\R^{16}$ is $\{s\mathbf v_i\}$ for some $s\ne0$ or lies on the line $\R\mathbf 1$.
(iii) $B_8$ and $S_{16}\times\{I,\varrho\}$ are the groups of all isometries of $\R^8$ and of $\R^{16}$ that map C16\nobreakdash-8D and C16\nobreakdash-16D onto themselves.
\end{theorem}

For C16\nobreakdash-8D and C16\nobreakdash-16D, Theorem~\ref{thm:symcrit} applies with one orbit.
By Theorem~\ref{thm:k16-sym}, the stabilizer of a codeword $\mathbf c$ fixes exactly $\R \mathbf c$, so the only parameter is the radius $s$.

\subsection{Critical Points of the Families}
\label{sec:critical}
For each code, the distortion of its family depends on a few parameters: $\delta_2$ on five, $\delta$ on two, and the squared error of C16\nobreakdash-8D and C16\nobreakdash-16D on one radius.
We locate a critical point of each.
In two and four dimensions the critical point is enclosed by validated computation.

\begin{theorem}[Critical point of the C16\nobreakdash-2D family; computer-assisted]\label{thm:cert-planar}
In the box of radius \PlanarBoxRadius{} (maximum norm) around
\[
(s_0,s_1,s_2,x,y)=(\PlanarBoxCentre),
\]
$\delta_2$ has exactly one critical point $\boldsymbol\theta^\ast$.
Every coordinate of $\boldsymbol\theta^\ast$ is enclosed in an interval of width below \PlanarEnclWidth{} that lies within \PlanarEnclDist{} of these values.
The Hessian of $\delta_2$ is positive definite on the whole box of radius \PlanarBoxRadius, so $\boldsymbol\theta^\ast$ is a strict local minimizer of $\delta_2$.
The six-decimal parameters $\hat{\boldsymbol\theta}$ of Section~\ref{sec:planar} satisfy
\begin{gather*}
\delta_2(\hat{\boldsymbol\theta})\in[\PlanarDLo,\,\PlanarDHi],\\
0\le\delta_2(\hat{\boldsymbol\theta})-\delta_2(\boldsymbol\theta^\ast)\le\PlanarGap.
\end{gather*}
By Theorem~\ref{thm:symcrit}, applied as in Section~\ref{sec:groups}, C16\nobreakdash-2D $=\Ct(\boldsymbol\theta^\ast)$ is a Lloyd fixed point of $N(0,I_2)$.
\end{theorem}

The certificate of Theorem~\ref{thm:cert-planar} reduces cell masses, first moments and the Hessian to integrals along the edges of the Voronoi cells, where the integrands involve only the exponential function.
The \emph{Voronoi topology} is the combinatorial structure of the vertices and edges of the cells clipped to the square $[-10,10]^2$.
The formula for these integrals depends on the Voronoi topology, so the certificate verifies that the topology is the same for all parameters in each box over which it encloses them.
The theorem then follows from a Krawczyk test for the gradient of $\delta_2$, with an interval enclosure of the Hessian over a box that contains the box of Theorem~\ref{thm:cert-planar} (Appendix~\ref{sec:planar-cert}).
If the test succeeds, this larger box contains exactly one zero of the gradient, and the test encloses it.
We call the product of the intervals that enclose the coordinates of $\boldsymbol\theta^\ast$ the \emph{enclosure box} of $\boldsymbol\theta^\ast$.

In four dimensions, the axis orbit $\mathcal A_a$ and the product orbit $\mathcal P_b$ lie on the spheres of radii $a$ and $b$ around the origin, the \emph{shells} of the codebook.
We write $\omega=b/a$ for the ratio of the shell radii, and we write $\delta$ in whichever of $(a,b)$ and $(a,\omega)$ is convenient.

\begin{theorem}[Critical point of the C16\nobreakdash-4D family; computer-assisted]\label{thm:cert-local}
In the box $|a-\LocCentreRho|\le\LocRadius$, $|\omega-\LocCentreOmega|\le\LocRadius$, the function $\delta$ has exactly one critical point $(a^\ast,b^\ast)$.
With $\gamma^\ast=b^\ast/\sqrt2$, it satisfies
\[
a^\ast\in[\FamRhoLo,\,\FamRhoHi],\qquad\gamma^\ast\in[\FamGammaLo,\,\FamGammaHi],
\]
and $\delta(a^\ast,b^\ast)\in[\FamDLo,\,\FamDHi]$.
The Hessian of $\delta$ is positive definite at $(a^\ast,b^\ast)$.
The six-decimal parameters $(\hat a,\hat b)$ of C16\nobreakdash-4D (Section~\ref{sec:c16-4d}) satisfy
\begin{gather*}
\delta(\hat a,\hat b)\in[\FamDLo,\,\FamDHi],\\
0\le\delta(\hat a,\hat b)-\delta(a^\ast,b^\ast)\le\FamExcess.
\end{gather*}
By Theorem~\ref{thm:symcrit}, applied as in Section~\ref{sec:groups}, $\Cf(a^\ast,b^\ast)$ is a Lloyd fixed point of $N(0,I_4)$; by Theorem~\ref{thm:cert-global} it is C16\nobreakdash-4D.
\end{theorem}

The certificate of Theorem~\ref{thm:cert-local} encloses $\delta$ and its derivatives by Gauss--Legendre cubature with a rigorous remainder.
The cubature uses a reformulation of $\delta$ whose integration domain splits along coordinate planes into pieces on which the integrand is smooth (Appendix~\ref{sec:reduction}).
As for Theorem~\ref{thm:cert-planar}, the theorem then follows from a Krawczyk test for the gradient of $\delta$ (Appendix~\ref{sec:local-cert}).

In eight and sixteen dimensions the critical point is explicit.

\begin{proposition}[Radius]\label{prop:radius}
Let $\mathcal U$ be a finite set of at least two unit vectors of $\R^p$ and $\mathbf X\sim N(0,I_p)$.
For $s\ge0$, the squared error of $s\mathcal U$ is $p-2s\,\mu_{\mathcal U}+s^2$, where $\mu_{\mathcal U}=\E\max_{\mathbf u\in\mathcal U}\langle \mathbf X,\mathbf u\rangle>0$.
Over $s\ge0$ it is uniquely minimized at $s^\ast=\mu_{\mathcal U}$, where it equals $p-\mu_{\mathcal U}^2$.
\end{proposition}

The proof is in Appendix~\ref{app:k16}.
With $\mathcal U$ the set of directions of the codewords of C16\nobreakdash-8D or of C16\nobreakdash-16D, the squared error of the code of radius $s$ is $p-2s\,\mu_{\mathcal U}+s^2$, and its derivative in $s$ vanishes only at $s=s^\ast$.
So, by Theorem~\ref{thm:symcrit}, the code of radius $s>0$ is a Lloyd fixed point exactly when $s=s^\ast$.
For C16\nobreakdash-8D this gives $\Delta=1-(s^\ast)^2/8=\KCrossD$, and for C16\nobreakdash-16D it gives $\Delta=\KSimplexDSixteen$.

\subsection{Optimality Within the Symmetry Class}
\label{sec:symclass}
It remains to show that the critical point of each family is a global minimizer of the family and that the other families with the same symmetry are worse.
In two and four dimensions these are computer-assisted theorems.
In eight and sixteen dimensions Proposition~\ref{prop:radius} gives the minimizer, and Theorem~\ref{thm:k16-sym} leaves no other family except, in sixteen dimensions, collinear sets.

We use thresholds just above the distortions of the codes: $U_2=\PlanarU$ in two dimensions and $U=\FarU$ in four.
By Theorems~\ref{thm:cert-planar} and~\ref{thm:cert-local}, $U_2>\delta_2(\hat{\boldsymbol\theta})\ge\delta_2(\boldsymbol\theta^\ast)$ and $U>\delta(\hat a,\hat b)\ge\delta(a^\ast,b^\ast)$.

\begin{theorem}[Global minimum of the C16\nobreakdash-2D family; computer-assisted]\label{thm:global-planar}
For every $\boldsymbol\theta\in\R^3\times\R^2$, $\delta_2(\boldsymbol\theta)\ge\delta_2(\boldsymbol\theta^\ast)$, where $\boldsymbol\theta^\ast$ is the critical point of Theorem~\ref{thm:cert-planar}.
Equality holds exactly when $\Ct(\boldsymbol\theta)$ is C16\nobreakdash-2D or its image under the rotation by $\pi$.
\end{theorem}

\begin{theorem}[The other planar families; computer-assisted]\label{thm:other-planar}
Every member $C$ of the families T5 and T1S2 of Theorem~\ref{thm:classify2} satisfies $\Delta(C)>U_2$.
\end{theorem}

In floating point, the best members of T1S2 and T5 that we found have distortions $\PlanarTOneSTwo$ and $\PlanarTFive$ (Appendix~\ref{sec:planarquad}), and they are saddle points of the unrestricted problem.

\begin{theorem}[Global minimum of the C16\nobreakdash-4D family; computer-assisted]\label{thm:cert-global}
For all $a,b>0$ with $(a,b)\ne(a^\ast,b^\ast)$, $\delta(a,b)>\delta(a^\ast,b^\ast)$, where $(a^\ast,b^\ast)$ is the critical point of Theorem~\ref{thm:cert-local}.
\end{theorem}

\begin{theorem}[The aligned family, four dimensions; computer-assisted]\label{thm:cert-aligned}
For all $a,b>0$,
\[
\Delta(\Cfp(a,b))>\FarUShort\ge\delta(\hat a,\hat b).
\]
\end{theorem}

\begin{theorem}[Optimal symmetric codebooks; computer-assisted for $p=2$ and $p=4$]\label{thm:symopt}
For $p\in\{2,4,8,16\}$, let $\Gamma_p$ be the symmetry group of C16\nobreakdash-$p$D: $\Gamma_2=D_3$, $\Gamma_4=G$, $\Gamma_8=B_8$ and $\Gamma_{16}=S_{16}\times\{I,\varrho\}$.
Up to orthogonal transformations, C16\nobreakdash-$p$D is the unique minimizer of the Gaussian distortion among all codebooks of sixteen distinct points of $\R^p$ that are invariant under an $O(p)$-conjugate of $\Gamma_p$.
\end{theorem}

\begin{proof}
Let $C$ be a codebook of sixteen distinct points of $\R^p$ that is invariant under $Q\Gamma_pQ^{-1}$ for some $Q\in O(p)$.
Congruent codebooks have the same distortion.

\emph{Two dimensions.} By Theorem~\ref{thm:classify2}, $C$ is congruent to a member of T5, T3S1 or T1S2.
For T5 and T1S2, Theorem~\ref{thm:other-planar} gives $\Delta(C)>U_2>\delta_2(\boldsymbol\theta^\ast)$.
For T3S1, Theorem~\ref{thm:global-planar} gives $\Delta(C)\ge\delta_2(\boldsymbol\theta^\ast)$, with equality only if $C$ is congruent to C16\nobreakdash-2D.

\emph{Four dimensions.} Since $-I\in O(4)$, Theorem~\ref{thm:classify} shows that $C$ is congruent to some $\Cf(a,b)$ or to some $\Cfp(a,b)$.
For $\Cfp(a,b)$, Theorems~\ref{thm:cert-aligned} and~\ref{thm:cert-local} give $\Delta(C)>\delta(\hat a,\hat b)\ge\delta(a^\ast,b^\ast)$.
For $\Cf(a,b)$, Theorem~\ref{thm:cert-global} gives $\Delta(C)>\delta(a^\ast,b^\ast)$ unless $(a,b)=(a^\ast,b^\ast)$, and then $C$ is congruent to C16\nobreakdash-4D.

\emph{Eight and sixteen dimensions.} The map $Q$ sends the $\Gamma_p$-invariant sets onto the $Q\Gamma_pQ^{-1}$-invariant sets, so we may take $Q=I$.
Let $\mathcal U$ be the set of directions of the codewords of the code.
By Theorem~\ref{thm:k16-sym}, $C$ is $s\mathcal U$ for some $s\ne0$ or, in $\R^{16}$, lies on the line $\R\mathbf 1$.
By Proposition~\ref{prop:radius}, among the codebooks $s\mathcal U$ with $s>0$, the squared error is smallest exactly at $s=s^\ast$, where $s\mathcal U$ is the code.
A codebook $-s\mathcal U$ is congruent to $s\mathcal U$.
The mean squared distance from $\mathbf X$ to the line $\R\mathbf 1$ is $15$, so a codebook on this line has squared error at least $15$.
This is more than the squared error $16-(s^\ast)^2$ of C16\nobreakdash-16D, because $s^\ast>1$, as Appendix~\ref{app:k16} proves by hand.
So $C$ has larger distortion than the code unless it is congruent to it.
\end{proof}

We now sketch the computer-assisted proofs of Theorems~\ref{thm:global-planar}, \ref{thm:other-planar}, \ref{thm:cert-global} and~\ref{thm:cert-aligned}.
Appendix~\ref{app:certified} gives the details.
All four compare the distortion with $U_2$ or $U$, except near the minimizer of the family (step~3).
In each dimension the two proofs share the first of the following three steps.
The second step proves the theorem on the other families, and the third the theorem on the global minimum.
\begin{enumerate}
\item \emph{Far-field window.} In two dimensions, a codebook of one of the three families with a codeword of norm at least $6$ has distortion above $U_2$.
  Removing its $m\ge3$ distant codewords leaves at most $16-m$ points.
  With the certified bounds from the proof of Theorem~\ref{thm:cert-lower}, the dual bound of Lemma~\ref{lem:dual} for $16-m$ points exceeds $U_2$ by more than the removed codewords can gain.
  The norm bound and the symmetries of the parameters reduce the remaining codebooks to a bounded region of $\R^5$ for each family.
  These symmetries keep the set of sixteen points or rotate it by $\pi$.
  In four dimensions, a certified far-field bound (Lemma~\ref{lem:farfield} in Appendix~\ref{sec:farfield}) shows that, in either family, every pair of radii with distortion at most $U$ lies in a bounded window.
\item \emph{The other families.} A cover of the bounded region by boxes needs a lower bound of the distortion on each box.
  Interval enclosures over boxes are wide to first order in the box size.
  In two dimensions we avoid such enclosures by a semiconcavity property proved analytically (Lemma~\ref{lem:semiconcave} in Appendix~\ref{sec:box-bound}): the distortion of each family minus $\|\boldsymbol\theta\|^2/2$ is concave in the five parameters.
  Hence certified lower bounds at the $32$ corners of a box bound the distortion from below on the whole box, up to a loss of $\tfrac12\sum_ir_i^2$ for the half-widths $r_i$ of the box.
  These corner bounds need no Voronoi topology, which the certificate of Theorem~\ref{thm:cert-planar} often cannot verify far from C16\nobreakdash-2D.
  Trees of boxes show that the distortion exceeds $U_2$ on the regions of T5 and T1S2.
  In four dimensions, a quadtree of rectangles covers the window of the aligned family.
  On each rectangle, a certified value at the center and a Lipschitz bound show that the distortion exceeds $U$.
\item \emph{Global minimum of the family.} Near the minimizer, the family distortion exceeds its minimum only to second order, so a cover with a fixed threshold must stop at some distance.
  For the family of C16\nobreakdash-2D, a tree with the corner bounds of the second step covers the region to which the symmetries reduce the parameters.
  It shows $\delta_2>U_2$ outside a box of half-width $1/20$ that contains the minimizer of this region.
  Inside this box, a second tree uses certified values of $\delta_2$ at the corners of its boxes, computed as in the proof of Theorem~\ref{thm:cert-planar}.
  It shows $\delta_2>\delta_2(\boldsymbol\theta^\ast)$ outside a box of half-width $1/1280$.
  On this last box the Hessian of $\delta_2$ is positive definite, so $\delta_2$ is strictly convex there, and its only minimizer in the box is an image of $\boldsymbol\theta^\ast$ under the symmetries.
  Elsewhere in the reduced region, the trees and the first step give $\delta_2>\delta_2(\boldsymbol\theta^\ast)$.
  In four dimensions the same semiconcavity holds: as a function of the shell radii $(a,b)$, $\delta-(a^2+b^2)/4$ is concave.
  A quadtree in the coordinates $(a,b)$ uses certified values of $\delta$ at the corners of its rectangles.
  It shows $\delta>U$ on the window outside a small box $\mathcal B$ in the coordinates $(a,\omega)$.
  On $\mathcal B$, a centered form shows that the Hessian of $\delta$ with respect to $(a,\omega)$ is positive definite.
  The centered form is the certified Hessian at the center of $\mathcal B$ plus enclosures of the third derivatives over $\mathcal B$ times the radius of $\mathcal B$.
  So $\delta$ is strictly convex on $\mathcal B$, which contains $(a^\ast,b^\ast)$, and $(a^\ast,b^\ast)$ is its only minimizer there.
  Outside $\mathcal B$, the quadtree and the first step give $\delta>U>\delta(a^\ast,b^\ast)$.
\end{enumerate}

\subsection{Local Optimality in the Unrestricted Problem}
\label{sec:local}
\begin{theorem}[Local optimality in the unrestricted problem; computer-assisted]\label{thm:local}
Let $p\in\{2,4,8,16\}$.
Then C16\nobreakdash-$p$D is a strict local minimizer of $\Delta$ over all sixteen-point codebooks in $\R^p$, modulo rotations: there is a neighborhood of the code in which every codebook that is not a rotation of it has larger distortion.
The same holds for C16\nobreakdash-16D among the sixteen-point codebooks of the hyperplane $H_0\cong\R^{15}$ that it spans, for the standard Gaussian of $H_0$.
More precisely, at C16\nobreakdash-$p$D the Hessian $\mathcal H$ of $\Delta$ with respect to all $16p$ coordinates of the codewords is positive semidefinite, and its kernel is spanned by the rotation directions $(A\mathbf c)_{\mathbf c\in C}$, where $A$ runs over the skew-symmetric $p\times p$ matrices and $\mathbf c$ over the codewords.
The kernel has dimension $1$, $6$, \KRotDimCross{} and \KRotDimSimplex{} for $p=2$, $4$, $8$ and $16$.
\end{theorem}

The four proofs enclose the Hessian with a formula that has one integral per facet of the Voronoi cells (Lemma~\ref{lem:hessian} in Appendix~\ref{app:hessian}).
Interval Cholesky factorizations (Appendix~\ref{sec:arithmetic}) then show that it is positive definite on a complement of the rotation directions.
Each code is a Lloyd fixed point (Section~\ref{sec:critical}), so Proposition~\ref{prop:strictmin} gives the theorem.

The codes differ in their facets.
For C16\nobreakdash-2D the facets are edges, so the integrals are the edge integrals of Appendix~\ref{sec:planar-cert}, enclosed over the enclosure box of $\boldsymbol\theta^\ast$.
The Cholesky pivots are at least $\FullHessPivot$ (Appendix~\ref{sec:planar-full-cert}).
The facets of C16\nobreakdash-4D are three-dimensional polyhedra.
The proof clips each of them to a cube, with a bound for the part outside.
Since $(a^\ast,b^\ast)$ is known only as intervals, the proof then encloses the clipped facet between two polytopes with rational data, whose vertices and faces are found in exact arithmetic.
By the divergence theorem, the Gaussian moments of such a polytope are integrals along its edges (Appendix~\ref{sec:full4-cert}).
For C16\nobreakdash-8D and C16\nobreakdash-16D all facets are equivalent under the symmetry group, so the Hessian depends on a few one-dimensional integrals and on $s^\ast$, which we enclose in Arb.
The Hessian of the squared error is $p$ times that of $\Delta$.
The least Cholesky pivots of its restriction to the complement are above \KHessPivotCross{} for C16\nobreakdash-8D and \KHessPivotSimplex{} for C16\nobreakdash-16D (Appendix~\ref{sec:k16-cert}).
The statement on $H_0$ is a local form of the case $p=15$ of Tarpey's conjecture (Section~\ref{sec:k16-family}).

In floating point, with an independent quadrature (Appendix~\ref{sec:planarquad}), the Hessian $\mathcal H$ at C16\nobreakdash-2D has one zero eigenvalue, for rotations, and 31 positive eigenvalues between $\PlanarEigLo$ and $\PlanarEigHi$.
The Hessian of $\delta_2$ has eigenvalues between $\PlanarFamEigLo$ and $\PlanarFamEigHi$.
In four dimensions, a floating-point quadrature over the Voronoi cells (Appendix~\ref{sec:hessquad}), independent of the one used for Theorem~\ref{thm:cert-local}, gives the population distortion $\Delta$, its gradient and its Hessian for sixteen-point codebooks with distinct codewords.
With it, Newton's method finds a critical point of $\delta$ inside the enclosure of $(a^\ast,b^\ast)$ in Theorem~\ref{thm:cert-local}.
There the Hessian of $\Delta$ has six eigenvalues of magnitude at most \HessZero, for the rotations, and 58 positive eigenvalues between $\HessEigLo$ and $\HessEigHi$.

\subsection{Multistart Searches}
\label{sec:searches}
In two, four and eight dimensions we also searched over all sixteen-point codebooks, in floating point.
The three observations of this subsection carry no guarantee.
Appendix~\ref{sec:planarquad} gives the protocol of the planar search.

\begin{observation}[Multistart search, two dimensions]\label{obs:planar}
We ran \PlanarSearchRuns{} local optimizations of all 32 coordinates from random, $k$-means++ and ring-structured starts.
Of these, \PlanarSearchHits{} reached C16\nobreakdash-2D, and none ended below it.
The next best end points have distortions $\PlanarNextA$, $\PlanarNextB$ (with fivefold symmetry) and $\PlanarNextC$.
In floating point they are local minima: their Hessians have one zero eigenvalue, for rotations, and 31 positive ones.
\end{observation}

Appendix~\ref{app:search} gives the protocol of the search in four dimensions and the fate of every run.
Each run is a Lloyd iteration on one of two fixed training samples of Gaussian points.
The \emph{sample distortion} of an end point is its distortion on an evaluation sample that is common to all runs.
We grouped the end points into clusters by sample distortion, norms and pairwise distances.
The sample distortion changes slightly when a codebook is rotated, so it cannot rank end points that differ only by a rotation.
In the clusters with the lowest sample distortion, we therefore refined the best end point of each training sample present in the cluster by Newton's method on the population distortion, computed as in Section~\ref{sec:local}.
We call the refined points \emph{polished}, and we attribute each run in these clusters to the polished point of its cluster and training sample.

\begin{observation}[Multistart search, four dimensions]\label{obs:search}
A multistart search with \SearchRuns{} local optimizations found no codebook with a smaller distortion than C16\nobreakdash-4D.
Of the \SearchRuns{} runs, \SearchMinimaRuns{} belong to the four minima of Table~\ref{tab:minima}.
At these four points the gradient is below $10^{-8}$ in every coordinate, and the 58 Hessian eigenvalues off the rotation directions are positive.
C16\nobreakdash-4D has the smallest distortion of the four.
Another \SearchOtherRuns{} runs belong to polished points whose population distortion exceeds that of C16\nobreakdash-4D by at least $\SearchOtherMinExcess$.
The remaining \SearchUnpolRuns{} runs ended in clusters that were not polished; their sample distortions all exceed $\SearchUnpolMin$.
Of the \SearchRandomRuns{} runs that started from random codebooks, \SearchRandomHits{} belong to C16\nobreakdash-4D.
\end{observation}

The observation mentions \SearchOtherRuns{} runs that belong to \SearchOtherPoints{} other polished points.
At these points the Newton iteration had not converged.
Restarted from these points and from displaced copies of them, the Lloyd iteration led to C16\nobreakdash-4D or to the minimum M3 of Table~\ref{tab:minima} in every restart that passed the same checks of the gradient and the Hessian (Appendix~\ref{app:search}).

\begin{table}[t]
\centering
\caption{Local Minima of the Gaussian Distortion Found by the Multistart Search}
\label{tab:minima}
\small
\begin{threeparttable}
\begin{tabular}{llccr}
\toprule
Minimum & Structure & $\Delta$ & Excess & Runs \\
\midrule
C16\nobreakdash-4D & origin, 6 axis points, 9 product points & 0.341563545085 & --- & 4215 \\
M2 & origin, simplex, 10 negated edge midpoints & 0.344701409943 & \num{3.14e-03} & 65 \\
M3 & no codeword at the origin; norms 1.563 to 1.815 & 0.345797292755 & \num{4.23e-03} & 645 \\
M4 & no codeword at the origin; norms 1.594 to 1.650 & 0.345985792660 & \num{4.42e-03} & 4 \\
 
\bottomrule
\end{tabular}
\tablenote{$\Delta$: population distortion.
Excess: $\Delta$ minus the value of C16\nobreakdash-4D.
Runs: number of runs attributed to the minimum (Observation~\ref{obs:search}); runs that ended in clusters that were not polished are not attributed.
M2 consists of the origin, the five vertices of a regular simplex and ten points in the directions of the negated midpoints of its edges.}
\end{threeparttable}
\end{table}

Appendix~\ref{app:search8} gives the protocol of the search in eight dimensions.

\begin{observation}[Multistart search, eight dimensions]\label{obs:search8}
We ran Lloyd's algorithm on a fixed sample of $2^{\LloydEightTrainExp}$ points of $N(0,I_8)$ from \LloydEightRuns{} $k$-means++ seedings.
In \LloydEightNear{} runs it ended at distortions within \LloydEightSpread{} of each other on this sample, and in one run it ended higher.
The \LloydEightKept{} best end points are cross-polytopes up to rotation and sampling error.
The best has distortion \LloydEightTest{} (standard error \LloydEightSe) on a fresh sample of $2^{\LloydEightTestExp}$ points, in agreement with \KCrossD{} for C16\nobreakdash-8D.
\end{observation}

\subsection{Higher Dimensions and Equal Norms}
\label{sec:higher}
Embedded in a larger space $\R^p$, C16\nobreakdash-8D and C16\nobreakdash-16D use only eight or sixteen of its coordinates.
By Flury's theorem~\cite[Theorem~3]{flury1990} (Section~\ref{sec:related-gauss}), sixteen optimal points use at most fifteen dimensions.
We therefore ask whether the codes stay locally optimal in $\R^p$ for larger $p$.
C16\nobreakdash-8D does not, and C16\nobreakdash-16D does.

\begin{proposition}[Cross-polytope in higher dimensions]\label{prop:cross-saddle}
Let $p\ge9$ and embed C16\nobreakdash-8D in $\R^8\subset\R^p$.
It is a Lloyd fixed point of $N(0,I_p)$, but not a local minimizer: the Hessian of the squared error has the eigenvalue $-1/56$.
The directions that move each antipodal pair $\pm s^\ast \mathbf e_j$ by the same vector $z_j\mathbf w$, where $\mathbf w\perp\R^8$ and $\sum_jz_j=0$, are eigenvectors for this eigenvalue.
\end{proposition}

\begin{corollary}[Simplex in higher dimensions; computer-assisted]\label{cor:simplex-allp}
For every $p\ge16$, C16\nobreakdash-16D, embedded in $\R^p$, is a strict local minimizer of $\Delta$ over all sixteen-point codebooks of $\R^p$, modulo rotations.
\end{corollary}

Both proofs (Appendix~\ref{app:k16}) split the Hessian in $\R^p$ into the Hessian in $\R^8$ or $\R^{16}$ and a block for the directions off that space.
By symmetry, this block depends on a single facet integral, and rotation invariance determines it exactly, because each code remains a Lloyd fixed point in $\R^p$.
For the simplex the block is positive semidefinite, and its kernel consists of the rotations that tilt the code out of $\R^{16}$.
Corollary~\ref{cor:simplex-allp} is therefore computer-assisted only through Theorem~\ref{thm:local}.

By Theorem~\ref{thm:local} and Proposition~\ref{prop:cross-saddle}, the cross-polytope is a local optimum only in its own dimension.
For every $p\ge9$ it is a saddle point of the squared error: translating the whole code by a vector $\mathbf w\perp\R^8$ raises the squared error by exactly $\|\mathbf w\|^2$.

The simplex spans fifteen dimensions in every $\R^p$.
Optimality of the simplex among all sixteen-point codebooks of $\R^{15}$ is the case $p=15$ of Tarpey's conjecture.
By the projection onto fifteen dimensions in the proof of Theorem~\ref{thm:cert-lower} (Appendix~\ref{app:lower}), it would imply that C16\nobreakdash-16D is optimal in $\R^{16}$.

Among codebooks whose codewords have equal norm, the optimality of the simplex follows from a recent unrefereed preprint.
Its Corollary~2.7 compares the mean maximum of a centered Gaussian vector with that of the regular simplex, when the covariance matrix is positive semidefinite with diagonal entries at most one~\cite{mulgund2026simplex}.

\begin{corollary}[Equal-norm codebooks; conditional on~\cite{mulgund2026simplex}]\label{cor:mulgund}
Let $K\ge2$, $p\ge K-1$ and $\mathbf X\sim N(0,I_p)$, and let $M_K=\sqrt{K/(K-1)}\,\E\max_{i\le K}Z_i$, where the $Z_i$ are independent standard normal.
Among codebooks of $K$ codewords of equal norm, the regular simplex of radius $M_K$ is the unique optimum up to orthogonal transformations.
Its squared error is $p-M_K^2$.
\end{corollary}

\begin{proof}
Let $C=\{s\mathbf v_1,\dots,s\mathbf v_K\}$ with unit vectors $\mathbf v_i$, not necessarily distinct, and $s\ge0$.
As in Proposition~\ref{prop:radius}, its squared error is $p+s^2-2s\,\E\max_i\langle \mathbf X,\mathbf v_i\rangle$, and $(\langle \mathbf X,\mathbf v_i\rangle)_i$ is centered Gaussian with the Gram matrix of the $\mathbf v_i$ as covariance.
By~\cite[Corollary~2.7]{mulgund2026simplex}, $\E\max_i\langle \mathbf X,\mathbf v_i\rangle\le M_K$, with equality exactly when this Gram matrix is that of a regular simplex of unit vectors.
Hence the squared error is at least $p+s^2-2sM_K=p-M_K^2+(s-M_K)^2$, and so at least $p-M_K^2$.
The squared error equals $p-M_K^2$ exactly for the simplex Gram matrix and $s=M_K$.
For $p\ge K-1$ such unit vectors exist, and two families with the same Gram matrix differ by an orthogonal map of $\R^p$.
\end{proof}

The author of~\cite{mulgund2026simplex} provides a Lean formalization, and a second preprint~\cite{su2026equality} also proves the equality case for $p=K-1$.
For $K=16$, $M_{16}=s^\ast=\KSimplexRadius$ is the radius of C16\nobreakdash-16D.
The corollary does not cover codebooks with codewords of different norms, such as C16\nobreakdash-4D with its codeword at the origin.

\subsection{Conjecture}
\label{sec:conjecture}
The lower bounds of Theorem~\ref{thm:cert-lower} leave gaps of at most \CertLowerTwoGap{} and \CertLowerFourGap{} in two and four dimensions.
We conjecture that the codes themselves are optimal there.

\begin{conjecture}\label{conj:global}
The optimal values are
\[
\Delta^\ast_{16,2}=\delta_2(\boldsymbol\theta^\ast)\approx\CertDTwo,\qquad
\Delta^\ast_{16,4}=\delta(a^\ast,b^\ast)\approx\CertDFour,
\]
where the enclosures of Theorems~\ref{thm:cert-planar} and~\ref{thm:cert-local} fix the values rounded to eleven and ten decimals.
Up to orthogonal transformations, C16\nobreakdash-2D is the unique optimal sixteen-point quantizer of $N(0,I_2)$, and C16\nobreakdash-4D is the unique optimal sixteen-point quantizer of $N(0,I_4)$.
\end{conjecture}

A proof by branch and bound over the 31 or 58 effective dimensions is out of reach.
Such a proof needs a compact search domain.
Even with one, ten subdivisions per dimension would give $10^{31}$ or $10^{58}$ boxes.

The other route is a sharper lower bound.
One way to sharpen the shell-wise relaxation of Section~\ref{sec:lower} is to use the shapes of the cells.
A moment theorem does this: it bounds a sum of moments of the cells of a partition from below.
We expect a proof of the conjecture in four dimensions to require a moment inequality for partitions of the three-sphere into about fifteen cells.
Fifteen is the number of nonzero codewords of C16\nobreakdash-4D: the cell of the origin is bounded, so a sphere of large radius around the origin meets only the cells of the nonzero codewords.
Such an inequality would be a three-dimensional analogue of Fejes T\'oth's planar sum-of-moments theorem~\cite{gruber2004}, and it is open.

One published value lies below the conjectured optimum in two dimensions.
The BlockQuant codec~\cite[Appendix~H.1]{ann2026blocksphere} reports $\BqPubTwo$ as the Gaussian distortion of a planar sixteen-point codebook from Lloyd's algorithm.
This value is \BqPubTwoGap{} below $\delta_2(\boldsymbol\theta^\ast)$.
If this were the Gaussian distortion of a sixteen-point codebook, the planar part of Conjecture~\ref{conj:global} would be false.
The value contradicts no theorem of the paper: C16\nobreakdash-2D is certified as optimal only within its symmetry class and as a local minimizer, and the value lies above the lower bound of Theorem~\ref{thm:cert-lower}.
We could not reproduce the value.
None of the codebooks that we evaluated or found in the search of Observation~\ref{obs:planar} has a Gaussian distortion below $\delta_2(\boldsymbol\theta^\ast)$ (Appendix~\ref{sec:bq-value}).

\begin{table}[t]
\centering
\caption{Status of the Optimality Statements for the Gaussian Source}
\label{tab:optimality}
\footnotesize
\setlength{\tabcolsep}{3pt}
\begin{threeparttable}
\begin{tabular}{@{}p{0.27\textwidth}llll@{}}
\toprule
Statement & C16\nobreakdash-2D & C16\nobreakdash-4D & C16\nobreakdash-8D & C16\nobreakdash-16D \\
\midrule
Lower bound on the optimal distortion & certified (Thm.~\ref{thm:cert-lower}) & certified (Thm.~\ref{thm:cert-lower}) & certified (Thm.~\ref{thm:cert-lower}) & certified (Thm.~\ref{thm:cert-lower}) \\
Symmetry group & order 6 (Thm.~\ref{thm:sym2}) & order 72 (Thm.~\ref{thm:sym}) & $B_8$ (Thm.~\ref{thm:k16-sym}) & $S_{16}\times\{I,\varrho\}$ (Thm.~\ref{thm:k16-sym}) \\
Families of 16 distinct points with this symmetry & 3 (Thm.~\ref{thm:classify2}) & 2 (Thm.~\ref{thm:classify}) & 1 (Thm.~\ref{thm:k16-sym}) & 1, and collinear sets (Thm.~\ref{thm:k16-sym}) \\
Optimal among 16 distinct points with this symmetry & certified (Thm.~\ref{thm:symopt}) & certified (Thm.~\ref{thm:symopt}) & Thm.~\ref{thm:symopt} & Thm.~\ref{thm:symopt} \\
Strict local minimum in all coordinates, modulo rotations & certified (Thm.~\ref{thm:local}) & certified (Thm.~\ref{thm:local}) & certified (Thm.~\ref{thm:local}) & certified (Thm.~\ref{thm:local}) \\
Best in a multistart search & observed (Obs.~\ref{obs:planar}) & observed (Obs.~\ref{obs:search}) & observed (Obs.~\ref{obs:search8}) & -- \\
Global optimality & Conj.~\ref{conj:global} & Conj.~\ref{conj:global} & open & Tarpey's conjecture ($p=15$) \\
\bottomrule
\end{tabular}
\tablenote{``Certified'': a computer-assisted theorem.
``Observed'': a numerical observation without guarantee.
A theorem, proposition or corollary number alone marks a proof that needs no computer.
``--'': no search was run.
$B_8$, $S_{16}$ and $\varrho$ are defined in Section~\ref{sec:groups}, which also treats the collinear sets; Section~\ref{sec:higher} treats Tarpey's conjecture; Section~\ref{sec:open} lists the open cases.}
\end{threeparttable}
\end{table}

\section{Discussion and Conclusion}
\label{sec:discussion}

The results suggest that small optimal Gaussian quantizers are symmetric, as Flury observed numerically~\cite{flury1990}.
For three points this is now a theorem (Theorem~\ref{thm:triangle}).
For sixteen points in two and four dimensions, the results of independent numerical optimizations lie close to the symmetric C16 codes, but global optimality over all sixteen-point codebooks remains a conjecture in both cases.
Table~\ref{tab:optimality} separates what has a proof that needs no computer, what is certified and what is only observed.

The distortion gain over scalar quantization comes from quantizing blocks jointly, not from the C16 codes in particular.
For the Gaussian source at two bits per dimension, an unconstrained Lloyd codebook is \LloydTwoExcessCb{} above C16\nobreakdash-2D, and the published RSLM2 table is \RslmTwoExcessCb{} (\RslmTwoGapPct) above it.
At one bit per dimension, an unconstrained Lloyd codebook and the RSLM1 table reach the same population distortion as C16\nobreakdash-4D to within \WithinFour{} (\WithinFourPct; 95\% intervals of paired differences, Appendix~\ref{sec:distortion}).
What the codes add is twofold: a specification by a few numbers, and codebooks whose optimality properties can be analyzed.

\subsection{Limitations}
\begin{itemize}
  \item \textbf{Dimension.} The parameters are tuned to the Gaussian limit, which a block reaches only as the vector dimension $D\to\infty$ (Appendix~\ref{sec:block}).
    At finite $D$, a block follows the exact marginal.
    There we measure the loss of using the Gaussian parameters instead of the best family parameters that we found for that $D$ (Tables~\ref{tab:radii} and~\ref{tab:planar-params}).
    For C16\nobreakdash-2D this loss is below \PlanarLossLargeUp{} per dimension at the tested $D\ge128$ but reaches \PlanarLossSixteen{} at $D=16$.
    For C16\nobreakdash-4D it is below $10^{-7}$ per dimension at every tested $D\ge16$.
    We did not study smaller $D$, where other configurations may compete.
  \item \textbf{Downstream use.} We compare distortions only and do not evaluate downstream tasks such as nearest-neighbor search.
    Our statements on the exact marginal assume a Haar rotation, which structured random rotations are not (Appendix~\ref{sec:block}).
  \item \textbf{Codebook size.} The distortion comparisons include only codebooks with at most sixteen codewords per block.
    At two bits per dimension, BlockQuant with its default block size $p=3$ uses sixty-four codewords and reports a Gaussian-limit distortion of about $0.101$~\cite{ann2026blocksphere}, below that of C16\nobreakdash-2D.
    At the same rate, QTIP~\cite[Table~1]{tseng2024qtip} reports about $0.089$ for the E8P codebook of QuIP\#~\cite{tseng2024quipsharp}, which has $2^{16}$ codewords in eight dimensions, and about $0.069$ for trellis codes, which encode a sequence of 256 coordinates with the Viterbi algorithm.
    Larger codebooks and trellis codes are a better choice when four-bit codes are not required.
  \item \textbf{Computer-assisted proofs.}
    Section~\ref{sec:computer} states what the validated computations rely on.
    Appendix~\ref{sec:crosschecks} compares the enclosures with independent floating-point computations.
    All reference values of the distortion lie in their enclosures.
    Floating-point reference values of the derivatives lie outside their enclosures, by at most \CrossGradGapCoin{}, at \CrossGradMiss{} pairs of radii: the six-decimal parameters of C16\nobreakdash-4D and a pair with coincident shells.
    We attribute this to the quadrature error of the reference derivatives: with a finer reference rule, all of them lie inside their enclosures.
\end{itemize}

\subsection{Open Problems}
\label{sec:open}
\begin{itemize}
  \item \textbf{Global optimality for sixteen points.} Conjecture~\ref{conj:global} is open, and so is the global optimality of C16\nobreakdash-8D.
    The global optimality of C16\nobreakdash-16D is the case $p=15$ of Tarpey's conjecture.
    Section~\ref{sec:conjecture} discusses what a proof in four dimensions would need.
  \item \textbf{More points, higher dimensions.} The proof of Theorem~\ref{thm:triangle} does not extend to the four-point cases of~\cite[Section~V]{gou2026threepoint}.
    A validated search over all Voronoi partitions is possible in principle for four points in the plane, where generic Voronoi partitions have two or three vertices and seven parameters after rotation.
    For $p\ge3$, Tarpey's conjecture~\cite{tarpey1998} is open, starting with the regular tetrahedron in $\R^3$.
\end{itemize}

\subsection{Conclusion}
\label{sec:conclusion}
The optimal three-point quantizer of $N(0,I_p)$ is known: its proof rests on a dual bound (Lemma~\ref{lem:dual}) with a tight $\lambda$~\cite{gou2026threepoint}.
For sixteen points we know no tight $\lambda$, but the same bound gives certified lower bounds for all codebooks.
For the Gaussian source, no sixteen-point codebook improves on the explicit codes in dimensions $2$, $4$, $8$ and $16$ by more than \KMaxGap{}.
Each of the four codes is the unique optimum, up to orthogonal transformations, among the codebooks of sixteen distinct points with its symmetry (Theorem~\ref{thm:symopt}).
It is also a strict local minimizer of the unrestricted problem, modulo rotations (Theorem~\ref{thm:local}).
The proofs use validated computation, except for the optimality of C16\nobreakdash-8D and C16\nobreakdash-16D within their symmetry classes.
We conjecture that C16\nobreakdash-2D and C16\nobreakdash-4D are optimal (Conjecture~\ref{conj:global}).
For vector compression, the four codes are explicit four-bit codebooks for blocks of two, four, eight and sixteen coordinates.

\appendices
\section{Proofs for Section~\ref{sec:optimality}}
\label{app:proofs}

Throughout, $\mathbf X\sim N(0,I_p)$, with $p$ as in each statement, unless a statement or its proof says otherwise.
We write $e_C(\mathbf x)=\min_{\mathbf c\in C}\|\mathbf x-\mathbf c\|^2$ for the squared distance to the nearest codeword and $\bar\Delta(C)=\E\,e_C(\mathbf X)=p\Delta(C)$ for the squared error.
The cell $\mathcal V_{\mathbf c}$ of a codeword $\mathbf c$ has mass $w_{\mathbf c}=\Pr(\mathbf X\in\mathcal V_{\mathbf c})$ and first moment $\mathbf m_{\mathbf c}=\E[\mathbf X\mathbf 1\{\mathbf X\in\mathcal V_{\mathbf c}\}]$.

\subsection{Standard Facts}
\label{app:standard}

\begin{lemma}[Standard facts]\label{lem:standard}
Let $K\ge1$ and $p\ge1$.
(i) The infimum of $\bar\Delta(C)$ over all codebooks $C$ with at most $K$ distinct points is attained, and every minimizer has exactly $K$ distinct points.
(ii) Every cell of a minimizer has positive mass and every codeword is the centroid of its cell.
(iii) On $K$-tuples of distinct points, $\bar\Delta$ is continuously differentiable with $\nabla_{\mathbf c}\bar\Delta=2(w_{\mathbf c}\mathbf c-\mathbf m_{\mathbf c})$.
\end{lemma}
\begin{proof}
Parts (i)--(iii) hold for every absolutely continuous law with a finite second moment.
These are standard: (i) is shown in~\cite[Theorem~4.12]{grafluschgy2000} (see also~\cite{pollard1982}), (ii) in~\cite[Theorem~4.1]{grafluschgy2000}, and (iii) follows from~\cite[Lemma~4.10]{grafluschgy2000} and the continuity of $(w_{\mathbf c},\mathbf m_{\mathbf c})$ in $C$.
\end{proof}

\subsection{Lower Bounds}
\label{app:lower}

\begin{proof}[Proof of Theorem~\ref{thm:cert-lower}]
We certify the bound for $p=2,4,8,15$ and pass from $15$ to $16$ by projection at the end.
For these $p$ we use the bound of Section~\ref{sec:lower}, which holds for every threshold function $\lambda$.
For each $p$ we fix $\lambda$, bound $\E\lambda(R)$ from below, and bound $\sup_tW_\lambda(t)$ from above by a number $S$: by bisection on an interval $[0,t_{\max}]$, and by a tail bound for $t\ge t_{\max}$.
We bound the two terms in the ball arithmetic of Arb~\cite{johansson2017arb} (Appendix~\ref{sec:arithmetic}).

\emph{The threshold function.} We take $\lambda$ piecewise linear on equally spaced knots from $0$ and constant beyond the last knot: \CapKnotsTwo{} knots with spacing $\CapSpacingTwo$ for $p=2$, \CapKnotsFour{} knots with spacing $\CapSpacingFour$ for $p=4$, and \KCapKnotsEight{} and \KCapKnotsFifteen{} knots with spacing $0.1$ for $p=8$ and $p=15$.
The knot values come from a floating-point maximization of the dual bound and are stored with the code.
This maximization is not part of the proof.

\emph{The first term.} The mean $\E\lambda(R)$ is a sum of integrals over the knot intervals, plus $\lambda(r_n)\Pr(R\ge r_n)$ for the constant part beyond the last knot $r_n$.

\emph{The second term on $[0,t_{\max}]$.} Let
\[
W_\lambda(t,\tau)=\E\big(\lambda(R)-R^2+2tX_1-\tau\big)_+ ,
\]
where $X_1=\langle \mathbf X,\mathbf e_1\rangle$, so that $W_\lambda(t)=W_\lambda(t,t^2)$.
This function is convex in $t$ for fixed $\tau$, as the mean of the positive part of an affine function of $t$.
It is even in $t$, because $(X_1,R)$ and $(-X_1,R)$ have the same distribution.
A convex even function is nondecreasing on $[0,\infty)$, so $W_\lambda(t,\tau)$ is nondecreasing in $t\ge0$.
It is nonincreasing in $\tau$.
Hence, for $0\le t_1\le t\le t_2$,
\[
W_\lambda(t)=W_\lambda(t,t^2)\le W_\lambda(t_2,t^2)\le W_\lambda(t_2,t_1^2) .
\]
We bisect $[0,t_{\max}]$ until $W_\lambda(t_2,t_1^2)\le S$ on every interval $[t_1,t_2]$.
We take $S$ to be the floating-point maximum of $W_\lambda$ plus $\CapSlack$.

Let $u$ be the first coordinate of $\mathbf X/R$, so that $X_1=Ru$.
The point $\mathbf X/R$ is uniform on $S^{p-1}$ and independent of $R$.
With $\Upsilon(d,g)=\E(du-g)_+$, the value $W_\lambda(t_2,t_1^2)$ is therefore the integral over $r$ of $\Upsilon(2rt_2,\ r^2+t_1^2-\lambda(r))$ against the density of $R$.
We have $\Upsilon(d,g)=0$ for $g\ge d$ and $\Upsilon(d,g)=-g$ for $g\le-d$.
Otherwise, with $\cos\theta=g/d$,
\[
\Upsilon(d,g)=\frac d\pi\big(\sin\theta-\theta\cos\theta\big)\ \ (p=2),\qquad
\Upsilon(d,g)=d\Big(\frac{2}{3\pi}\sin^3\theta-\frac{\cos\theta}{\pi}\big(\theta-\sin\theta\cos\theta\big)\Big)\ \ (p=4).
\]
In general, $u$ has the density $c_p(1-u^2)^{(p-3)/2}$ on $[-1,1]$ with $c_p=\Gamma(\tfrac p2)/(\Gamma(\tfrac{p-1}2)\sqrt\pi)$, and $\Upsilon(d,g)=d\,c_p\int_{\cos\theta}^1(u-\cos\theta) (1-u^2)^{(p-3)/2}\,du$.
For $p=8$ this is $d\,\tfrac{16}{5\pi}\big(\tfrac17\sin^7\theta-\cos\theta\int_0^\theta\sin^6\big)$, with $\int_0^\theta\sin^6=\tfrac5{16}\theta-\sin\theta\cos\theta\,(\tfrac16\sin^4\theta+\tfrac5{24}\sin^2\theta+\tfrac5{16})$.
For $p=15$ it is $d$ times a polynomial of degree 14 in $\cos\theta$ with rational coefficients.
The density of $R$ is $r^{p-1}e^{-r^2/2}/(2^{p/2-1}\Gamma(p/2))$, and $\Pr(R\ge q)$ is $e^{-q^2/2}\sum_{k<p/2}(q^2/2)^k/k!$ for even $p$ and $\mathrm{erfc}(q/\sqrt2)+\sqrt{2/\pi}\,e^{-q^2/2}\sum_{j=1}^{(p-1)/2}q^{2j-1}/(2j-1)!!$ for odd $p$.

We integrate between consecutive knots, and from $r_n$ to a point beyond $t_2+\sqrt{t_2^2+\lambda(r_n)-t_1^2}$, where $g\ge d$ and the integrand vanishes.
We use the rigorous integrator of Arb~\cite{johansson2018integration} at \CapPrec{} bits (Appendix~\ref{sec:arithmetic}).
Our integrand is not analytic where $g=\pm d$.
On a complex neighborhood, the program evaluates the formula of the case that holds on its real part.
It reports the neighborhood as not analytic if it cannot decide the case, or if a square root or a logarithm in the evaluation of the formula meets a branch cut there.
The integrator then bisects.
On a real interval, the program uses the bounds $\Upsilon(d_{\min},g_{\max})\le\Upsilon(d,g)\le\Upsilon(d_{\max},g_{\min})$, where $d=2rt_2\ge0$.
These bounds hold because $\Upsilon$ is nonincreasing in $g$ and nondecreasing in $d\ge0$: like $W_\lambda(t,\tau)$ in $t$, it is convex in $d$, and it is even in $d$ because $u$ and $-u$ have the same distribution.

\emph{The second term for $t\ge t_{\max}$.} The inequality $\lambda(r)-\|\mathbf x-t\mathbf e_1\|^2\le\lambda_{\max}-(r-t)^2$ with $\lambda_{\max}=\max\lambda$ shows that the integrand of $W_\lambda(t)$ is at most $\lambda_{\max}$ and is positive only if $R>t-\sqrt{\lambda_{\max}}$.
So $W_\lambda(t)\le\lambda_{\max}\Pr(R\ge t-\sqrt{\lambda_{\max}})$.
The right side is nonincreasing in $t$, and we choose $t_{\max}$ so that it is below $S$ at $t=t_{\max}$.
Hence $W_\lambda(t)<S$ for all $t\ge t_{\max}$.

\emph{The bounds.} For $p=2$ we obtain $\E\lambda(R)\ge\CapMeanTwo$ and $\sup_tW_\lambda(t)\le\CapSupTwo$, with $t_{\max}=\CapTTwo$ and \CapIntervalsTwo{} intervals.
For $p=4$ we obtain $\E\lambda(R)\ge\CapMeanFour$ and $\sup_tW_\lambda(t)\le\CapSupFour$, with $t_{\max}=\CapTFour$ and \CapIntervalsFour{} intervals.
For $p=8$ we obtain $\E\lambda(R)\ge\KCapMeanEight$ and $\sup_tW_\lambda(t)\le\KCapSupEight$, with $t_{\max}=\KCapTEight$; for $p=15$, $\E\lambda(R)\ge\KCapMeanFifteen$ and $\sup_tW_\lambda(t)\le\KCapSupFifteen$, with $t_{\max}=\KCapTFifteen$.
Dividing $\E\lambda(R)-16\sup_tW_\lambda(t)$ by $p$ gives the bounds for $p=2,4,8$ and $\Delta^\ast_{16,15}\ge\KLowerFifteen$.

\emph{From 15 to 16 dimensions.} We follow the proof of Theorem~3 of Flury~\cite{flury1990}.
Let $p\ge16$ and let $C$ be a codebook of sixteen points in $\R^p$.
Let $V$ be the linear span of the differences of its codewords, so $\dim V\le15$, and let $\Pi$ be the orthogonal projection onto $V$.
The vector $\mathbf c_\perp=(I-\Pi)\mathbf c$ is the same for all $\mathbf c\in C$.
For every $\mathbf c\in C$, $\|\mathbf x-\mathbf c\|^2=\|\mathbf x-\Pi\mathbf c\|^2-2\langle\mathbf x,\mathbf c_\perp\rangle+\|\mathbf c_\perp\|^2$, and the last two terms do not depend on $\mathbf c$.
So a codeword $\mathbf c$ is nearest to $\mathbf x$ in $C$ exactly when $\Pi \mathbf c$ is nearest to $\mathbf x$ in $\Pi C$, and $\E \mathbf X=0$ gives
\[
\E\min_{\mathbf c\in C}\|\mathbf X-\mathbf c\|^2=\E\min_{\mathbf c\in C}\|\mathbf X-\Pi \mathbf c\|^2+\|\mathbf c_\perp\|^2 .
\]
So projecting $C$ onto $V$ does not increase the squared error.
Choose a $15$-dimensional linear subspace $\mathcal T\supseteq V$.
The projection of $\mathbf X$ onto $\mathcal T$ is standard Gaussian in $\mathcal T$, and the squared error of $\Pi C$ is $p-15$ plus its squared error in $\mathcal T$ for this projection.
Hence $p\,\Delta^\ast_{16,p}\ge p-15+15\,\Delta^\ast_{16,15}$.
With the unrounded value $(\E\lambda(R)-16\sup_tW_\lambda(t))/15$ for $p=15$, this gives the bound for $p=16$.

The two runs for $p=2,4$ together take about \CapCertMinutes{}~min on one core, and the two for $p=8,15$ together less than \KCapMinutes{}~min.
\end{proof}

The following theorem is not needed for the proof of Theorem~\ref{thm:cert-lower}.
It shows that the bound used there is the dual of a shell-wise relaxation, which Section~\ref{sec:lower} uses to explain the remaining gap.

\begin{theorem}[Shell-wise cap relaxation]\label{thm:cap}
Let $p\ge2$, and let $\mathbf X=R\boldsymbol\Theta$, where $\boldsymbol\Theta$ is uniform on $S^{p-1}$ and independent of $R\ge0$, and $\E R^2<\infty$.
Let $\sigma$ be the normalized surface measure on $S^{p-1}$, and let $\mathcal C_p(\alpha)=\int_{\mathrm{cap}(\alpha)}(1-\langle \mathbf v,\mathbf e\rangle)\,d\sigma(\mathbf v)$, where $\mathrm{cap}(\alpha)$ is a spherical cap of measure $\alpha$ centered at the unit vector $\mathbf e$.
For every codebook $C=\{\mathbf c_1,\dots,\mathbf c_K\}$ with norms $t_i=\|\mathbf c_i\|$,
\[
\E\,e_C(\mathbf X)\ \ge\ \E_R\ \min_{\boldsymbol\alpha\in\mathcal S_K}\ \sum_{i=1}^K\Big[\alpha_i(R-t_i)^2+2Rt_i\,\mathcal C_p(\alpha_i)\Big],
\]
where $\mathcal S_K$ is the probability simplex.
For every threshold function $\lambda$, measurable on $[0,\infty)$ with $\E|\lambda(R)|<\infty$,
\[
\E\,e_C(\mathbf X)\ \ge\ \E\lambda(R)-K\sup_{t\ge0}\E_R\,h(\lambda(R),R,t),\qquad
h(\lambda,r,t)=\sup_{\alpha\in[0,1]}\big[\alpha(\lambda-(r-t)^2)-2rt\,\mathcal C_p(\alpha)\big].
\]
\end{theorem}
\begin{proof}
For $\mathbf x=r\mathbf v$ and $\hat{\mathbf c}_i=\mathbf c_i/t_i$ (any unit vector if $t_i=0$), $\|\mathbf x-\mathbf c_i\|^2=(r-t_i)^2+2rt_i(1-\langle \mathbf v,\hat{\mathbf c}_i\rangle)$.
For $r\ge0$, let $A_i(r)$ be the set of $\mathbf v$ for which $\mathbf c_i$ is a nearest codeword to $r\mathbf v$ and no $\mathbf c_j$ with $j<i$ is.
These sets partition the sphere.
Let $\alpha_i(r)$ be their measures.
Since $\boldsymbol\Theta$ is uniform and independent of $R$, and by the formula for $\|\mathbf x-\mathbf c_i\|^2$ above,
\begin{align*}
\E[e_C(\mathbf X)\mid R=r]&=\sum_{i=1}^K\int_{A_i(r)}\|r\mathbf v-\mathbf c_i\|^2\,d\sigma(\mathbf v)\\
&=\sum_{i=1}^K\Big[\alpha_i(r)(r-t_i)^2+2rt_i\int_{A_i(r)}(1-\langle \mathbf v,\hat{\mathbf c}_i\rangle)\,d\sigma(\mathbf v)\Big].
\end{align*}
The last integral is at least $\mathcal C_p(\alpha_i(r))$, because among sets of a given measure the integral of a decreasing function of $\langle \mathbf v,\hat{\mathbf c}_i\rangle$ is smallest on the cap of that measure centered at $\hat{\mathbf c}_i$.
Sakrison~\cite[Section~I]{sakrison1968} uses the same fact on a single sphere.
Summing over $i$ and minimizing over $\boldsymbol\alpha$ bounds the conditional mean from below.
Its mean over $R$ is the squared error $\E\,e_C(\mathbf X)$, which gives the first bound.

For the second bound, let $\lambda$ be real.
By the definition of $h$, each term of the inner sum satisfies $\alpha_i(r-t_i)^2+2rt_i\,\mathcal C_p(\alpha_i)\ge\lambda\alpha_i-h(\lambda,r,t_i)$.
Summing over $i$ with $\sum_i\alpha_i=1$ (weak duality for this constraint) gives the lower bound $\lambda-\sum_ih(\lambda,r,t_i)$ on the inner minimum.
We take $\lambda=\lambda(R)$, integrate, and bound each term from above by its supremum over $t$.
The integrals exist: the inner minimum is continuous in $r$ and nonnegative, and $0\le h(\lambda,r,t)\le\lambda_+$.
\end{proof}

The second bound of Theorem~\ref{thm:cap} is the bound of Lemma~\ref{lem:dual} with each term replaced by its supremum.
Indeed, for a cap of measure $\alpha$ centered at $\mathbf e$,
\[
\alpha\big(\lambda-(r-t)^2\big)-2rt\,\mathcal C_p(\alpha)
=\int_{\mathrm{cap}(\alpha)}\big(\lambda-\|r\mathbf v-t\mathbf e\|^2\big)\,d\sigma(\mathbf v).
\]
The integrand increases with $\langle \mathbf v,\mathbf e\rangle$, so the supremum over $\alpha$ is the integral of its positive part over the sphere.
Hence $\E_R\,h(\lambda(R),R,t)=W_\lambda(t)$.

\subsection{Symmetric Codebooks}
\label{app:symmetric}

\begin{proof}[Proof of Theorem~\ref{thm:symcrit}]
The proof computes the gradient of $\bar\Delta(\mathbf y)$ by the chain rule from the gradient $2(w_{\mathbf c}\mathbf c-\mathbf m_{\mathbf c})$ in all coordinates (Lemma~\ref{lem:standard}(iii)).
The first step shows that the points stay distinct, so that this formula applies.
The second shows that the cells of one orbit are images of each other under $G$, so all codewords of an orbit contribute the same term.
The third adds these terms: the gradient with respect to $\mathbf y_j$ is a positive multiple of $w_{\mathbf y_j}\mathbf y_j-\mathbf m_{\mathbf y_j}$, which vanishes exactly when $\mathbf y_j$ is the centroid of its cell.

\emph{Distinct points.} For $\mathbf y$ near $\mathbf y^0$ in the product of the fixed subspaces, $G_{\mathbf y_j}=G_{\mathbf y^0_j}$ for every $j$.
Indeed, every $h\in G_{\mathbf y^0_j}$ fixes $\mathbf y_j$, because $\mathbf y_j$ lies in $\mathrm{Fix}(G_{\mathbf y^0_j})$.
Conversely, since $G$ is finite, every $h$ that moves $\mathbf y^0_j$ also moves all points near $\mathbf y^0_j$.
So the orbits keep their sizes.
Since the orbits $G\mathbf y^0_j$ are disjoint, by continuity the points of $C(\mathbf y)$ stay distinct.

\emph{Equivariance.} Each $g\in G$ permutes $C(\mathbf y)$ and maps the Voronoi cell of $\mathbf c$ onto that of $g\mathbf c$.
Since $g\mathbf X$ has the law of $\mathbf X$, the masses and first moments of the cells satisfy $w_{g\mathbf c}=w_{\mathbf c}$ and $\mathbf m_{g\mathbf c}=g\,\mathbf m_{\mathbf c}$.
For $h\in G_{\mathbf y_j}$ this gives $\mathbf m_{\mathbf y_j}=h\,\mathbf m_{\mathbf y_j}$, so $\mathbf m_{\mathbf y_j}$ lies in $\mathrm{Fix}(G_{\mathbf y_j})$.

\emph{The gradient.} The codewords of the orbit $G\mathbf y_j$ are the points $g\mathbf y_j$, one for each coset $gG_{\mathbf y_j}$.
Since the points of $C(\mathbf y)$ are distinct by the first step, $\nabla_{\mathbf c}\bar\Delta=2(w_{\mathbf c}\mathbf c-\mathbf m_{\mathbf c})$ by Lemma~\ref{lem:standard}(iii), which holds for every law with a density and a finite second moment.
For $\mathbf v\in\mathrm{Fix}(G_{\mathbf y_j})$, moving $\mathbf y_j$ in the direction $\mathbf v$ moves each codeword $g\mathbf y_j$ in the direction $g\mathbf v$, which depends only on the coset $gG_{\mathbf y_j}$ because $G_{\mathbf y_j}$ fixes $\mathbf v$.
The derivative of $\bar\Delta(\mathbf y)$ in the direction $\mathbf v$ of $\mathbf y_j$ is therefore
\[
\sum_{gG_{\mathbf y_j}}\langle\nabla_{g\mathbf y_j}\bar\Delta,\,g\mathbf v\rangle=\sum_{gG_{\mathbf y_j}}\langle g^\top\nabla_{g\mathbf y_j}\bar\Delta,\,\mathbf v\rangle
=2\,|G\mathbf y_j|\,\langle w_{\mathbf y_j}\mathbf y_j-\mathbf m_{\mathbf y_j},\,\mathbf v\rangle .
\]
The last equality holds because $g$ is orthogonal and, by the second step, $w_{g\mathbf y_j}=w_{\mathbf y_j}$ and $\mathbf m_{g\mathbf y_j}=g\,\mathbf m_{\mathbf y_j}$.
Both $\mathbf y_j$ and $\mathbf m_{\mathbf y_j}$ lie in $\mathrm{Fix}(G_{\mathbf y_j})$, so the gradient of $\bar\Delta$ with respect to $\mathbf y_j$ is $2|G\mathbf y_j|(w_{\mathbf y_j}\mathbf y_j-\mathbf m_{\mathbf y_j})$.
Distinct codewords have cells with nonempty interior, and the density is positive, so $w_{\mathbf c}>0$.
Hence $\nabla\bar\Delta(\mathbf y)=0$ exactly when every $\mathbf y_j$ is the centroid of its cell, and, by equivariance, exactly when every codeword is.
Then $\nabla_{\mathbf c}\bar\Delta=0$ for every codeword $\mathbf c$.
\end{proof}

\begin{proof}[Proof of Theorem~\ref{thm:sym2}]
Here $p=2$.
We first prove the equivalence in the statement.
The mirror lines of $D_3$ are the lines $\R \mathbf u_j$.
The nine triangle points $s_k\mathbf u_j$ are nonzero and distinct exactly when $s_0,s_1,s_2$ are nonzero and distinct, because two different vectors among $\mathbf u_0,\mathbf u_1,\mathbf u_2$ are linearly independent.
The six points $\mathcal R_j\mathbf w$ and $\mathcal R_j\mathcal F\mathbf w$ are the images of $\mathbf w$ under the six elements of $D_3$.
They are distinct exactly when only the identity of $D_3$ fixes $\mathbf w$.
The rotations $\mathcal R_1$ and $\mathcal R_2$ fix only the origin, and each reflection in $D_3$ fixes exactly the points of its mirror line.
So the six points are distinct exactly when $\mathbf w$ lies off the mirror lines.
In that case all six lie off the mirror lines, because $D_3$ permutes these lines, whereas the origin and the triangle points lie on them.
So the sixteen points are distinct exactly when $s_0,s_1,s_2$ are nonzero and distinct and $\mathbf w$ lies off the mirror lines.

Now let the sixteen points be distinct.
We show that their isometry group is $D_3$.
The codewords sum to zero, so every isometry permuting them fixes the origin and is orthogonal.
The codewords span $\R^2$, because $s_0\ne0$ and $\mathbf u_0,\mathbf u_1$ are linearly independent.
So each of these isometries is determined by the permutation that it induces on the codewords, and there are only finitely many of them.
The rotation $\mathcal R_1$ and the reflection $\mathcal F$ preserve $\Ct(\mathbf s,\mathbf w)$, so the isometry group is a finite subgroup of $O(2)$ that contains $D_3$.
A finite subgroup of $O(2)$ that contains a reflection is dihedral, so the isometry group is a dihedral group $D_{3m}$.
Its orbits on nonzero points have $3m$ or $6m$ elements.
The fifteen nonzero codewords form a union of such orbits, so $3m$ divides $15$ and $m\in\{1,5\}$.
Suppose that $m=5$.
Then orbits of size $6m=30$ cannot occur, so the fifteen nonzero codewords form one orbit of size $15$, a regular $15$-gon.
Each mirror line of $D_{15}$ contains exactly one of its vertices.
So the three mirror lines of $D_3$, which are mirror lines of $D_{15}$, contain only three nonzero codewords.
But they contain the nine triangle points of $\Ct(\mathbf s,\mathbf w)$.
Hence $m=1$.

It remains to find the stabilizers.
A triangle point $s_k\mathbf u_j$ is fixed by the reflection in the line $\R \mathbf u_j$, whose fixed subspace is that line.
A point of the six-point orbit lies off the mirror lines and is fixed only by the identity.
\end{proof}

\begin{proof}[Proof of Theorem~\ref{thm:classify2}]
Here $p=2$, and it suffices to treat $Q=I$, because $Q$ maps the $D_3$-invariant sets onto the $QD_3Q^{-1}$-invariant sets.
The stabilizer of a point is $D_3$ for the origin, the group generated by one reflection for nonzero points on the three mirror lines $\R \mathbf u_j$, and trivial otherwise.
So the orbits have sizes 1, 3 (the triangles $\{s\mathbf u_j\}$, $s\ne0$) and 6.
Only the origin has an orbit of size 1, and 3 does not divide 16, so the origin belongs to the set.
Writing $16=1+3n_3+6n_6$ forces $n_3$ to be odd and gives $(n_3,n_6)\in\{(5,0),(3,1),(1,2)\}$.
These are the families T5, T3S1 and T1S2.
Each triangle has one signed radius, and each six-point orbit is determined by one point in $\R^2$.
So each family has $n_3+2n_6=5$ parameters.
\end{proof}

\begin{proof}[Proof of Theorem~\ref{thm:sym}]
Here $p=4$.
We first show that every isometry $g$ that maps the codebook onto itself lies in $G$.
The codewords sum to zero because $\mathbf u_0+\mathbf u_1+\mathbf u_2=0$, so $g$ fixes their barycenter, the origin, and is orthogonal.
Next, $g$ maps $\mathcal A_a$ to itself.
Indeed, each axis point is orthogonal to exactly three other nonzero codewords, namely the triangle in the other plane.
In contrast, the normalized inner products of a product point with the other fourteen nonzero codewords lie in $\{-1/\sqrt2,\,1/(2\sqrt2),\,1/4,\,-1/2\}$ and are never zero.
The argument does not use the norms, so it holds also when $a=b$, where all nonzero codewords have the same norm.
Since $\mathcal A_a$ spans $\R^4$, $g$ is determined by the permutation it induces on $\mathcal A_a$.
That permutation preserves the Gram matrix $a^2\,\mathrm{diag}\big(\tfrac32I_3-\tfrac12J_3,\,\tfrac32I_3-\tfrac12J_3\big)$, where $J_3$ is the all-ones matrix, so it maps triangles to triangles.
There are $6\cdot6\cdot2=72$ such permutations (a permutation of each triangle, and whether the two triangles are exchanged), and each is induced by an element of $G$.
So $g$ equals the element of $G$ that induces the same permutation, and $g\in G$.

Conversely, every element of $G$ maps the codebook onto itself: $\mathrm{diag}(A,B)$ and $S$ fix the origin and map $\mathcal A_a$ and $\mathcal P_b$ to themselves.
The group acts transitively on each of these two sets, because $D_3$ permutes $\mathbf u_0,\mathbf u_1,\mathbf u_2$ transitively and $S$ exchanges the planes.
So the orbits are $\{0\}$, $\mathcal A_a$ and $\mathcal P_b$.
Since $D_3$ fixes only $0\in\R^2$, $G$ fixes only the origin.

It remains to find the fixed subspaces of the stabilizers.
By transitivity, it suffices to take one point of each orbit.
The stabilizer of $(a \mathbf u_0,0)$ is $\{\mathrm{diag}(A,B):A\in\{I,\mathcal F\},B\in D_3\}$ with $\mathcal F=\mathrm{diag}(1,-1)$.
Its fixed subspace is $\R(\mathbf u_0,0)$, because $\{I,\mathcal F\}$ fixes only $\R \mathbf u_0$ and $D_3$ fixes only $0$.
The stabilizer of $(-\gamma \mathbf u_0,-\gamma \mathbf u_0)$ is generated by $\mathrm{diag}(A,B)$ with $A,B\in\{I,\mathcal F\}$ and by $S$.
The elements $\mathrm{diag}(A,B)$ fix $\R \mathbf u_0\oplus\R \mathbf u_0$, and $S$ fixes only the diagonal of this plane, so the fixed subspace is $\R(\mathbf u_0,\mathbf u_0)$.
\end{proof}

\begin{proof}[Proof of Theorem~\ref{thm:classify}]
Here $p=4$, and it suffices to treat $Q=I$, because $Q$ maps the $G$-invariant sets onto the $QGQ^{-1}$-invariant sets.
An invariant set is a union of orbits of $G$, so we first list the orbit sizes.
For $\mathbf x=(\mathbf x_1,\mathbf x_2)\in\R^2\oplus\R^2$ the orbit size is $72/|G_{\mathbf x}|$.
The stabilizer $G_{\mathbf x}$ has $|\mathrm{Stab}_{D_3}(\mathbf x_1)|\,|\mathrm{Stab}_{D_3}(\mathbf x_2)|$ elements, twice as many when $\mathbf x_2\in D_3\mathbf x_1$, because exactly then some element $S\,\mathrm{diag}(A,B)$ of $G$ fixes $\mathbf x$.
Here $|\mathrm{Stab}_{D_3}(\mathbf v)|$ is $6$ for $\mathbf v=0$, $2$ for nonzero $\mathbf v$ on a line $\R \mathbf u_j$, and $1$ otherwise.
The possible orbit sizes are therefore $1$ (only $\mathbf x=0$), $6$ (the points $(t\mathbf u_j,0)$ and $(0,t\mathbf u_j)$, $t\ne0$), $9$ (the points $(t\mathbf u_j,t\mathbf u_k)$, $t\ne0$), $12$, $18$, $36$ and $72$.
The only decomposition of $16$ into these sizes with at most one orbit of size 1 is $1+6+9$, so an invariant sixteen-point set is $\{0\}\cup\{(t\mathbf u_j,0),(0,t\mathbf u_j)\}_{j<3}\cup\{(s\mathbf u_j,s\mathbf u_k)\}_{j,k<3}$ with $t,s\ne0$.
The four sign patterns of $(t,s)$ give $\Cf$, $-\Cf$, $\Cfp$ and $-\Cfp$, with $a=|t|$ and $b=\sqrt2\,|s|$.
Conversely, each of these sets is a union of orbits of $G$ and hence $G$-invariant.

Finally, we separate the two pairs.
An isometry between two such codebooks fixes the origin, their common barycenter, and is therefore orthogonal.
It maps the axis orbit onto the axis orbit, by the orthogonality count in the proof of Theorem~\ref{thm:sym}, which also applies to $\Cfp$.
The largest cosine between a product direction and an axis direction is $1/\sqrt2$ in $\Cfp$ and $1/(2\sqrt2)$ in $\Cf$, and this quantity is invariant under orthogonal maps.
Hence no member of $\{\pm\Cf\}$ is congruent to a member of $\{\pm\Cfp\}$.
\end{proof}

\subsection{The Hessian and Strict Local Minima}
\label{app:hessian}
For a codebook of distinct points, let $F_{ik}$ be the common face of the cells of $\mathbf c_i$ and $\mathbf c_k$ and $L_{ik}=\|\mathbf c_k-\mathbf c_i\|$.
We write $w_i=w_{\mathbf c_i}$ and $\mathbf m_i=\mathbf m_{\mathbf c_i}$.
Sums over $k$ run over the codewords whose common face with $\mathbf c_i$ has dimension $p-1$.

\begin{lemma}[Hessian]\label{lem:hessian}
For $\mathbf X\sim N(0,I_p)$ and a codebook of distinct points, the squared error $\bar\Delta$ is twice continuously differentiable, and its Hessian has the blocks
\[
H_{ii}=2w_iI-2\sum_k\frac1{L_{ik}}\int_{F_{ik}}(\mathbf x-\mathbf c_i)(\mathbf x-\mathbf c_i)^\top\varphi_p\,d\sigma,\qquad
H_{ik}=\frac2{L_{ik}}\int_{F_{ik}}(\mathbf x-\mathbf c_i)(\mathbf x-\mathbf c_k)^\top\varphi_p\,d\sigma\quad(k\ne i),
\]
where $\varphi_p$ is the density of $\mathbf X$ and $\sigma$ the surface measure.
\end{lemma}
The formula appears in~\cite{fortpages1995} and in~\cite[Appendix, Proposition~4.1]{pagesyu2016}, which states it for $\bar\Delta/2$ and with a misprint in the diagonal block.
Liu and Pag\`es~\cite[Proposition~8]{liupages2020} prove it for every distribution with a continuous density and a mild tail bound.
Their result covers unbounded cells, and they also show that the blocks are continuous.
The Gaussian is their typical example.

\begin{proposition}[Strict local minimum modulo rotations]\label{prop:strictmin}
Let $C^\ast$ be a codebook of distinct points with $\nabla\bar\Delta(C^\ast)=0$ for $\mathbf X\sim N(0,I_p)$, and let $H$ be the Hessian of $\bar\Delta$ at $C^\ast$.
Let $\Xi$ be a matrix whose columns are rotation directions $(A\mathbf c)_{\mathbf c\in C^\ast}$, with $A$ skew, and span all of them.
Let $Q$ be a matrix such that $[Q,\Xi]$ is square and nonsingular and $Q^\top HQ$ is positive definite.
Then $H$ is positive semidefinite with kernel $\mathrm{span}(\Xi)$, and in some neighborhood of $C^\ast$ every codebook that is not a rotation of $C^\ast$ has larger squared error.
\end{proposition}
\begin{proof}
We identify a codebook of $K$ points with the vector of $\R^{Kp}$ that lists its codewords in a fixed order.
The gradient $\nabla\bar\Delta$ and the Hessian $H$ are taken in these coordinates.
First, let $A$ be skew.
Rotation invariance gives $\bar\Delta(e^{tA}C)=\bar\Delta(C)$, hence $\nabla\bar\Delta(e^{tA}C)=e^{tA}\nabla\bar\Delta(C)$ blockwise.
Differentiating in $t$ at $t=0$, with $C=C^\ast$, gives $H(AC^\ast)=A\nabla\bar\Delta(C^\ast)=0$.
So $H\Xi=0$.
Every $\mathbf x$ is $Q\mathbf v+\Xi\boldsymbol\beta$, and $\mathbf x^\top H\mathbf x=\mathbf v^\top Q^\top HQ\mathbf v$, which is positive unless $\mathbf v=0$.
Since $[Q,\Xi]$ is nonsingular, $\mathbf v=0$ exactly when $\mathbf x\in\mathrm{span}(\Xi)$.
So $H$ is positive semidefinite with kernel $\mathrm{span}(\Xi)$.

Second, choose skew $A_1,\dots,A_r$ such that $(A_j\mathbf c)_{\mathbf c\in C^\ast}$ is the $j$th column of $\Xi$.
Let $C(\boldsymbol\theta,\mathbf v)=\exp(\sum_j\theta_jA_j)(C^\ast+Q\mathbf v)$.
Its differential at $(0,0)$ is $[\Xi,Q]$, so this map is a local diffeomorphism onto a neighborhood of $C^\ast$.
By rotation invariance, $\bar\Delta(C(\boldsymbol\theta,\mathbf v))=f(\mathbf v):=\bar\Delta(C^\ast+Q\mathbf v)$.
By Lemma~\ref{lem:hessian}, $f$ is $C^2$ with $\nabla f(0)=Q^\top\nabla\bar\Delta(C^\ast)=0$ and $\nabla^2f(0)=Q^\top HQ\succ0$, so $f(\mathbf v)>f(0)$ for small $\mathbf v\ne0$.
Hence every codebook $C(\boldsymbol\theta,\mathbf v)$ near $C^\ast$ with $\mathbf v\ne0$ has larger squared error, and one with $\mathbf v=0$ is a rotation of $C^\ast$.
\end{proof}

\subsection{Eight and Sixteen Dimensions}
\label{app:k16}
\begin{proof}[Proof of Theorem~\ref{thm:k16-sym}]
(i) Signed permutations permute $\{\pm \mathbf e_i\}$ transitively.
The stabilizer of $\mathbf e_1$ consists of the signed permutations of the coordinates $2,\dots,8$; a vector fixed by all of them has $x_2=\dots=x_8$ and $x_k=-x_k$ for $k\ge2$, so it lies in $\R \mathbf e_1$.
The orbit of $\mathbf x$ consists of the vectors with the same multiset of absolute values.
If $\mathbf x$ has $k$ nonzero coordinates, whose distinct absolute values have multiplicities $m_v$, the orbit has $2^k\,8!/((8-k)!\prod m_v!)$ points: one for $\mathbf x=0$, sixteen for $k=1$, and at least $2^2\binom82=112$ for $k\ge2$.
An invariant set is a union of orbits, and only the origin has an orbit of size one, so a set of sixteen points is one orbit with $k=1$.

(ii) Permutations permute $\{\mathbf v_i\}$ transitively.
The stabilizer of $\mathbf v_1$ in $S_{16}$ permutes the coordinates $2,\dots,16$; its fixed vectors in $\R^{16}$ form $\mathrm{span}(\mathbf e_1,\mathbf 1)$, whose intersection with $H_0$ is $\R \mathbf v_1$.
Since $\varrho \mathbf v_1=\mathbf v_1$ and $\varrho$ fixes exactly $H_0$, the stabilizer of $\mathbf v_1$ in $S_{16}\times\{I,\varrho\}$ fixes exactly $\R \mathbf v_1$.
We now classify the invariant sets of sixteen points, first in $H_0$ and then in $\R^{16}$.
The $S_{16}$-orbit of $\mathbf x$ has $16!/\prod m_v!$ points, where the $m_v$ are the multiplicities of the distinct coordinate values.
A nonzero $\mathbf x\in H_0$ has at least two distinct values; the multiplicities $(15,1)$ give sixteen points, and all others at least $\binom{16}2=120$.
Only $0$ has an orbit of size one in $H_0$.
So a sixteen-point invariant set in $H_0$ is the orbit of a vector with fifteen equal coordinates and coordinate sum zero, that is, $\{s\mathbf v_i\}$.
In $\R^{16}$, write $\mathbf x=\mathbf y+\beta\mathbf 1$ with $\mathbf y\in H_0$.
The orbit under $S_{16}\times\{I,\varrho\}$ is $\{g\mathbf y\pm\beta\mathbf 1\}$, of size $|S_{16}\mathbf y|$ times $2$ if $\beta\ne0$.
The sizes at most sixteen are $1$ ($\mathbf x=0$), $2$ ($\mathbf y=0$, $\beta\ne0$) and $16$ ($\beta=0$, $\mathbf y$ as above).
The decompositions of $16$ with at most one orbit of size one are $16$ and $8\cdot2$; the second is a set on $\R\mathbf 1$.

(iii) Both groups map their codes onto themselves.
Conversely, let an isometry $g$ map one of the codes onto itself.
The codewords sum to zero, so $g$ fixes the origin and is orthogonal.
For C16\nobreakdash-8D, $g$ permutes the sixteen points $\pm s\mathbf e_i$, which span $\R^8$, and maps antipodal pairs to antipodal pairs.
So it is a signed permutation matrix.
For C16\nobreakdash-16D, $g$ permutes the points $s\mathbf v_i$, which span $H_0$.
So $g$ preserves $H_0$ and acts on it as a permutation of the coordinates, and it maps $\mathbf 1$ to $\pm\mathbf 1$.
Hence $g$ lies in $S_{16}\times\{I,\varrho\}$.
\end{proof}

\begin{proof}[Proof of Proposition~\ref{prop:radius}]
Since $\|\mathbf X-s\mathbf u\|^2=\|\mathbf X\|^2-2s\langle \mathbf X,\mathbf u\rangle+s^2$, for $s\ge0$ a nearest codeword of $s\mathcal U$ maximizes $\langle \mathbf X,\mathbf u\rangle$, and the squared error is $p-2s\,\mu_{\mathcal U}+s^2$, a strictly convex quadratic in $s$.
Moreover $\mu_{\mathcal U}\ge\E\langle \mathbf X,\mathbf u\rangle=0$, with equality only if one $\mathbf u$ attains the maximum almost surely, which fails for two distinct unit vectors.
So the quadratic is uniquely minimized over $s\ge0$ at $s^\ast=\mu_{\mathcal U}>0$, where it equals $p-\mu_{\mathcal U}^2$.
\end{proof}

\emph{The bound $s^\ast>1$.} The proof of Theorem~\ref{thm:symopt} uses this bound.
By Proposition~\ref{prop:radius}, $s^\ast=\E\max_{i\le16}\langle \mathbf X,\mathbf v_i\rangle$ with $\mathbf X\sim N(0,I_{16})$.
Since $\mathbf v_i=\sqrt{16/15}\,(\mathbf e_i-\tfrac1{16}\mathbf 1)$, we have $\langle \mathbf X,\mathbf v_i\rangle=\sqrt{16/15}\,(X_i-\bar X)$, where $\bar X$ is the mean of the sixteen coordinates of $\mathbf X$.
Since $\E\bar X=0$, this gives $s^\ast=\sqrt{16/15}\,\E M$ with $M=\max_{i\le16}X_i$.
Let $\Phi$ be the distribution function of $N(0,1)$ and $q=5/4$.
Since $e^{-u}\le1-u+u^2/2$ for $u\ge0$,
\[
\Phi(q)\le\frac12+\frac{q-q^3/6+q^5/40}{\sqrt{2\pi}}<\frac12+\frac{1.001}{2.505}<\frac9{10}.
\]
The coordinates are independent, so $\Pr(M\le t)=\Phi(t)^{16}$.
Since $\E M=\int_0^\infty[\Pr(M>t)-\Pr(M\le-t)]\,dt$ and $\Phi(-t)=1-\Phi(t)$,
\[
\E M=\int_0^\infty\big[1-\Phi(t)^{16}-(1-\Phi(t))^{16}\big]\,dt .
\]
The integrand is nonnegative, because $u^{16}+(1-u)^{16}\le1$ for $0\le u\le1$.
For $0\le t\le q$, we have $\Phi(t)^{16}<(9/10)^{16}<0.19$ and $(1-\Phi(t))^{16}\le2^{-16}$.
Hence $\E M\ge q\,(0.81-2^{-16})>1$, and $s^\ast>1$ because $\sqrt{16/15}>1$.

\emph{The codes in higher dimensions.} The proofs of Proposition~\ref{prop:cross-saddle} and Corollary~\ref{cor:simplex-allp} share the following computation.
Place a code $C^\ast\subset E$ in $\R^p=E\oplus E^\perp$, with $E=\R^8$ or $E=\R^{16}$ (C16\nobreakdash-8D or C16\nobreakdash-16D at $s=s^\ast$).
Since $C^\ast\subset E$, we have $\|\mathbf x-\mathbf c\|^2=\|\mathbf x_E-\mathbf c\|^2+\|\mathbf x_{E^\perp}\|^2$ for every codeword $\mathbf c$ and every $\mathbf x$, so the nearest codeword of $\mathbf x$ depends only on $\mathbf x_E$.
Hence each cell is the product of the cell in $E$ with $E^\perp$, and the faces of the cells are $F^E_{ik}\times E^\perp$.
The components $\mathbf X_E$ and $\mathbf X_{E^\perp}$ are independent, and $\mathbf X_E$ is the standard Gaussian of $E$.
So each cell has the same mass as in $E$, the component in $E$ of its first moment is its first moment in $E$, and its component in $E^\perp$ is the mass times $\E\mathbf X_{E^\perp}=0$.
Hence every codeword is still the centroid of its cell, and $C^\ast$ remains a Lloyd fixed point.

In Lemma~\ref{lem:hessian}, a mixed entry carries the factor $\E \mathbf X_{E^\perp}=0$, and the $E^\perp$-entries carry $\E \mathbf X_{E^\perp}\mathbf X_{E^\perp}^\top=I$ times the mass of $F^E_{ik}$.
By symmetry all codewords have mass $1/16$, all adjacent pairs have the same distance $L_0$, and all facets the same mass $M_0$, the integral of $\varphi_p$ over the facet.
Let $H_E$ be the Hessian in $E$ and $\mathsf L$ the Laplacian of the graph of adjacent cells.
Then the Hessian in $\R^p$ is $H_E\oplus(B\otimes I_{E^\perp})$, with
\[
B=2\big(\tfrac1{16}I-\tfrac{M_0}{L_0}\mathsf L\big).
\]

The rotations that mix $E$ and $E^\perp$ have directions $(A\mathbf c)_{\mathbf c}$ with $A:E\to E^\perp$ linear.
In the $k$th coordinate of $E^\perp$, the direction $(A\mathbf c)_{\mathbf c}$ is the vector $\mathbf y=(\langle \mathbf b,\mathbf c\rangle)_{\mathbf c}$, with $\mathbf b\in E$ the $k$th row of $A$, and every $\mathbf b\in E$ occurs.
The argument that gives $H\Xi=0$ in the first part of the proof of Proposition~\ref{prop:strictmin} shows that $B\mathbf y=0$ for all of them.
This argument applies because $C^\ast$ is a Lloyd fixed point in $\R^p$, so that $\nabla\bar\Delta(C^\ast)=0$.
In both proofs, $B\mathbf y=0$ determines $M_0/L_0$, so no facet integral has to be computed.

\begin{proof}[Proof of Proposition~\ref{prop:cross-saddle}]
The cell of $\pm s\mathbf e_i$ is $\{\pm x_i\ge|x_k|\text{ for all }k\}$, so in $E$ the cells of $s\mathbf e_i$ and $-s\mathbf e_i$ meet only at the origin.
For $k\ne i$, the cells of $s\mathbf e_i$ and $\pm s\mathbf e_k$ share the facet $\{x_i=\pm x_k\ge|x_l|\text{ for all }l\}$.
The graph therefore joins $\pm \mathbf e_i$ and $\pm \mathbf e_k$ for $i\ne k$, and every vertex has degree $14$.
The vectors $\mathbf y$ are the antisymmetric ones, $y_{-\mathbf c}=-y_{\mathbf c}$.
For them $\sum_{\mathbf c'\sim \mathbf c}y_{\mathbf c'}=\sum_{\mathbf c'}y_{\mathbf c'}-y_{\mathbf c}-y_{-\mathbf c}=0$, so $\mathsf L\mathbf y=14\mathbf y$, and $B\mathbf y=0$ gives $M_0/L_0=1/224$.
For a symmetric vector, $y_{s\mathbf e_j}=y_{-s\mathbf e_j}=z_j$ with $\sum_jz_j=0$, one has $\sum_{\mathbf c'\sim \mathbf c}y_{\mathbf c'}=-2z_j$ for $\mathbf c=\pm s\mathbf e_j$, so $\mathsf L\mathbf y=16\mathbf y$ and $B\mathbf y=2(\tfrac1{16}-\tfrac{16}{224})\mathbf y=-\tfrac1{56}\mathbf y$.
So the directions that move each pair $\pm s\mathbf e_j$ by $z_j\mathbf w$, with $\mathbf w\perp\R^8$ and $\sum_jz_j=0$, are eigenvectors of the Hessian of the squared error with eigenvalue $-\tfrac1{56}$.
Since $\nabla\bar\Delta(C^\ast)=0$ and the Hessian has a negative eigenvalue, $C^\ast$ is not a local minimizer.
\end{proof}

\begin{proof}[Proof of Corollary~\ref{cor:simplex-allp}]
The cell of $s\mathbf v_i$ is $\{x_i\ge x_k\text{ for all }k\}$, so all pairs of cells are adjacent and $\mathsf L=16I-\mathbf 1\mathbf 1^\top$.
The codewords span $H_0$ and sum to zero, so the vectors $\mathbf y$ form $\mathbf 1^\perp$, on which $\mathsf L=16$.
Hence $\tfrac1{16}=16M_0/L_0$, so $B$ vanishes on $\mathbf 1^\perp$, and $B\mathbf 1=\tfrac18\mathbf 1$.
So $B$ is positive semidefinite with kernel exactly the mixing rotations.
Rotations inside $E^\perp$ give the zero direction.
So, with Theorem~\ref{thm:local} for $H_E$, the Hessian $H$ in $\R^p$ is positive semidefinite with kernel the span of all rotation directions.
For $\Xi$ a basis of this kernel and $Q$ a basis of a complement, $Q^\top HQ$ is positive definite, and Proposition~\ref{prop:strictmin} gives the corollary.
\end{proof}

\section{Validated Computation for the Sixteen-Point Codes}
\label{app:certified}

This appendix gives the computer-assisted proofs of Theorems~\ref{thm:cert-planar}, \ref{thm:global-planar} and~\ref{thm:other-planar} for the planar code, of Theorems~\ref{thm:cert-local}, \ref{thm:cert-global} and~\ref{thm:cert-aligned} for the four-dimensional code, and of Theorem~\ref{thm:local}.
The lower bounds of Theorem~\ref{thm:cert-lower} are proved in Appendix~\ref{app:proofs}.

Appendixes~\ref{sec:arithmetic} and~\ref{sec:box-bound} give tools that the later subsections use.
Appendixes~\ref{sec:planar-cert} to~\ref{sec:planar-full-cert} treat the planar code, and Appendixes~\ref{sec:reduction} to~\ref{sec:full4-cert} the four-dimensional code, in the same order: critical point, symmetry class, unrestricted problem.
In four dimensions, Appendixes~\ref{sec:reduction} to~\ref{sec:cubature} first explain how values of $\delta$ and of its parameter derivatives are enclosed.
Appendix~\ref{sec:k16-cert} treats eight and sixteen dimensions.
The four-dimensional subsections say whether a gradient or a Hessian of $\delta$ refers to $(a,b)$ or to $(a,\omega)$.

\subsection{Arithmetic}
\label{sec:arithmetic}
The certificates of Section~\ref{sec:computer} use Arb in FLINT~3.5.
For every arithmetic operation, for $\pi$, and for the square root, $\exp$, $\sin$, $\cos$, $\arcsin$, $\arccos$, $\mathrm{erf}$ and $\mathrm{erfc}$, Arb returns a ball that contains the exact result at every point of the input balls.
The working precision is 128 bits unless stated otherwise.

On a wide ball, the ball of a product may contain numbers of both signs, and the ball of a divisor may contain zero.
If an argument may leave the domain of a function, or a divisor may be zero, the program discards the result.
In a quadrature, it then bisects the interval or sub-box.

Derivatives with respect to one variable are enclosed by \emph{interval Taylor arithmetic}.
A function is represented by its Taylor coefficients in this variable up to a fixed order.
Each coefficient is a ball that contains the exact coefficient at every point of a ball of the variable.
Arb's series operations compute sums, products, quotients, square roots and exponentials of such truncated series.

Integrals of one variable are enclosed by Gauss--Legendre rules.
Arb encloses in balls the $n$ nodes, which are the roots $x$ of the Legendre polynomial $P_n$, and their weights $w=2(1-x^2)/(nP_{n-1}(x))^2$.
For a function $f$ on an interval of length $L$, the error of the $n$-point rule is at most
\begin{equation}\label{eq:gl-remainder}
\frac{(n!)^4}{(2n+1)\,((2n)!)^2}\,L^{2n+1}\,\sup\Big|\frac{f^{(2n)}}{(2n)!}\Big| ,
\end{equation}
where the supremum is enclosed by interval Taylor arithmetic.
In Appendixes~\ref{app:lower}, \ref{sec:full4-cert} and~\ref{sec:k16-cert}, integrals of one variable are instead enclosed by the rigorous integrator of Arb~\cite{johansson2018integration}.
It bounds the integrand on real intervals and on complex neighborhoods of them, where the integrand must be analytic.

A critical point is isolated by the Krawczyk test~\cite{krawczyk1969}.
Let $f$ be a twice continuously differentiable function on a box $B$ with center $\mathbf c_0$, let $H$ be an interval matrix that encloses the Hessian of $f$ over $B$, and let $Y$ be a fixed matrix.
The Krawczyk operator is
\begin{equation}\label{eq:krawczyk}
\mathcal K=\mathbf c_0-Y\nabla f(\mathbf c_0)+(I-YH)(B-\mathbf c_0).
\end{equation}
If $\mathcal K$ lies in the interior of $B$, then $B$ contains exactly one zero of $\nabla f$, and $\mathcal K$ encloses it~\cite{neumaier1990}.
We take $Y$ close to the inverse of the midpoint of $H$.

Positive definiteness is certified by an \emph{interval Cholesky factorization}: the Cholesky recurrences are applied to an interval matrix.
If every pivot interval is positive, then every symmetric matrix in the interval matrix is positive definite.
Indeed, the Cholesky factorization of such a matrix runs through the same recurrences, its entries lie in the computed intervals, and so its pivots are positive.

The hypotheses of Proposition~\ref{prop:strictmin} on $\Xi$ and $Q$ are checked in the same way for all four codes.
The columns of $\Xi$ are rotation directions that span all rotation directions; they are exact or enclosed in balls.
We take a floating-point matrix $Q$ such that $[Q,\Xi]$ is square.
One interval Cholesky factorization shows that $Q^\top HQ$ is positive definite for every symmetric matrix $H$ in the enclosure of the Hessian.
A second one shows that the Gram matrix of $[Q,\Xi]$ is positive definite.
So $[Q,\Xi]$ is nonsingular, and the columns of $Q$ span a complement of the rotation directions.

Every certificate took less than \CertMaxCoreHours{} process-hours, that is, hours of running time summed over its parallel worker processes or threads.

\subsection{A Lower Bound on a Box}
\label{sec:box-bound}
The covers of Appendixes~\ref{sec:planar-class-cert} and~\ref{sec:global-cert} use the following exact property, which needs no parameter derivatives.

\begin{lemma}[Semiconcavity]\label{lem:semiconcave}
Let the codewords of a family of codebooks in $\R^p$ be linear functions $\mathbf c(\boldsymbol\theta)$ of the parameters $\boldsymbol\theta\in\R^n$, and let each $\|\mathbf c(\boldsymbol\theta)\|^2$ be the sum of the squares of some of the parameters.
Let $\Delta(\boldsymbol\theta)$ be the distortion of the member $\boldsymbol\theta$.
Then $\boldsymbol\theta\mapsto\Delta(\boldsymbol\theta)-\|\boldsymbol\theta\|^2/p$ is concave on $\R^n$.
Moreover, let $B=\prod_{i=1}^n[o_i-r_i,o_i+r_i]$ be a box with corners $\mathbf v_\epsilon$, $\epsilon\in\{\pm1\}^n$, and let $\boldsymbol\theta\in B$ with $\theta_i=o_i+\tau_ir_i$.
Then
\begin{equation}\label{eq:box-bound}
\Delta(\boldsymbol\theta)\ \ge\ \sum_\epsilon\lambda_\epsilon\,\Delta(\mathbf v_\epsilon)-\frac1p\sum_{i=1}^nr_i^2(1-\tau_i^2)
\ \ge\ \min_\epsilon\Delta(\mathbf v_\epsilon)-\frac1p\sum_{i=1}^nr_i^2,
\end{equation}
where $\lambda_\epsilon=\prod_i\frac12(1+\epsilon_i\tau_i)$ are the multilinear interpolation weights.
\end{lemma}
\begin{proof}
For fixed $\mathbf x$ and a codeword $\mathbf c(\boldsymbol\theta)$, $\|\mathbf x-\mathbf c(\boldsymbol\theta)\|^2-\|\boldsymbol\theta\|^2$ equals $\|\mathbf x\|^2-2\langle\mathbf x,\mathbf c(\boldsymbol\theta)\rangle$ minus the squares of the other parameters.
It is concave in $\boldsymbol\theta$, and so is the minimum over the codewords.
Taking the expectation and dividing by $p$ preserves concavity.
For the box, the weights $\lambda_\epsilon$ are nonnegative, sum to one, and $\sum_\epsilon\lambda_\epsilon\mathbf v_\epsilon=\boldsymbol\theta$.
Under these weights, read as probabilities, the coordinates of the corner are independent with mean $\theta_i$ and variance $r_i^2(1-\tau_i^2)$, so $\sum_\epsilon\lambda_\epsilon\|\mathbf v_\epsilon\|^2=\|\boldsymbol\theta\|^2+\sum_ir_i^2(1-\tau_i^2)$.
By Jensen's inequality, $\Delta(\boldsymbol\theta)-\|\boldsymbol\theta\|^2/p\ge\sum_\epsilon\lambda_\epsilon\big(\Delta(\mathbf v_\epsilon)-\|\mathbf v_\epsilon\|^2/p\big)$, which is the first inequality.
The second holds because the weights sum to one and $1-\tau_i^2\le1$.
\end{proof}

\subsection{Two Dimensions: Critical Point}
\label{sec:planar-cert}
The proof of Theorem~\ref{thm:cert-planar} needs three enclosures: the gradient of $\delta_2$ at one point, the Hessian of $\delta_2$ over a box, and $\delta_2$ at the six-decimal parameters $\hat{\boldsymbol\theta}$.
All three follow from cell masses, first moments and the edge integrals of the Hessian (Lemma~\ref{lem:hessian}), which we enclose for all parameters in a box.
We write every cell quantity as an integral along the edges of a polygon.
We clip each cell to the square $[-10,10]^2$, so that every clipped cell is a bounded polygon.
Its edges include the parts of the sides of the square that bound it.
Let an edge $e$ of the clipped cell lie on the line $\{\langle\mathbf n_e,\mathbf x\rangle=d_e\}$ with outward unit normal $\mathbf n_e$, and let $\varphi_2$ be the density of $N(0,I_2)$.
The vector field $V(\mathbf x)=\mathbf x\,(1-\exp(-\|\mathbf x\|^2/2))/(2\pi\|\mathbf x\|^2)$ has divergence $\varphi_2$.
The divergence theorem, applied to $V$ and to $\nabla\varphi_2=-\mathbf x\varphi_2$, gives the mass and the first moment of the clipped cell:
\[
\sum_e d_e\!\int_e\frac{1-\exp(-\|\mathbf y\|^2/2)}{2\pi\|\mathbf y\|^2}\,dl\qquad\text{and}\qquad
-\sum_e \mathbf n_e\!\int_e\varphi_2\,dl .
\]
They differ from $w_{\mathbf c}$ and $\mathbf m_{\mathbf c}$ by the parts outside the square.
The omitted mass is below $10^{-22}$, and the omitted part of each first moment is below $10^{-20}$.
Both enter the enclosures explicitly.

By $\E\|\mathbf X\|^2=2$ and Lemma~\ref{lem:standard}(iii), the distortion and its gradient with respect to a codeword $\mathbf c$ are
\[
\Delta=1-\sum_{\mathbf c}\langle \mathbf c,\mathbf m_{\mathbf c}\rangle+\tfrac12\sum_{\mathbf c}w_{\mathbf c}\|\mathbf c\|^2,\qquad
\nabla_{\mathbf c}\Delta=w_{\mathbf c}\mathbf c-\mathbf m_{\mathbf c} .
\]
For distinct codewords, $\Delta$ is twice continuously differentiable.
Its Hessian $\mathcal H$ with respect to the $32$ coordinates of the codewords is $w_{\mathbf c} I$ on the diagonal blocks plus edge terms, which are edge integrals of $\varphi_2$ times quadratic polynomials (Lemma~\ref{lem:hessian}, divided by $p=2$).
The codewords of $\Ct(\boldsymbol\theta)$ are linear in $\boldsymbol\theta=(\mathbf s,\mathbf w)$: the vector of their $32$ coordinates is $A\boldsymbol\theta$ for a constant $32\times5$ matrix $A$.
Hence $\nabla\delta_2=A^\top\nabla\Delta$, and the Hessian of $\delta_2$ is $A^\top\mathcal HA$.

The parts of the edge integrals of the Hessian outside the square also enter the enclosures explicitly.
For the bisector of two codewords $\mathbf c_i$ and $\mathbf c_j$, this part is at most $e^{-25}(16e^{-1}+4r_C^2+8)\sqrt\pi/(2\pi\|\mathbf c_j-\mathbf c_i\|)$, where $r_C$ bounds the codeword norms.
Indeed, outside the square $\|\mathbf y\|\ge10$, so $\varphi_2(\mathbf y)\le e^{-25}e^{-\|\mathbf y\|^2/4}/(2\pi)$, and each entry of the integrand is at most $(2\|\mathbf y\|^2+2r_C^2)\,\varphi_2(\mathbf y)/\|\mathbf c_j-\mathbf c_i\|$ in absolute value.
Integrating this over the whole line of the bisector, at distance $d$ from the origin, gives the bound, since $4d^2e^{-d^2/4}\le16e^{-1}$.
This bound widens the enclosure of the edge terms of every pair of codewords, adjacent or not.
Inside the square, each edge is bisected adaptively.
On each piece, each component of an edge integral is enclosed by the narrower of two enclosures: the range of the integrand on the piece times its length, and a certified eight-point Gauss--Legendre rule, whose remainder is at most the bound~\eqref{eq:gl-remainder} with $n=8$.
When the line of an edge passes within $10^{-12}$ of the origin, the integrand $(1-\exp(-\|\mathbf y\|^2/2))/(2\pi\|\mathbf y\|^2)$ of its mass term is enclosed by its range $[0,1/(4\pi)]$.

The Voronoi topology is computed at the center of the parameter box and verified for the whole box.
The check computes each vertex in interval arithmetic as the intersection of two cell constraints and verifies that it satisfies every other constraint strictly.
The four sides of the square are treated as additional constraints, so the check also covers the clipped cells.
Hence, for every parameter in the box, each of these points is a vertex of its clipped cell, and each listed edge joins two consecutive vertices.
These edges form a closed chain on the boundary of the clipped cell, which is convex, so they are its whole boundary.

We call the box of radius $\PlanarKrawczykRadius$ around a floating-point Newton iterate the Krawczyk box.
\begin{proof}[Proof of Theorem~\ref{thm:cert-planar}]
\begin{enumerate}
\item The Krawczyk test with $f=\delta_2$ succeeds on this box: the operator~\eqref{eq:krawczyk} gives an image $\mathcal K$ in the interior of the box.
A second test, on a box around the midpoint of $\mathcal K$ with twice its half-width, narrows the enclosure.
This box contains $\mathcal K$, so the zero that it isolates is $\boldsymbol\theta^\ast$.
The resulting enclosure is the enclosure box of $\boldsymbol\theta^\ast$ (Section~\ref{sec:critical}).
\item An interval Cholesky factorization of the enclosure of the Hessian of $\delta_2$ over the Krawczyk box has positive pivots.
So this Hessian is positive definite on the Krawczyk box, $\delta_2$ is strictly convex there, and $\boldsymbol\theta^\ast$ is its unique minimizer there.
\item The box of Theorem~\ref{thm:cert-planar}, of radius \PlanarBoxRadius{} around the ten-decimal center, lies inside the Krawczyk box and contains the enclosure, as exact rational arithmetic verifies.
So $\boldsymbol\theta^\ast$ is the only critical point in this box, and the Hessian is positive definite on it.
The six-decimal parameters $\hat{\boldsymbol\theta}$ lie in the Krawczyk box, so $\delta_2(\hat{\boldsymbol\theta})\ge\delta_2(\boldsymbol\theta^\ast)$ by Step~2.
\item By Taylor's theorem, since $\nabla\delta_2(\boldsymbol\theta^\ast)=0$, the excess $\delta_2(\hat{\boldsymbol\theta})-\delta_2(\boldsymbol\theta^\ast)$ is at most $\tfrac12\max(\hat{\boldsymbol\theta}-\boldsymbol\theta)^\top H(\hat{\boldsymbol\theta}-\boldsymbol\theta)$, with $H$ ranging over the enclosure of the Hessian of $\delta_2$ over the Krawczyk box and $\boldsymbol\theta$ over the enclosure box of $\boldsymbol\theta^\ast$.
Evaluated in ball arithmetic, this bound is at most $\PlanarGap$.
The certified evaluation at $\hat{\boldsymbol\theta}$ gives $\delta_2(\hat{\boldsymbol\theta})\in[\PlanarDLo,\,\PlanarDHi]$.
\end{enumerate}
\end{proof}

As a check, the independent planar quadrature used for Observation~\ref{obs:planar} (Appendix~\ref{sec:planarquad}) finds the image of C16\nobreakdash-2D under the rotation by $\pi$.
After the rotation back, its floating-point parameters and its distortion lie inside the enclosures.

\subsection{Two Dimensions: Bounds for the Symmetric Families}
\label{sec:planar-bounds}
This subsection and the next prove Theorems~\ref{thm:global-planar} and~\ref{thm:other-planar}.
Here $p=2$ and $\mathbf X\sim N(0,I_2)$.
We write the three families of Theorem~\ref{thm:classify2} with five real parameters $\boldsymbol\theta$: T5 with $\boldsymbol\theta=(s_0,\dots,s_4)$, T3S1 with $\boldsymbol\theta=(s_0,s_1,s_2,x,y)$, which is $\Ct(\mathbf s,\mathbf w)$ with $\mathbf w=(x,y)$, and T1S2 with $\boldsymbol\theta=(s,\mathbf w_1,\mathbf w_2)$, $\mathbf w_i=(x_i,y_i)$.
A signed radius $s$ gives the triangle $\{s\mathbf u_j\}_{j<3}$, and a point $\mathbf w$ gives the six points $\mathcal R_j\mathbf w$, $\mathcal R_j\mathcal F\mathbf w$, $j<3$.
We allow every $\boldsymbol\theta\in\R^5$; then some of the sixteen points may coincide.
We write $\Delta_{\mathsf F}(\boldsymbol\theta)$ for the distortion of the member $\boldsymbol\theta$ of the family $\mathsf F$, so that $\delta_2=\Delta_{\mathrm{T3S1}}$.

The proofs use the threshold $U_2=\PlanarU$ of Section~\ref{sec:symclass} and, near the minimizer, a second threshold $U_2'=\PlanarUInner$.
By Theorem~\ref{thm:cert-planar}, $\delta_2(\boldsymbol\theta^\ast)\le\delta_2(\hat{\boldsymbol\theta})\le\PlanarDHi<U_2'<U_2$.
The programs compare with these two decimal numbers exactly, as rational numbers.

The proofs have the three steps of Section~\ref{sec:symclass}.
Their covers need a lower bound of the distortion at about three million parameter points, most of them far from C16\nobreakdash-2D.
The evaluation of Appendix~\ref{sec:planar-cert} needs a Voronoi topology that it can verify.
Far from C16\nobreakdash-2D it often cannot, and some members have coinciding codewords.
We therefore use a second lower bound that needs no topology, the point bound~\eqref{eq:point-bound}.

\emph{Far field.} Let $Z\sim N(0,1)$, with density $\varphi$ and distribution function $\Phi$, and let
\[
f(t)=\E(2tZ-t^2)_+=2t\Big(\varphi(t/2)-\frac t2\big(1-\Phi(t/2)\big)\Big).
\]
This is the expected amount by which the squared distance from $\mathbf X$ to a point of norm $t$ falls below $\|\mathbf X\|^2$, its squared distance to the origin.
The second form uses $\E(Z-u)_+=\varphi(u)-u(1-\Phi(u))$.

\begin{lemma}[Far codewords]\label{lem:planar-far}
Let $C$ be a codebook in $\R^2$ that contains the origin, let $F\subset C$ consist of $m$ codewords of norm at least $t_0\ge2$, and let $C'=C\setminus F$.
Then
\[
\Delta(C)\ \ge\ \Delta(C')-\frac12\sum_{\mathbf c\in F}f(\|\mathbf c\|)\ \ge\ \Delta(C')-\frac m2f(t_0).
\]
\end{lemma}
\begin{proof}
For every $\mathbf x$,
\[
\min_{\mathbf c\in C}\|\mathbf x-\mathbf c\|^2\ge\min_{\mathbf c\in C'}\|\mathbf x-\mathbf c\|^2-\sum_{\mathbf c\in F}\big(\|\mathbf x\|^2-\|\mathbf x-\mathbf c\|^2\big)_+ .
\]
Indeed, if the minimum over $C$ is attained in $C'$, this is clear.
Otherwise it is $\|\mathbf x-\mathbf c\|^2$ for some $\mathbf c\in F$.
Since $0\in C'$, the right-hand side is then at most $\|\mathbf x\|^2-(\|\mathbf x\|^2-\|\mathbf x-\mathbf c\|^2)_+\le\|\mathbf x-\mathbf c\|^2$.
Now $\|\mathbf x\|^2-\|\mathbf x-\mathbf c\|^2=2\langle\mathbf x,\mathbf c\rangle-\|\mathbf c\|^2$, and $\langle\mathbf X,\mathbf c\rangle$ has the distribution of $\|\mathbf c\|Z$.
Taking the expectation and dividing by two gives the first inequality.
For the second, $f'(t)=\E[(2Z-2t)\mathbf 1\{Z>t/2\}]=2\big(\varphi(u)-2u(1-\Phi(u))\big)$ with $u=t/2$, and $1-\Phi(u)>\varphi(u)\,u/(1+u^2)\ge\varphi(u)/(2u)$ for $u\ge1$.
So $f'(t)<0$ for $t\ge2$, and $f$ decreases on $[2,\infty)$.
\end{proof}

Let $\lambda$ be the threshold function of the proof of Theorem~\ref{thm:cert-lower} for $p=2$ (Appendix~\ref{app:lower}), and let $m_\lambda$ and $S_\lambda$ be the certified bounds of that proof, $\E\lambda(R)\ge m_\lambda\ge\CapMeanTwo$ and $\sup_tW_\lambda(t)\le S_\lambda\le\CapSupTwo$.
Since $W_\lambda\ge0$, Lemma~\ref{lem:dual} gives, for every $K\ge1$ and every codebook $C$ of at most $K$ points in the plane,
\begin{equation}\label{eq:planar-LK}
\Delta(C)\ \ge\ L_K:=\tfrac12\big(m_\lambda-K\,S_\lambda\big).
\end{equation}

\begin{lemma}[Window; computer-assisted]\label{lem:planar-window}
A member of T5, T3S1 or T1S2 with a codeword of norm at least $6$ has distortion larger than $U_2+\PlFarMarginThm$.
\end{lemma}
\begin{proof}
The codewords of norm at least $6$ form a union of orbits of $D_3$, each of three or six points, and the origin is not among them.
So their number $m$ is one of $3,6,9,12,15$, and removing them leaves at most $16-m$ points.
By Lemma~\ref{lem:planar-far} and~\eqref{eq:planar-LK}, the distortion is at least $L_{16-m}-\frac m2f(6)$.
In ball arithmetic, from the stored values of $m_\lambda$ and $S_\lambda$, $f(6)=12\big(\varphi(3)-3(1-\Phi(3))\big)\le\PlFarF$, and $L_{16-m}-\frac m2f(6)-U_2\ge\PlFarMargin$ for each of the five values of $m$.
\end{proof}

\emph{Symmetry reduction.} The parameters of each family have symmetries, which reduce them to a part of $\R^5$.

\begin{lemma}[Symmetries of the parameters]\label{lem:planar-symred}
The following maps of $\boldsymbol\theta$ do not change the distortion.
In every family: permuting the signed radii of the triangles; replacing the generator $\mathbf w$ of a six-point orbit by $g\mathbf w$, $g\in D_3$; changing the sign of all parameters.
In T1S2 also: exchanging $\mathbf w_1$ and $\mathbf w_2$.
The first, second and fourth map do not change the set of the sixteen points, and the third replaces it by its image under the rotation by $\pi$.
For every $\boldsymbol\theta$, some composition of these maps takes $\boldsymbol\theta$ into the following region $\mathcal D_{\mathsf F}$; the image has the same largest norm of a codeword:
\begin{itemize}
\item T5: $s_0\le s_1\le s_2\le s_3\le s_4$ and $s_2\ge0$;
\item T3S1: $s_0\le s_1\le s_2$ and $0\le y\le x/\sqrt3$;
\item T1S2: $s\ge0$, $0\le y_i\le\sqrt3\,x_i$ for $i=1,2$, and $x_1\le x_2$.
\end{itemize}
\end{lemma}
\begin{proof}
The first, second and fourth map only list the same points in another way.
The sign change replaces the codebook by its image under the rotation by $\pi$, since $-s\mathbf u_j$ and $-\mathcal R_j\mathbf w$, $-\mathcal R_j\mathcal F\mathbf w$ are the points of the triangle of radius $-s$ and of the orbit of $-\mathbf w$.
For the regions, recall that the mirror lines of $D_3$ are the lines $\R\mathbf u_j$, at the angles $0$, $\pi/3$ and $2\pi/3$.
So every orbit of $D_3$ has a point with polar angle in $[0,\pi/3]$, that is, with $0\le y\le\sqrt3x$.
T5: sort the radii; if then $s_2<0$, change all signs and sort again, which replaces $s_2$ by $-s_2$.
T1S2: change all signs if $s<0$, move $\mathbf w_1$ and $\mathbf w_2$ into the sector, and exchange them if $x_1>x_2$.
T3S1: move $\mathbf w$ into the sector, with polar angle $\alpha\in[0,\pi/3]$.
If $\alpha>\pi/6$, change all signs: $-\mathbf w$ has polar angle $\alpha+\pi$, the rotation by $-2\pi/3$ brings it to $\alpha+\pi/3$, and the reflection in the mirror line at the angle $\pi/3$ brings it to $\pi/3-\alpha<\pi/6$.
Then sort the radii.
A polar angle in $[0,\pi/6]$ means $0\le y\le x/\sqrt3$.
\end{proof}

If $\boldsymbol\theta\in\mathcal D_{\mathsf F}$ and no codeword has norm $6$ or more, then every $|s_i|<6$ and every $\|\mathbf w\|<6$, so $\boldsymbol\theta$ lies in the box $\mathcal W_{\mathsf F}$, the \emph{window}: $[-6,6]^2\times[0,6]^3$ for T5, $[-6,6]^3\times[0,6]^2$ for T3S1, and $[0,6]^5$ for T1S2.

\emph{The distortion on a box.} Lemma~\ref{lem:semiconcave} applies to each of the three families, with $p=2$ and $n=5$.
Every codeword is a linear function of the parameters.
Its squared norm is $0$ for the origin, $s_i^2$ for a point of a triangle and $x^2+y^2$ for a point of a six-point orbit.
So, by~\eqref{eq:box-bound}, on a box $B$ with half-widths $r_i$,
\begin{equation}\label{eq:planar-box}
\Delta_{\mathsf F}(\boldsymbol\theta)\ \ge\ \min_{\mathbf v}\Delta_{\mathsf F}(\mathbf v)-\frac12\sum_{i=1}^5r_i^2\qquad(\boldsymbol\theta\in B),
\end{equation}
where the minimum is over the $32$ corners $\mathbf v$ of $B$.

\emph{The distortion at a point.} For a codebook $C$ in $\R^p$ and $\mathbf X\sim N(0,I_p)$, we call $2\langle\mathbf X,\mathbf c\rangle-\|\mathbf c\|^2$ the \emph{score} of the codeword $\mathbf c$.
Since $\|\mathbf X-\mathbf c\|^2=\|\mathbf X\|^2-(2\langle\mathbf X,\mathbf c\rangle-\|\mathbf c\|^2)$, a nearest codeword has the largest score, and since $\E\|\mathbf X\|^2=p$,
\begin{equation}\label{eq:score}
\Delta(C)=1-\tfrac1p\,\E\max_{\mathbf c\in C}\big(2\langle\mathbf X,\mathbf c\rangle-\|\mathbf c\|^2\big).
\end{equation}
Now fix a member $C$ of a planar family and let $\rho=\max_{\mathbf c\in C}\|\mathbf c\|$.
Write $\mathbf X=R\,(\cos t,\sin t)$, where $R$ has the density $re^{-r^2/2}$ and $t$ is uniform and independent of $R$.
For an angle $t$ let $a_{\mathbf c}(t)=\langle(\cos t,\sin t),\mathbf c\rangle$ and
\[
g_t(r)=\max_{\mathbf c\in C}\big(2a_{\mathbf c}(t)\,r-\|\mathbf c\|^2\big),\qquad h(t)=\E\,g_t(R)=\int_0^\infty g_t(r)\,re^{-r^2/2}dr .
\]
So, by~\eqref{eq:score} with $p=2$, $\Delta(C)=1-\frac12\cdot\frac1{2\pi}\int_0^{2\pi}h(t)\,dt$, and a lower bound of $\Delta(C)$ needs an upper bound of the mean of $h$.

\begin{lemma}[Radial bound]\label{lem:planar-radius}
Let $0=r_0<r_1<\dots<r_n$, let $G_k\ge g_t(r_k)$ for every $k$, and let $S\ge\max_{\mathbf c}2a_{\mathbf c}(t)$.
Then $h(t)\le h^+(t)$, where
\[
h^+(t)=\sum_{k<n}\int_{r_k}^{r_{k+1}}\ell_k(r)\,re^{-r^2/2}dr+\int_{r_n}^\infty\big(G_n+S(r-r_n)\big)re^{-r^2/2}dr
\]
and $\ell_k$ is the affine function with $\ell_k(r_k)=G_k$ and $\ell_k(r_{k+1})=G_{k+1}$.
The integral of $(\alpha+\beta r)\,re^{-r^2/2}$ over $[u,v]$ is $\alpha\big(e^{-u^2/2}-e^{-v^2/2}\big)+\beta\big(ue^{-u^2/2}-ve^{-v^2/2}+\sqrt{\pi/2}\,(\mathrm{erf}(v/\sqrt2)-\mathrm{erf}(u/\sqrt2))\big)$.
\end{lemma}
\begin{proof}
The function $g_t$ is a maximum of affine functions of $r$, hence convex, so on $[r_k,r_{k+1}]$ it lies below its chord, which lies below $\ell_k$.
Each of the affine functions has slope at most $S$, so for $r\ge r_n$ the one that attains $g_t(r)$ gives $g_t(r)\le g_t(r_n)+S(r-r_n)$.
The weight $re^{-r^2/2}$ is positive.
The primitive is checked by differentiation.
\end{proof}

The lemma holds for every choice of knots.
The program takes the breakpoints of $g_t$ below $12$, computed in floating point, and the knot $12$.
It evaluates $h^+(t)$ in ball arithmetic with $G_k=g_t(r_k)$ and $S=\max_{\mathbf c}2a_{\mathbf c}(t)$, so the upper end of the result bounds $h(t)$.

\begin{lemma}[Angular bound]\label{lem:planar-angle}
Let $M=\rho\sqrt{2\pi}$.
Then $t\mapsto h(t)+\frac M2t^2$ is convex, and for every $N\ge1$, with $d=\pi/(3N)$ and $t_j=jd$,
\[
\frac1{2\pi}\int_0^{2\pi}h(t)\,dt\ \le\ \frac1N\Big(\frac{h(t_0)}2+h(t_1)+\dots+h(t_{N-1})+\frac{h(t_N)}2\Big)+\frac{Md^2}{12}.
\]
\end{lemma}
\begin{proof}
For fixed $r$ and $\mathbf c$, the function $t\mapsto2r\,a_{\mathbf c}(t)-\|\mathbf c\|^2$ is a constant plus $2r\|\mathbf c\|$ times the cosine of a shift of $t$, so its second derivative is at least $-2r\|\mathbf c\|\ge-2r\rho$.
So $t\mapsto2r\,a_{\mathbf c}(t)-\|\mathbf c\|^2+r\rho t^2$ is convex, and so is the maximum over $\mathbf c$, which is $g_t(r)+r\rho t^2$.
Integrating against the density of $R$, with $\E R=\sqrt{\pi/2}$, shows that $h(t)+\frac M2t^2$ is convex.
A convex function $q$ on $[\alpha,\beta]$ satisfies $\int_\alpha^\beta q\le\frac{\beta-\alpha}2(q(\alpha)+q(\beta))$.
With $q=h+\frac M2t^2$ and $\beta-\alpha=d$,
\begin{align*}
\int_\alpha^\beta h&\le\frac d2(h(\alpha)+h(\beta))+\frac M2\Big(\frac d2(\alpha^2+\beta^2)-\frac{\beta^3-\alpha^3}3\Big)\\
&=\frac d2(h(\alpha)+h(\beta))+\frac{Md^3}{12}.
\end{align*}
The codebook is invariant under $D_3$, so $h(t+2\pi/3)=h(t)$ and $h(-t)=h(t)$, and the mean of $h$ over the circle is its mean over $[0,\pi/3]$.
Summing over the $N$ intervals and dividing by $\pi/3=Nd$ gives the claim.
\end{proof}

Together, the two lemmas give
\begin{equation}\label{eq:point-bound}
\Delta(C)\ \ge\ 1-\frac12\Big(\frac1N\Big(\frac{h^+(t_0)}2+h^+(t_1)+\dots+h^+(t_{N-1})+\frac{h^+(t_N)}2\Big)+\frac{Md^2}{12}\Big),
\end{equation}
where $t_j=j\pi/(3N)$ is a rational multiple of $\pi$.
The program evaluates the right-hand side in ball arithmetic, at \PlCoverPrec{} bits, and returns a double that is at most its lower end.
We call this number the \emph{point bound} with $N$ steps.
It needs no Voronoi topology, and it holds for every $\boldsymbol\theta$, also where codewords coincide.

\subsection{Two Dimensions: The Symmetry Class}
\label{sec:planar-class-cert}
This subsection covers the windows by bisection trees and proves Theorems~\ref{thm:other-planar} and~\ref{thm:global-planar}.
For T3S1 the cover leaves out a box around the image of $\boldsymbol\theta^\ast$ in $\mathcal D_{\mathrm{T3S1}}$, which we find first.
The six-decimal parameters $\hat{\boldsymbol\theta}$ of C16\nobreakdash-2D do not lie in $\mathcal D_{\mathrm{T3S1}}$, since $\hat{\mathbf w}$ has polar angle $\PlanarQAngle^\circ$, more than $30^\circ$.
Let
\[
\iota(s_0,s_1,s_2,\mathbf w)=(-s_2,\,-s_1,\,-s_0,\,\mathcal S\mathbf w),
\]
where $\mathcal S$ is the reflection in the line at the angle $\pi/6$.
By the proof of Lemma~\ref{lem:planar-symred}, $\iota$ is a composition of the maps of the lemma: the sign change, a rotation and a reflection of $D_3$ applied to $-\mathbf w$, and the reversal of the radii.
It is a linear isometry of $\R^5$, and $\Ct(\iota(\boldsymbol\theta))$ is the image of $\Ct(\boldsymbol\theta)$ under the rotation by $\pi$.
So $\delta_2\circ\iota=\delta_2$, and $\iota(\boldsymbol\theta^\ast)$ is a critical point of $\delta_2$.
The point $\iota(\hat{\boldsymbol\theta})$ lies in $\mathcal D_{\mathrm{T3S1}}$, and we write
\[
\boldsymbol\theta_0=(-2.003005,\,-0.956348,\,0.891481,\,1.745572,\,0.660397)
\]
for its rounding to six decimals.
Let $\mathcal B_0$ and $\mathcal B_1$ be the boxes of half-widths $1/20$ and $1/1280$ around $\boldsymbol\theta_0$, in the maximum norm.

A \emph{bisection tree} of a box is obtained by repeatedly cutting a box into two halves across one coordinate.
Its leaves cover the box.

\begin{lemma}[Cover]\label{lem:planar-cover}
Let the leaves of a bisection tree of the window $\mathcal W_{\mathsf F}$ be of three kinds: \emph{accepted}, for which the smallest point bound over the $32$ corners minus $\frac12\sum_ir_i^2$ exceeds $U_2$; \emph{outside}, which do not meet $\mathcal D_{\mathsf F}$; and, for T3S1 only, \emph{inner}, which lie in $\mathcal B_0$.
Then $\Delta_{\mathsf F}>U_2$ on $\mathcal W_{\mathsf F}\cap\mathcal D_{\mathsf F}$ for T5 and T1S2, and on $(\mathcal W_{\mathsf F}\cap\mathcal D_{\mathsf F})\setminus\mathcal B_0$ for T3S1.
\end{lemma}
\begin{proof}
Such a point lies in a leaf that is neither outside nor inner, hence accepted, and~\eqref{eq:planar-box} with the point bounds at the corners applies.
\end{proof}

The trees are floating-point inputs: a planning program writes each tree as the list of its leaves with their kinds, and the certificate verifies the hypotheses of Lemma~\ref{lem:planar-cover} from this list alone.
The end points of the leaves lie on a dyadic lattice of the window, and the following is checked exactly, in integer and rational arithmetic.
The leaves tile the window: either a single leaf is the whole box, or some midplane of the box is crossed by no leaf and the leaves on each side tile that half.
Every outside leaf violates one of the inequalities that define $\mathcal D_{\mathsf F}$ at all its points.
The bounds with $\sqrt3$ are tested after squaring, such as $y\le x/\sqrt3$ as $3y^2\le x^2$.
Every inner leaf lies in $\mathcal B_0$.
For every accepted leaf, the comparison of the lemma holds for the point bounds at its corners, which are doubles.
In the three trees, it holds with a margin of at least \PlCoverSlack.

\begin{proof}[Proof of Theorem~\ref{thm:other-planar}]
Let $\boldsymbol\theta$ be a member of T5 or of T1S2.
By Lemma~\ref{lem:planar-symred} we may assume $\boldsymbol\theta\in\mathcal D_{\mathsf F}$.
If a codeword has norm at least $6$, Lemma~\ref{lem:planar-window} gives $\Delta_{\mathsf F}(\boldsymbol\theta)>U_2$.
Otherwise $\boldsymbol\theta\in\mathcal W_{\mathsf F}\cap\mathcal D_{\mathsf F}$, and Lemma~\ref{lem:planar-cover} applies to the trees that the certificate verifies.
They have \PlCoverTFive{} accepted leaves for T5 and \PlCoverTOneSTwo{} for T1S2.
\end{proof}

For Theorem~\ref{thm:global-planar}, the tree of T3S1 has \PlCoverTThreeSOne{} accepted leaves.
Two further computations treat $\mathcal B_0$.
Both use the certified evaluation of Appendix~\ref{sec:planar-cert}, which verifies the Voronoi topology on every box that it is applied to.
\begin{itemize}
\item[(a)] A bisection tree of $\mathcal B_0$ has leaves of two kinds.
The \PlInnerInB{} leaves of the first kind lie in $\mathcal B_1$.
For each of the other \PlInnerLeaves{} leaves, the smallest of the lower ends of the certified enclosures of $\delta_2$ at the $32$ corners, minus $\frac12\sum_ir_i^2$, exceeds $U_2'$ by at least \PlInnerSlack.
As above, the certificate verifies the tiling, that the leaves of the first kind lie in $\mathcal B_1$, and the comparisons.
By~\eqref{eq:planar-box}, $\delta_2>U_2'$ on $\mathcal B_0\setminus\mathcal B_1$.
\item[(b)] The box $\mathcal B_1$ is the union of $8^5=\PlInnerBoxes$ equal boxes.
On each of them, an interval Cholesky factorization shows that every matrix in the certified enclosure of the Hessian of $\delta_2$ over the box is positive definite, with pivots at least \PlInnerPivot.
The same program verifies that the image under $\iota$ of the enclosure box of $\boldsymbol\theta^\ast$ lies in the interior of $\mathcal B_1$.
\end{itemize}

\begin{proof}[Proof of Theorem~\ref{thm:global-planar}]
After the symmetry reduction of Lemma~\ref{lem:planar-symred}, Lemmas~\ref{lem:planar-window} and~\ref{lem:planar-cover} and (a) give $\delta_2>U_2'$ outside $\mathcal B_1$.
On $\mathcal B_1$, $\delta_2$ is strictly convex, so its critical point $\iota(\boldsymbol\theta^\ast)$ is its only minimizer there.

\emph{Outside $\mathcal B_1$.} Let $\boldsymbol\theta\in\R^5$.
By Lemma~\ref{lem:planar-symred}, some composition $\chi$ of the maps of that lemma takes $\boldsymbol\theta$ into $\mathcal D_{\mathrm{T3S1}}$, with $\delta_2(\chi(\boldsymbol\theta))=\delta_2(\boldsymbol\theta)$.
If a codeword has norm at least $6$, then $\delta_2(\boldsymbol\theta)>U_2$ by Lemma~\ref{lem:planar-window}.
Otherwise $\chi(\boldsymbol\theta)\in\mathcal W_{\mathrm{T3S1}}$.
If $\chi(\boldsymbol\theta)\notin\mathcal B_0$, then $\delta_2(\boldsymbol\theta)>U_2$ by Lemma~\ref{lem:planar-cover}.
If $\chi(\boldsymbol\theta)\in\mathcal B_0\setminus\mathcal B_1$, then $\delta_2(\boldsymbol\theta)>U_2'$ by (a).
In all these cases $\delta_2(\boldsymbol\theta)>U_2'>\delta_2(\boldsymbol\theta^\ast)$.

\emph{On $\mathcal B_1$.} There remains $\chi(\boldsymbol\theta)\in\mathcal B_1$.
On $\mathcal B_1$ the three radii satisfy $|s_0|\in[2.0022,2.0038]$, $|s_1|\in[0.9555,0.9572]$ and $|s_2|\in[0.8906,0.8923]$.
These intervals are disjoint and do not contain $0$.
Moreover $x>1.74$ and $0<0.65<y<0.67<x/\sqrt3$, so $\mathbf w$ lies off the mirror lines.
By the equivalence in Theorem~\ref{thm:sym2}, the sixteen points are distinct on $\mathcal B_1$.
So $\delta_2$ is twice continuously differentiable on $\mathcal B_1$ by Lemma~\ref{lem:hessian}.
By (b), its Hessian is positive definite there, so $\delta_2$ is strictly convex on the convex set $\mathcal B_1$, and a critical point in $\mathcal B_1$ is the unique minimizer of $\delta_2$ on $\mathcal B_1$.
The critical point $\iota(\boldsymbol\theta^\ast)$ lies in $\mathcal B_1$ by (b).
So $\delta_2(\chi(\boldsymbol\theta))>\delta_2(\iota(\boldsymbol\theta^\ast))=\delta_2(\boldsymbol\theta^\ast)$ unless $\chi(\boldsymbol\theta)=\iota(\boldsymbol\theta^\ast)$.
This proves the inequality of the theorem.

\emph{Equality.} In the case of equality, $\chi(\boldsymbol\theta)=\iota(\boldsymbol\theta^\ast)$.
By Lemma~\ref{lem:planar-symred}, $\chi$ and $\iota$ each either keep the set of the sixteen points or rotate it by $\pi$.
So $\Ct(\boldsymbol\theta)$ is $\Ct(\boldsymbol\theta^\ast)$ or its image under the rotation by $\pi$.
Conversely, both codebooks have the distortion $\delta_2(\boldsymbol\theta^\ast)$.
\end{proof}

The programs for Lemma~\ref{lem:planar-window}, the three trees and (a) and (b) take about half an hour on 24 cores in all.

\subsection{Two Dimensions: The Unrestricted Problem}
\label{sec:planar-full-cert}
For the case $p=2$ of Theorem~\ref{thm:local} we enclose the $32\times32$ Hessian $\mathcal H$ of $\Delta$ with respect to the codewords over the enclosure box of $\boldsymbol\theta^\ast$, so that $\mathcal H(\boldsymbol\theta^\ast)$ lies in the enclosure.
The rotation direction of $C^\ast=\Ct(\boldsymbol\theta^\ast)$ is $\boldsymbol\xi=(J\mathbf c)_{\mathbf c\in C^\ast}$ with $J(x,y)=(-y,x)$.
\begin{proof}[Proof of Theorem~\ref{thm:local} for $p=2$]
By Theorems~\ref{thm:symcrit} and~\ref{thm:cert-planar}, $\nabla\Delta=0$ at $C^\ast$.
We check the hypotheses of Proposition~\ref{prop:strictmin} as in Appendix~\ref{sec:arithmetic}.
The single rotation direction $\boldsymbol\xi$, enclosed over the box, plays the role of $\Xi$, and $Q$ is a $32\times31$ matrix taken from a QR factorization.
Both interval Cholesky factorizations succeed.
The first applies in particular to $\mathcal H(\boldsymbol\theta^\ast)$, and its pivots are at least $\FullHessPivot$.
Proposition~\ref{prop:strictmin}, with $H=2\mathcal H$, then proves the theorem.
\end{proof}

\subsection{Four Dimensions: Reduction}
\label{sec:reduction}
We write $\delta$ as a sum of integrals over the unit cube, for the cubature of Appendix~\ref{sec:cubature}.
We first write the distortion as an integral over three angles and evaluate the expectation over $R$ in closed form.
This closed form has three cases, the radial regimes named below.
The error bound of the cubature uses derivatives of high order of the integrand, so the domain of each integral must lie in one regime.
We therefore choose angular coordinates in which the boundaries between the radial regimes are coordinate planes, and parametrize each resulting piece by the unit cube.

\emph{Folded angles.} Write $\mathbf X=R\boldsymbol\Theta$, where $R\sim\chi_4$, and $\boldsymbol\Theta$ is uniform on $S^3$ and independent of $R$.
The components of $\boldsymbol\Theta$ in the first and in the second plane of $\R^4=\R^2\oplus\R^2$ have norms $\cos\psi$ and $\sin\psi$.
The mixing angle $\psi\in[0,\pi/2]$ has density $\sin2\psi$, because $\cos^2\psi$ is uniform on $[0,1]$.
The directions of the two components are uniform on the circle.
They are independent of each other, of $\psi$ and of $R$.
For $i=1,2$, let $\theta_i\in[0,\pi/3]$ be the angle between the $i$th component and the nearest of the directions $-\mathbf u_0,-\mathbf u_1,-\mathbf u_2$.
The nearest of $\mathbf u_0,\mathbf u_1,\mathbf u_2$ then lies at angle $\tfrac\pi3-\theta_i$ from this component.
The angles $\theta_1$ and $\theta_2$ are independent and uniform on $[0,\pi/3]$.
We call $(\psi,\theta_1,\theta_2)$ the \emph{folded angles}.
Set
\[
h_A=\max\{\cos\psi\cos(\tfrac\pi3-\theta_1),\ \sin\psi\cos(\tfrac\pi3-\theta_2)\},\qquad
h_P=\tfrac{1}{\sqrt2}\left(\cos\psi\cos\theta_1+\sin\psi\cos\theta_2\right).
\]
Here $h_A$ is the largest inner product of $\boldsymbol\Theta$ with the direction $(\mathbf u_j,0)$ or $(0,\mathbf u_j)$ of an axis point.
Likewise, $h_P$ is the largest inner product of $\boldsymbol\Theta$ with the direction $(-\mathbf u_j,-\mathbf u_k)/\sqrt2$ of a product point (Section~\ref{sec:c16-4d}).
A nearest codeword has the largest score $2\langle \mathbf X,\mathbf c\rangle-\|\mathbf c\|^2$.
The best codewords of the axis and product orbits score $2aRh_A-a^2$ and $2bRh_P-b^2$, and the origin scores $0$.
So~\eqref{eq:score} with $p=4$ gives
\[
\delta(a,b)=1-\tfrac14\,\E\max\{0,\ s_AR-a^2,\ s_PR-b^2\},\qquad s_A=2ah_A,\quad s_P=2bh_P.
\]
The aligned family has its own $h_A$ and $h_P$, given below with its coordinates.

\emph{Radial gain.} Let
\[
\Psi(t)=\E(R-t)_+=\tfrac34\sqrt{2\pi}\,\mathrm{erfc}(t/\sqrt2)+\tfrac t2e^{-t^2/2}.
\]
For fixed angles, we call the expectation over $R$, $\mathcal G=\E\max\{0,s_AR-a^2,s_PR-b^2\}$, the \emph{radial gain}.
It is a sum of at most two terms of the form $s\,\Psi(t)$, as we now show.
Let $\kappa=h_P/h_A$.
With $h=h_A$, the terms $s_AR-a^2$ and $s_PR-b^2$ vanish at $R_A=a/(2h)$ and $R_P=b/(2\kappa h)$, and $s_P/s_A=b\kappa/a$.
We say that an orbit \emph{wins} when its term is strictly larger than the other two terms of the maximum that defines $\mathcal G$.
The function $\max\{0,s_AR-a^2\}$ is convex, with slope $s_A$ after its kink at $R_A$.
So the line $s_PR-b^2$ lies above this graph for some $R$ exactly when its slope is larger ($s_P>s_A$) or it lies above the graph at the kink ($s_PR_A>b^2$).
The product orbit therefore wins for some $R$ exactly when $\kappa>a/b$ or $\kappa>b/a$, that is, when $\kappa>\kappa_{\mathrm{lo}}=\min\{a/b,b/a\}$.
In the same way, the axis orbit wins for some $R$ exactly when $\kappa<\kappa_{\mathrm{hi}}=\max\{a/b,b/a\}$.
Hence $\mathcal G=\mathcal G_A=2ah\,\Psi\bigl(\tfrac{a}{2h}\bigr)$ for $\kappa\le\kappa_{\mathrm{lo}}$, and $\mathcal G=\mathcal G_P=2b\kappa h\,\Psi\bigl(\tfrac{b}{2\kappa h}\bigr)$ for $\kappa\ge\kappa_{\mathrm{hi}}$.
Now let $\kappa_{\mathrm{lo}}<\kappa<\kappa_{\mathrm{hi}}$, so that both nonzero orbits win for some $R$.
For $a<b$, put $\zeta=(\kappa-\kappa_{\mathrm{lo}})/(\kappa_{\mathrm{hi}}-\kappa_{\mathrm{lo}})\in(0,1)$.
Then $s_P-s_A=2h(b^2-a^2)\zeta/a>0$, and the axis and product terms are equal only at $R_\ast=(b^2-a^2)/(s_P-s_A)=a/(2h\zeta)$, which exceeds $R_A$ because $\zeta<1$.
So the axis term is largest for $R_A\le R\le R_\ast$ and the product term for $R\ge R_\ast$, and $\mathcal G=\mathcal G_A+(s_P-s_A)\Psi(R_\ast)$.
For $a>b$ the two orbits exchange roles, with $\zeta=(\kappa_{\mathrm{hi}}-\kappa)/(\kappa_{\mathrm{hi}}-\kappa_{\mathrm{lo}})\in(0,1)$.
With $\mathcal G_0=\mathcal G_A$ if $a<b$ and $\mathcal G_0=\mathcal G_P$ if $a>b$, we obtain
\[
\mathcal G=\begin{cases}
\mathcal G_A, & \kappa\le\kappa_{\mathrm{lo}},\\[2pt]
\mathcal G_P, & \kappa\ge\kappa_{\mathrm{hi}},\\[2pt]
\mathcal G_0+\tfrac{2h|b^2-a^2|\zeta}{a}\,\Psi\bigl(\tfrac{a}{2h\zeta}\bigr), & \text{otherwise}.
\end{cases}
\]
We call the three cases the \emph{radial regimes}.
The third is the \emph{band}, in which both nonzero orbits compete, and $\zeta$ is the \emph{band coordinate}.
For $a=b$ the band is empty.
By the symmetry that swaps the two planes, it suffices to integrate over the half of the angle domain where $h_A=\cos\psi\cos\phi_1$, with $\phi_i=\tfrac\pi3-\theta_i$, and to double the result.
This gives
\[
\delta(a,b)=1-\frac{9}{2\pi^2}\int\mathcal G\,\sin2\psi\,d\psi\,d\theta_1\,d\theta_2.
\]

\emph{Coordinates for $\Cf$.} On the half domain, $\kappa=h_P/h_A=k_1+\sigma$ with $k_i=\cos\theta_i/(\sqrt2\cos\phi_i)$ and $\sigma=k_2\tan\psi\cos\phi_2/\cos\phi_1$.
We use $(\sigma,k_2,\kappa)$ as coordinates, so that the boundaries between the radial regimes are planes.
As $\theta_i$ runs over $[0,\pi/3]$, $k_i$ decreases from $M=\sqrt2$ to $m=1/(2\sqrt2)$, and the condition $h_A=\cos\psi\cos\phi_1$ reads $\sigma\le k_2$.
So the half domain is
\[
k_2\in[m,M],\qquad 0\le\sigma\le k_2,\qquad k_1=\kappa-\sigma\in[m,M].
\]
Since $\cos\theta_i=\cos(\tfrac\pi3-\phi_i)$, we have $k_i=m+\sqrt{3/8}\,\tan\phi_i$.
With $Q(k)=4(k-m)^2+\tfrac32$ we therefore have $\cos^2\phi_i=3/(2Q(k_i))$ and $|d\theta_i|=\sqrt6\,dk_i/Q(k_i)$.
With $Q_i=Q(k_i)$ and $t^2=Q_2\sigma^2/(Q_1k_2^2)=\tan^2\psi$,
\[
h=\sqrt{\frac{3}{2Q_1(1+t^2)}},\qquad
\sin2\psi\,d\psi\,d\theta_1\,d\theta_2=\frac{12\,\sigma}{k_2^2Q_1^2(1+t^2)^2}\,d\sigma\,dk_2\,d\kappa .
\]
The weight follows from $\sin2\psi\,d\psi=2t\,dt/(1+t^2)^2$, from $d\theta_1\,d\theta_2=6\,dk_1\,dk_2/(Q_1Q_2)$, and from the substitutions $t=\sigma\sqrt{Q_2/Q_1}/k_2$ at fixed $k_1,k_2$ and $\kappa=k_1+\sigma$.

\emph{Coordinates for $\Cfp$.} Here the axis and product orbits use the same triangle directions.
Let $\theta_i\in[0,\pi/3]$ now be the angle between the $i$th component of $\boldsymbol\Theta$ and the nearest of $\mathbf u_0,\mathbf u_1,\mathbf u_2$.
Then
\[
h_A=\max\{\cos\psi\cos\theta_1,\ \sin\psi\cos\theta_2\},\qquad
h_P=\tfrac{1}{\sqrt2}\left(\cos\psi\cos\theta_1+\sin\psi\cos\theta_2\right).
\]
On the half domain, $h=\cos\psi\cos\theta_1$ and $\kappa=(1+\tan\psi\cos\theta_2/\cos\theta_1)/\sqrt2$, which lies in $[1/\sqrt2,\sqrt2]$.
We use $x_i=\sqrt3\tan(\theta_i/2)\in[0,1]$, so that $\cos\theta_i=(3-x_i^2)/(3+x_i^2)$ and $d\theta_i=2\sqrt3\,dx_i/(3+x_i^2)$.
With $\tau=\cos\theta_1/\cos\theta_2$ and $t=(\sqrt2\kappa-1)\tau=\tan\psi$,
\[
h=\frac{\cos\theta_1}{\sqrt{1+t^2}},\qquad
\sin2\psi\,d\psi\,d\theta_1\,d\theta_2=\frac{24\sqrt2\,t\,\tau}{(1+t^2)^2(3+x_1^2)(3+x_2^2)}\,dx_1\,dx_2\,d\kappa .
\]

\emph{Pieces.} In both coordinate systems the regime boundaries $\kappa=\kappa_{\mathrm{lo}}$ and $\kappa=\kappa_{\mathrm{hi}}$ are coordinate planes, which we call the regime planes.
For $\Cf$, the half domain is described by $0\le\sigma\le M$, $\max\{m,\sigma\}\le k_2\le M$ and $\sigma+m\le\kappa\le\sigma+M$.
We first cut the range of $\sigma$.
One cut is at $\sigma=m$, where the lower end of the range of $k_2$ changes.
The other cuts are at those of the values $\kappa_{\mathrm{lo}}-m$, $\kappa_{\mathrm{lo}}-M$, $\kappa_{\mathrm{hi}}-m$ and $\kappa_{\mathrm{hi}}-M$ that lie in $(0,M)$.
At these values a regime plane meets the face $\kappa=\sigma+m$ or $\kappa=\sigma+M$ of the half domain.
On each $\sigma$-interval, the regime planes then cut the range of $\kappa$.
This gives between two and ten polytopes, depending on $b/a$ (nine near the optimum).
For $\Cfp$, the coordinate $\kappa$ runs over all of $[1/\sqrt2,\sqrt2]$ for fixed $x_1,x_2$, so the half domain is the box $[0,1]^2\times[1/\sqrt2,\sqrt2]$.
The two regime planes split it into at most three slabs.
Each piece is the image of the unit cube under a map that is affine in each coordinate given the previous ones, with coefficients that depend on the parameters.
The Jacobian of this map multiplies the weight above.

\subsection{Four Dimensions: Regularity}
\label{sec:regularity}
The validated computations for $\Cf$ use parameter derivatives of $\delta$ up to third order.
We show that they exist and can be taken under the integral sign.
We parametrize the family by $a$ and $\omega=b/a$.
The piece structure changes only when two of the cuts above coincide or one of them reaches $0$ or $M$.
For $\omega\ge1$, where $\kappa_{\mathrm{hi}}=\omega$ and $\kappa_{\mathrm{lo}}=1/\omega$, this happens when $\kappa_{\mathrm{hi}}=\kappa_{\mathrm{lo}}$ (at $\omega=1$), $\kappa_{\mathrm{hi}}-M=0$ (at $\omega=\sqrt2$), $\kappa_{\mathrm{hi}}-M=\kappa_{\mathrm{lo}}-m$ (at $\omega=\tfrac12(\tfrac34\sqrt2+\sqrt{41/8})$), $\kappa_{\mathrm{hi}}-m=M$ (at $\omega=\tfrac54\sqrt2$) and $\kappa_{\mathrm{lo}}-m=0$ (at $\omega=2\sqrt2$).
It also happens at the reciprocals of these five values.
Between two consecutive values, each piece map and the integrand on the fixed unit cube are smooth functions of the parameters and of the cube coordinates.
Let $r=a/(2h\zeta)$ be the argument of $\Psi$ in the band term; for $a<b$ it is the $R_\ast$ of Appendix~\ref{sec:reduction}.
Near the face where the band coordinate $\zeta$ vanishes, $r\to\infty$.
There the band term and all its derivatives tend to zero, because they are bounded by products of polynomials in $r$ and $e^{-r^2/2}$.
The integrand and its parameter derivatives are therefore continuous on the closed cube, and we differentiate under the integral sign.
Hence $\delta$ is $C^\infty$ in $(a,\omega)$ on each such interval.
All derivatives used below are taken inside one such interval.

Appendixes~\ref{sec:cubature} and~\ref{sec:farfield} use closed forms of the first derivatives.
These can be taken before the change of coordinates.
For $a\ne b$ and fixed angles, any two of the three terms in the maximum that defines $\mathcal G$ agree for at most one value of $R$.
Hence $\mathcal G$ is continuously differentiable in $(a,b)$, with
\[
\partial_a\mathcal G=\E\big[(2h_AR-2a)\mathbf 1\{\text{the axis orbit wins}\}\big],\qquad
\partial_b\mathcal G=\E\big[(2h_PR-2b)\mathbf 1\{\text{the product orbit wins}\}\big].
\]
These derivatives are bounded uniformly in the angles, and the angle domain does not depend on the parameters.
By dominated convergence,
\[
\nabla\delta=-\frac{9}{2\pi^2}\int\nabla\mathcal G\,\sin2\psi\,d\psi\,d\theta_1\,d\theta_2,
\]
where $\nabla$ is the gradient in $(a,b)$.
In each radial regime, $\partial_a\mathcal G$ and $\partial_b\mathcal G$ have closed forms in $\Psi(t)$, $\Pr(R\ge t)$ and $\E[R\,\mathbf 1\{R\ge t\}]$.
The gradient in $(a,\omega)$ follows by the chain rule.

\subsection{Four Dimensions: Cubature}
\label{sec:cubature}
On each piece we use a tensor Gauss--Legendre rule with $n=6$ nodes per coordinate on sub-boxes of the unit cube.
The functions $\Psi(t)$, $\Pr(R\ge t)$ and $\E[R\,\mathbf 1\{R\ge t\}]$ decrease in $t$, so on a wide argument we enclose them by their values at its endpoints.
In interval Taylor arithmetic, $\Psi$ of a series follows by integrating the series of its derivative $\Psi'(t)=-\Pr(R\ge t)$.
Three ingredients make the rule rigorous.
\begin{enumerate}
\item \emph{Nodes, weights and remainder.} The nodes and weights are the enclosures of Appendix~\ref{sec:arithmetic}.
  The one-variable rule has the error bound~\eqref{eq:gl-remainder}, and the weights are positive.
  On a sub-box with side lengths $L_1,L_2,L_3$, the error of the tensor rule is therefore at most
  \[
  \sum_{i=1}^3\frac{(n!)^4}{(2n+1)\,((2n)!)^2}\,L_i^{2n+1}\prod_{j\ne i}L_j\cdot
  \sup\Big|\frac{\partial_i^{2n}f}{(2n)!}\Big|,
  \]
  where the supremum is enclosed by interval Taylor arithmetic over the sub-box.
\item \emph{Band term near the face $\zeta=0$.} On a band sub-box that touches this face, the argument $r$ of $\Psi$ (Appendix~\ref{sec:regularity}) is unbounded, and interval Taylor arithmetic cannot enclose the band term.
  On band sub-boxes with $r\ge r_0$ throughout, for some $r_0\ge7$, we may therefore drop the band term from the integrand.
  Its integral over the sub-box is bounded by the volume times the supremum of its absolute value, and we add this bound to the remainder.
  We do so when this supremum is at most half of the bound that item~3 sets for the remainder of the sub-box; otherwise a sub-box that touches the face is bisected towards it.
  The threshold $7$ is a convenient choice.
  The band term of $\mathcal G$ lies between $0$ and $\tfrac{2h|b^2-a^2|\zeta}{a}\Psi(r_0)$.
  The band terms of $\partial_a\mathcal G$ and $\partial_b\mathcal G$ are at most $2\big(a\Pr(R\ge r_0)+h\,\E[R\,\mathbf 1\{R\ge r_0\}]\big)$ and $2\big(b\Pr(R\ge r_0)+\kappa h\,\E[R\,\mathbf 1\{R\ge r_0\}]\big)$ in absolute value.
  For the second and third Taylor coefficients, we write the band term as $\tfrac{2h|b^2-a^2|}{a}R_A\,\Psi_1(\zeta/R_A)$ with $\Psi_1(q)=q\,\Psi(1/q)$.
  With $r=1/q$,
  \[
  \Psi_1'(q)=\E[R\,\mathbf 1\{R\ge r\}],\qquad \tfrac12\Psi_1''(q)=\tfrac14r^6e^{-r^2/2},\qquad
  \tfrac16\Psi_1'''(q)=\tfrac1{12}r^7(r^2-6)e^{-r^2/2}\le\tfrac1{12}r^9e^{-r^2/2}.
  \]
  These three functions are nonnegative for $r\ge7$, and the first two and the last bound decrease in $r$.
  So each lies between $0$ and its value, or its bound, at $r_0$, and the chain rule for truncated series gives the coefficients.
\item \emph{Refinement and summation.} Sub-boxes are bisected until the remainder of each is at most the tolerance times its volume, divided by the number of pieces.
  These thresholds are computed in floating point and only steer the refinement.
  The final sum over the sub-boxes is formed in ball arithmetic.
  Its ball includes the certified error: the sum of the remainders, rounded upward.
  The tolerance refers to the integral over the cubes.
  The error of $\delta$ is smaller by the factor $9/(2\pi^2)$.
  For example, the tolerance is $\TolPoint$ for $\delta$ at the six-decimal parameters, $\TolHess$ and $\TolThird$ for the second and third Taylor coefficients of Appendix~\ref{sec:global-cert}, between $\TolVertexLo$ and $\TolVertexHi$ for the corner values there, and $\TolAligned$ for the aligned family.
\end{enumerate}

The parameter derivatives of $\delta$ are enclosed as follows.
First derivatives are enclosed by integrating the closed forms of $\partial_a\mathcal G$ and $\partial_b\mathcal G$ over the same pieces (Appendix~\ref{sec:regularity}).
For second and third derivatives, the parameters are entered as truncated Taylor series along a direction, and the cubature encloses each Taylor coefficient of the integral.
The cubature remainder of such a coefficient is enclosed with nested series: a Taylor series in a cube coordinate whose coefficients are Taylor series along the direction.

\subsection{Four Dimensions: Critical Point}
\label{sec:local-cert}
For Theorem~\ref{thm:cert-local} we work in the coordinates $(a,\omega)$ and use the Krawczyk test of Appendix~\ref{sec:arithmetic}, as for the planar family.
In this subsection, the gradient $\nabla\delta$ and the Hessian of $\delta$ refer to these coordinates.
Let $\mathbf c_0$ be the numerical minimizer that the computation uses as center.
It is a pair of doubles, and to ten decimals
\[
\mathbf c_0\approx(\LocCentreRhoTen,\ \LocCentreOmegaTen).
\]
We call $B=\mathbf c_0\pm10^{-6}$, with its endpoints rounded to doubles, the \emph{Krawczyk box}.
Let $\mathcal K$ be the Krawczyk operator~\eqref{eq:krawczyk} for $f=\delta$ on $B$.

\begin{proof}[Proof of Theorem~\ref{thm:cert-local}]
The proof has five steps.
\begin{enumerate}
\item We enclose $\delta(\mathbf c_0)$ and $\nabla\delta(\mathbf c_0)$, the Hessian over $B$, and $\delta$ at the six-decimal parameters.
  The Hessian enclosure comes from second-order Taylor coefficients along the directions $(1,0)$, $(0,1)$ and $(1,1)$; the mixed entry follows by polarization.
\item The operator $\mathcal K$ lies in the interior of $B$, so $B$ contains exactly one critical point of $\delta$.
  A second Krawczyk test narrows the enclosure to that of the theorem.
  Its box has half-width \LocRefineRadius{} around the midpoint of $\mathcal K$, with its endpoints rounded to doubles.
  This box lies inside $B$, so it isolates the same critical point.
\item The interval Hessian is positive definite on $B$: its diagonal entries are positive and the lower bound of its determinant is $\LocDetLower$.
  Hence $\delta$ is strictly convex on $B$, and its critical point is its unique minimizer there.
\item The box of Theorem~\ref{thm:cert-local} has half-width \LocRadius{} around the eight-decimal center $(\LocCentreRho,\LocCentreOmega)$.
  It lies more than $\LocBoxMargin$ inside $B$ and contains $\mathcal K$, so uniqueness carries over to it.
  The six-decimal parameters also lie in $B$, so $\delta$ at these parameters is at least $\delta(a^\ast,b^\ast)$ by Step~3.
\item A Taylor expansion at $\mathbf c_0$ with the interval Hessian, evaluated over $\mathcal K$, gives the lower end of the enclosure of $\delta(a^\ast,b^\ast)$.
  By Step~3, $\delta(a^\ast,b^\ast)$ is the minimum of $\delta$ on $B$, so the upper end is the certified upper bound of $\delta(\mathbf c_0)$.
  The excess bound $\FamExcess$ is the upper end of the enclosure of $\delta$ at the six-decimal parameters minus the lower end of the enclosure of $\delta(a^\ast,b^\ast)$.
  It is therefore essentially the width of these enclosures.
\end{enumerate}
\end{proof}

\subsection{Four Dimensions: Far-Field Window}
\label{sec:farfield}
The proofs of Theorems~\ref{thm:cert-global} and~\ref{thm:cert-aligned} first restrict the radii to a bounded window, given by the following lemma.

\begin{lemma}[Far-field window; computer-assisted]\label{lem:farfield}
Let $U=\FarU$, and let $C=\{0\}\cup\mathcal A_a\cup\mathcal P$, where $\mathcal A_a$ is the axis orbit of radius $a$ and $\mathcal P$ is $\mathcal P_b$ or $\mathcal P^+_b$, of radius $b$.
If $\Delta(C)\le U$, then $a_{\min}<a<a_{\max}$ and $b_{\min}<b<b_{\max}$.
The endpoints are doubles with $\FarAminLo<a_{\min}<\FarAminHi$, $\FarBminLo<b_{\min}<\FarBminHi$, $\FarAmaxLo<a_{\max}<\FarAmaxHi$ and $\FarBmaxLo<b_{\max}<\FarBmaxHi$.
\end{lemma}

We call the set $a_{\min}<a<a_{\max}$, $b_{\min}<b<b_{\max}$ the \emph{window}.

\begin{proof}
For a codebook $C$ that contains the origin, let $g(C)=\E\max_{\mathbf c\in C}(2\langle \mathbf X,\mathbf c\rangle-\|\mathbf c\|^2)$ be its gain, so that $\Delta(C)=1-g(C)/4$ by~\eqref{eq:score}.
The condition $\Delta\le U$ means $g\ge g_U$ with $g_U=4(1-U)\ge\FarGamma$.

First, we split the gain between the two orbits.
Since $\max\{0,x,y\}\le\max\{0,x\}+\max\{0,y\}$, the gain of $C$ is at most $g_A(a)+g_P(b)$, the gains of $\{0\}\cup\mathcal A_a$ and $\{0\}\cup\mathcal P$.
The two choices of $\mathcal P$ are negatives of each other and have the same gain.

Second, we bound the gain of one orbit from above.
We take $Z$, $\varphi$ and $f$ from the paragraph before Lemma~\ref{lem:planar-far}.
For $k$ codewords of norm $r$, each $\langle \mathbf X,\mathbf c\rangle$ has the distribution of $rZ$, so bounding the maximum by the sum gives
\[
g\le\sum_{\mathbf c}\E(2\langle \mathbf X,\mathbf c\rangle-r^2)_+=k\,f(r) .
\]
This bound is at most $2kr\varphi(0)$, and it decreases in $r$ for $r\ge2$ by the proof of Lemma~\ref{lem:planar-far}.

On $[\FarCellLo,\FarCellHi]$ we enclose $g_A$ and $g_P$ by certified cubature of the radial gains $\mathcal G_A$ and $\mathcal G_P$ over the angles, in the coordinates for $\Cf$, on \FarIntervals{} radius intervals for each orbit.
Their derivatives are the integrals of $\partial_a\mathcal G_A$ and $\partial_b\mathcal G_P$, by the argument of Appendix~\ref{sec:regularity} with one term fewer in the maximum.
On each interval, a mean-value bound combines an enclosure of the gain at the midpoint with an enclosure of its derivative over the interval.
Outside $[\FarCellLo,\FarCellHi]$ we use the bound $k\,f(r)$.
Together they give $\sup_ag_A\le\FarSupA$ and $\sup_bg_P\le\FarSupP$.

Third, we combine the two steps.
If $g\ge g_U$, the first two steps give the lower bounds $g_A(a)\ge g_U-\sup g_P\ge\FarNeedA$ and $g_P(b)\ge g_U-\sup g_A\ge\FarNeedP$.
Outside the window, the bound $k\,f(r)$ gives upper bounds: $g_A(a)\le\FarOutAlo$ for $a\le a_{\min}$ and $g_A(a)\le\FarOutAhi$ for $a\ge a_{\max}$, and $g_P(b)\le\FarOutPlo$ for $b\le b_{\min}$ and $g_P(b)\le\FarOutPhi$ for $b\ge b_{\max}$.
All four upper bounds are below the corresponding lower bounds, which proves the lemma.
\end{proof}

\subsection{Four Dimensions: The Aligned Family}
For Theorem~\ref{thm:cert-aligned} we cover the window by a quadtree of rectangles in the coordinates $(a,b)$, started from a $16\times16$ grid.
In this subsection, $\Delta$ is the distortion of the aligned family as a function of the shell radii, and $\Delta(\mathbf z)$ is its value at the point $\mathbf z=(a,b)$.

\begin{proof}[Proof of Theorem~\ref{thm:cert-aligned}]
Each rectangle needs one certified value and a Lipschitz bound.
We first derive the Lipschitz bound.
By Lemma~\ref{lem:standard}(iii) and the chain rule, the derivative of the distortion of a codebook $\{0\}\cup\mathcal A_a\cup\mathcal P$ is $\partial_a\Delta=\tfrac12\big(a\Pr(\mathbf X\in A)-\E[\langle \mathbf X,\mathbf e\rangle\mathbf 1\{\mathbf X\in A\}]\big)$.
Here $A$ is the union of the axis cells, and on $A$, $\mathbf e$ is the direction of the axis codeword whose cell contains $\mathbf X$.
On $A$ the codeword beats the origin, so $a/2\le\langle \mathbf X,\mathbf e\rangle\le\|\mathbf X\|$.
Hence $-\tfrac12\E\|\mathbf X\|\le\partial_a\Delta\le\tfrac a4$, so $|\partial_a\Delta|\le\tfrac12\max\{a,\E\|\mathbf X\|\}$ with $\E\|\mathbf X\|=\tfrac34\sqrt{2\pi}$.
Likewise $|\partial_b\Delta|\le\tfrac12\max\{b,\E\|\mathbf X\|\}$.
Let a rectangle have center $\mathbf z$, half-widths $(r_a,r_b)$ and upper corner $(a_1,b_1)$.
On this rectangle,
\[
\Delta\ \ge\ \Delta(\mathbf z)-\tfrac12\max\{a_1,\E\|\mathbf X\|\}\,r_a-\tfrac12\max\{b_1,\E\|\mathbf X\|\}\,r_b .
\]
A rectangle is accepted when this lower bound, evaluated with a certified lower bound of $\Delta(\mathbf z)$, exceeds $U$.
Otherwise it is split.

The quadtree ends with $\AlignedBoxes$ accepted rectangles, and the smallest certified lower bound is $\AlignedMinLower>U$.
Outside the window, $\Delta>U$ by Lemma~\ref{lem:farfield}.
Theorem~\ref{thm:cert-aligned} states $U$ rounded down to thirteen decimals.
This value is still at least the distortion of C16\nobreakdash-4D at its six-decimal parameters (Theorem~\ref{thm:cert-local}), which proves the theorem.
\end{proof}

\subsection{Four Dimensions: Global Optimum of the Family}
\label{sec:global-cert}
\begin{proof}[Proof of Theorem~\ref{thm:cert-global}]
The proof has three steps.
First, Lemma~\ref{lem:semiconcave} gives a lower bound on a rectangle from its corner values.
It applies to $\Cf$ with $p=4$ and $\boldsymbol\theta=(a,b)$, since every codeword has the form $0$, $a\mathbf e$ or $b\mathbf f$ with fixed unit vectors $\mathbf e,\mathbf f\in\R^4$.
Let $[a_0,a_1]\times[b_0,b_1]$ be a rectangle with corners $\mathbf z_{ij}=(a_i,b_j)$, and let $\lambda_{ij}(a,b)$ be the bilinear interpolation weights.
The first inequality of~\eqref{eq:box-bound} reads
\begin{equation}\label{eq:rect-bound}
\delta(a,b)\ \ge\ \sum_{i,j}\lambda_{ij}(a,b)\,\delta(\mathbf z_{ij})
-\tfrac14\big((a-a_0)(a_1-a)+(b-b_0)(b_1-b)\big).
\end{equation}
To bound the right-hand side from below, we split the rectangle into an $8\times8$ grid of sub-rectangles.
On each sub-rectangle, the bilinear term is smallest at one of its corners, and we bound the subtracted quadratic term by its maximum over the sub-rectangle.
Since the weights are nonnegative, the bound needs only certified lower bounds of $\delta$ at the four corners of the rectangle.

Second, a quadtree shows that $\delta$ exceeds the threshold $U$ of Lemma~\ref{lem:farfield} on the window outside the image of a small box around the optimum.
This threshold exceeds the certified upper bound $\DsixUpper$ of $\delta$ at the six-decimal parameters, and hence $\delta(a^\ast,b^\ast)$.
The quadtree works in the coordinates $(a,b)$ and starts from an $\GlobalRootGrid\times\GlobalRootGrid$ grid on the window.
It accepts $\GlobalBoxes$ rectangles, on which the right-hand side of \eqref{eq:rect-bound} exceeds $U$ by at least $\GlobalMargin$.
It uses certified values at $\GlobalVertices$ corners.
The remaining \GlobalInner{} rectangles lie in the image of the small box $\mathcal B$ under $(a,\omega)\mapsto(a,a\omega)$.
In the coordinates $(a,\omega)$, $\mathcal B=\mathbf c_{\mathcal B}\pm\PiRadius$, with its endpoints rounded to doubles.
The center $\mathbf c_{\mathcal B}\approx\PiCentre$ is a pair of doubles, the midpoint of the enclosure from the second Krawczyk test.
The box $\mathcal B$ is not the Krawczyk box $B$ of Appendix~\ref{sec:local-cert}: it is larger and has another center.

The rectangles are floating-point inputs: a planning program chooses them.
The certificate stores its results and then checks three facts from the stored data alone, in exact rational arithmetic.
On every accepted rectangle, the bound of the first step exceeds $U$, with the stored certified lower bounds at the corners.
Every remaining rectangle lies in the image of $\mathcal B$.
The accepted and the remaining rectangles include all leaves of a quadtree started from the $\GlobalRootGrid\times\GlobalRootGrid$ grid, so they cover the window.

Third, $\delta$ is strictly convex on $\mathcal B$.
The box $\mathcal B$ lies inside $1<\omega<\sqrt2$, where the piece structure does not change, so $\delta$ is $C^\infty$ on $\mathcal B$ (Appendix~\ref{sec:regularity}).
We bound the Hessian of $\delta$ in the coordinates $(a,\omega)$ by a centered form: its certified value at $\mathbf c_{\mathcal B}$, plus enclosures of all third derivatives over $\mathcal B$ times the box radius.
The third derivatives follow by polarization from third-order Taylor coefficients along the directions $(1,0)$, $(0,1)$, $(1,1)$ and $(1,-1)$.
This gives
\[
\partial_a^2\delta\in\PiHaa,\qquad
\partial_a\partial_\omega\delta\in\PiHab,\qquad
\partial_\omega^2\delta\in\PiHbb.
\]
Every symmetric matrix with these entries has determinant at least $\PiHaaLo\cdot\PiHbbLo-\PiHabAbs^2\ge\PiDetLo$.
Its smallest eigenvalue is at least the determinant divided by the trace, $\PiDetLo/\PiTrace\ge\PiLamLo$.
The box $\mathcal B$ contains the Krawczyk box $B$ and hence the critical point $(a^\ast,b^\ast)$, so $(a^\ast,b^\ast)$ is the only minimizer of the strictly convex function $\delta$ on $\mathcal B$.

Outside the window, $\delta>U$ by Lemma~\ref{lem:farfield}, and on the rest of the window outside the image of $\mathcal B$ the quadtree gives $\delta>U$.
So $\delta>U>\delta(a^\ast,b^\ast)$ outside the image of $\mathcal B$.
On the image of $\mathcal B$, the third step gives $\delta>\delta(a^\ast,b^\ast)$ except at $(a^\ast,b^\ast)$.
This proves the theorem.
\end{proof}

A separate re-check, from the stored data alone, repeats the rectangle checks, re-derives the Hessian bounds of the third step in exact rational arithmetic, and checks $U$, the window and $\mathcal B$ against Lemma~\ref{lem:farfield} and the third step.

\subsection{Four Dimensions: The Unrestricted Problem}
\label{sec:full4-cert}
For the case $p=4$ of Theorem~\ref{thm:local} we enclose the $64\times64$ Hessian $H$ of $\bar\Delta$ at $C^\ast=\Cf(a^\ast,b^\ast)$ and apply Proposition~\ref{prop:strictmin}.
By Lemma~\ref{lem:hessian}, $H$ is made of the masses $w_i$ and of the moments of degree $0$, $1$ and $2$ of $\varphi_4$ over the facets $F_{ik}$, which are three-dimensional polyhedra.
The masses follow from the facet moments (Lemma~\ref{lem:facet-mass}), and the symmetry group gives the moments of every facet from those of one pair of codewords in each orbit.
Each facet corresponds to a polyhedron in $\R^3$ whose constraint data are known only as intervals, because $(a^\ast,b^\ast)$ is.
We clip it to a cube and enclose the clipped part between two polytopes with rational data (Lemma~\ref{lem:squeeze}), whose vertices and faces are found in exact arithmetic.
The divergence theorem, applied twice, reduces the moments of a polytope to integrals along its edges (Lemmas~\ref{lem:poly-moments} and~\ref{lem:radial}), which Arb encloses.
We number the codewords $\mathbf c_0=0$ and $\mathbf c_1,\dots,\mathbf c_{15}$, and we write $\mathbf n_{ik}=(\mathbf c_k-\mathbf c_i)/L_{ik}$.

\emph{Moments of the facets.} For a facet $F=F_{ik}$ let
\[
M^0_{ik}=\int_F\varphi_4\,d\sigma,\qquad \mathbf M^1_{ik}=\int_F\mathbf x\,\varphi_4\,d\sigma,\qquad
M^2_{ik}=\int_F\mathbf x\mathbf x^\top\varphi_4\,d\sigma .
\]
Expanding the product gives, for all vectors $\mathbf a$ and $\mathbf b$,
\begin{equation}\label{eq:facet-expand}
\int_F(\mathbf x-\mathbf a)(\mathbf x-\mathbf b)^\top\varphi_4\,d\sigma
=M^2_{ik}-\mathbf M^1_{ik}\mathbf b^\top-\mathbf a(\mathbf M^1_{ik})^\top+M^0_{ik}\,\mathbf a\mathbf b^\top .
\end{equation}
So the blocks of Lemma~\ref{lem:hessian} are known once $w_i$, $M^0_{ik}$, $\mathbf M^1_{ik}$ and $M^2_{ik}$ are known.
If the common face of two cells has dimension less than $3$, its three moments are zero.

An orthogonal map $g$ with $gC=C$ maps the cell of $\mathbf c$ onto the cell of $g\mathbf c$, and it preserves $\varphi_4$ and the surface measure.
So if $g\mathbf c_i=\mathbf c_{i'}$ and $g\mathbf c_k=\mathbf c_{k'}$, then $F_{i'k'}=gF_{ik}$, and the change of variables $\mathbf x\mapsto g\mathbf x$ gives
\begin{equation}\label{eq:facet-sym}
M^0_{i'k'}=M^0_{ik},\qquad \mathbf M^1_{i'k'}=g\mathbf M^1_{ik},\qquad M^2_{i'k'}=gM^2_{ik}g^\top .
\end{equation}

\begin{lemma}[Masses from the facet moments]\label{lem:facet-mass}
For a codebook of distinct points in $\R^4$ and every $i$, $\mathbf m_i=-\sum_k\mathbf n_{ik}M^0_{ik}$.
If moreover $\nabla\bar\Delta=0$ at the codebook, then $w_i=\langle\mathbf m_i,\mathbf c_i\rangle/\|\mathbf c_i\|^2$ for every $\mathbf c_i\ne0$.
\end{lemma}
\begin{proof}
Since $\nabla\varphi_4=-\mathbf x\varphi_4$, the divergence theorem on the part of the cell $\mathcal V_{\mathbf c_i}$ inside the ball of radius $r$ gives $\int_{\mathcal V_{\mathbf c_i},\,\|\mathbf x\|\le r}\mathbf x\,\varphi_4=-\int\mathbf n\,\varphi_4\,d\sigma$ over the boundary of this part, with $\mathbf n$ the outer normal.
The cell is a convex polyhedron whose facets are the $F_{ik}$, with outer normal $\mathbf n_{ik}$.
The part of the boundary on the sphere has area at most that of the sphere, and $\varphi_4$ equals $(2\pi)^{-2}e^{-r^2/2}$ there, so its contribution tends to $0$ as $r\to\infty$.
This gives the first identity.
By Lemma~\ref{lem:standard}(iii), $\nabla\bar\Delta=0$ means $\mathbf m_i=w_i\mathbf c_i$, which gives the second.
\end{proof}

The mass of the cell of the origin is then $w_0=1-\sum_{i\ge1}w_i$.

\emph{A facet as a polyhedron.} Fix $i\ne k$.
Let $\mathbf n=\mathbf n_{ik}$ and $h=(\|\mathbf c_k\|^2-\|\mathbf c_i\|^2)/(2L_{ik})$.
The points at the same distance from $\mathbf c_i$ and $\mathbf c_k$ form the hyperplane $\{\langle\mathbf x,\mathbf n\rangle=h\}$.
Let $E$ be a $4\times3$ matrix whose columns are orthonormal and orthogonal to $\mathbf n$, and write the points of the hyperplane as $\mathbf x=h\mathbf n+E\mathbf z$, $\mathbf z\in\R^3$.
Then $\|\mathbf x\|^2=h^2+\|\mathbf z\|^2$, the surface measure is $d\mathbf z$, and $\varphi_4(\mathbf x)=c_h\,e^{-\|\mathbf z\|^2/2}$ with $c_h=(2\pi)^{-2}e^{-h^2/2}$.
A point of the hyperplane lies in $F_{ik}$ exactly when no other codeword is nearer: $\|\mathbf x-\mathbf c_l\|^2\ge\|\mathbf x-\mathbf c_i\|^2$, that is, $2\langle\mathbf x,\mathbf c_l-\mathbf c_i\rangle\le\|\mathbf c_l\|^2-\|\mathbf c_i\|^2$, for every $l\ne i,k$.
So $F_{ik}$ corresponds to the polyhedron
\[
P=\{\mathbf z\in\R^3:\ \langle\mathbf a_l,\mathbf z\rangle\le b_l\ \ (l\ne i,k)\},\qquad
\mathbf a_l=E^\top(\mathbf c_l-\mathbf c_i),\quad
b_l=\tfrac12\big(\|\mathbf c_l\|^2-\|\mathbf c_i\|^2\big)-h\langle\mathbf n,\mathbf c_l-\mathbf c_i\rangle .
\]
With $\mu_0=\int_Pe^{-\|\mathbf z\|^2/2}d\mathbf z$, $\boldsymbol\mu_1=\int_P\mathbf z\,e^{-\|\mathbf z\|^2/2}d\mathbf z$ and $\mu_2=\int_P\mathbf z\mathbf z^\top e^{-\|\mathbf z\|^2/2}d\mathbf z$,
\begin{equation}\label{eq:facet-lift}
\begin{gathered}
M^0_{ik}=c_h\mu_0,\qquad \mathbf M^1_{ik}=c_h\,(h\mu_0\mathbf n+E\boldsymbol\mu_1),\\
M^2_{ik}=c_h\,\big(h^2\mu_0\mathbf n\mathbf n^\top+h\,\mathbf n(E\boldsymbol\mu_1)^\top+h\,(E\boldsymbol\mu_1)\mathbf n^\top+E\mu_2E^\top\big).
\end{gathered}
\end{equation}
The program computes $E$ in ball arithmetic, as three columns of a Householder reflection that maps a coordinate vector to $\mathbf n$.

Since the constraint data of $P$ are known only as intervals, its vertices and faces cannot be computed exactly.
Let $\Lambda>0$ and $Q_\Lambda=[-\Lambda,\Lambda]^3$.
We enclose $P\cap Q_\Lambda$ between two polytopes with rational data and bound the integrals over the rest of $P$.

\begin{lemma}[Enclosure between rational polytopes]\label{lem:squeeze}
Let $\mathbf a'_l\in\mathbb Q^3$, $b'_l\in\mathbb Q$ and $\eta_l\ge|b_l-b'_l|+\Lambda\sum_{j=1}^3|a_{lj}-a'_{lj}|$ for every $l\ne i,k$, and let
\[
P^\pm=\{\mathbf z\in Q_\Lambda:\ \langle\mathbf a'_l,\mathbf z\rangle\le b'_l\pm\eta_l\ \ (l\ne i,k)\}.
\]
Then $P^-\subseteq P\cap Q_\Lambda\subseteq P^+$.
Let $g(\mathbf z)$ be $1$, a coordinate $z_j$ or a product $z_jz_m$.
Then
\[
\Big|\int_Pg\,e^{-\|\mathbf z\|^2/2}d\mathbf z-\int_{P^-}g\,e^{-\|\mathbf z\|^2/2}d\mathbf z\Big|
\le\int_{P^+\setminus P^-}(1+\|\mathbf z\|^2)e^{-\|\mathbf z\|^2/2}d\mathbf z+4\pi\Big(\Lambda^3+4\Lambda+\frac4\Lambda\Big)e^{-\Lambda^2/2}.
\]
\end{lemma}
\begin{proof}
For $\mathbf z\in Q_\Lambda$, $|\langle\mathbf a_l-\mathbf a'_l,\mathbf z\rangle|\le\Lambda\sum_j|a_{lj}-a'_{lj}|$.
So $\langle\mathbf a'_l,\mathbf z\rangle\le b'_l-\eta_l$ implies $\langle\mathbf a_l,\mathbf z\rangle\le b_l$, and $\langle\mathbf a_l,\mathbf z\rangle\le b_l$ implies $\langle\mathbf a'_l,\mathbf z\rangle\le b'_l+\eta_l$.
This gives the inclusions.
Next, $|g|\le1+\|\mathbf z\|^2$, because $|z_j|\le\frac12(1+z_j^2)$ and $|z_jz_m|\le\frac12(z_j^2+z_m^2)$.
The difference of the integrals over $P\cap Q_\Lambda$ and over $P^-$ is an integral over a subset of $P^+\setminus P^-$, so it is at most the first term of the bound in absolute value.
The integral over $P\setminus Q_\Lambda$ is at most $\int_{\|\mathbf z\|\ge\Lambda}(1+\|\mathbf z\|^2)e^{-\|\mathbf z\|^2/2}d\mathbf z=4\pi\int_\Lambda^\infty(r^2+r^4)e^{-r^2/2}dr$ in absolute value.
Two integrations by parts and $\int_\Lambda^\infty e^{-r^2/2}dr\le e^{-\Lambda^2/2}/\Lambda$ give $\int_\Lambda^\infty r^2e^{-r^2/2}dr\le(\Lambda+1/\Lambda)e^{-\Lambda^2/2}$ and $\int_\Lambda^\infty r^4e^{-r^2/2}dr\le(\Lambda^3+3\Lambda+3/\Lambda)e^{-\Lambda^2/2}$.
\end{proof}

The first term of the bound is the value of $\mu_0+\operatorname{tr}\mu_2$ for $P^+$ minus that for $P^-$.
So it is computed from the moments of $P^+$ and $P^-$.
The program takes $\mathbf a'_l$ and $b'_l$ as the midpoints of the balls, rounded to doubles, and $\Lambda=\FourHessCube$.
If $P^+$ has empty interior, then $P\cap Q_\Lambda$ is a null set, and the three moments of $P$ are at most the last term of the lemma in absolute value.
If $P^+$ has nonempty interior and $P^-$ has not, then $P^-$ is a null set, its moments are zero, and the lemma applies as it stands.
Which case holds is decided exactly, as follows.

\emph{Vertices and faces.} For a polytope $P'=\{\langle\boldsymbol\alpha_m,\mathbf z\rangle\le\beta_m\}$ with rational data, the program finds the vertices, decides whether the interior is empty and orders the vertices of each face, all in exact rational arithmetic.
It checks that every $\boldsymbol\alpha_m$ is nonzero.
A point is a vertex exactly when it lies in $P'$ and the normals of the constraints that hold with equality at it span $\R^3$.
So solving every triple of equations with independent normals and keeping the solutions that satisfy all constraints lists the vertices.
Each point is kept once.
The polytope has nonempty interior exactly when four of its vertices are affinely independent.
A polytope with empty interior is a null set: its three moments are zero, and nothing below is applied to it.
From here on $P'$ has nonempty interior.
For a constraint $m$, the face $\Gamma_m=P'\cap\{\langle\boldsymbol\alpha_m,\mathbf z\rangle=\beta_m\}$ is the convex hull of the vertices of $P'$ that lie on it.
If these are not collinear, $\Gamma_m$ is a polygon.
Their order by angle around their mean is the order along its boundary, which we orient counter-clockwise as seen from outside.
The boundary of $P'$ is the union of its polygons.
The program checks that no two constraints with a polygon define the same plane, so each polygon is counted once.

\emph{Moments of a polytope.} Let $P'\subset\R^3$ be a polytope with nonempty interior, with polygons $\Gamma_m$ in the planes $\{\langle\boldsymbol\nu_m,\mathbf z\rangle=d_m\}$, where $\boldsymbol\nu_m$ is the outer unit normal.
Let
\[
\vartheta(r)=r^{-3}\int_0^rs^2e^{-s^2/2}ds\quad(r>0),\qquad\vartheta(0)=\tfrac13 .
\]
It is chosen so that the field $\mathbf z\,\vartheta(\|\mathbf z\|)$ has divergence $e^{-\|\mathbf z\|^2/2}$.
\begin{lemma}[Moments of a polytope]\label{lem:poly-moments}
The moments $\mu_0$, $\boldsymbol\mu_1$, $\mu_2$ of $P'$ satisfy
\begin{gather*}
\mu_0=\sum_md_m\int_{\Gamma_m}\vartheta(\|\mathbf z\|)\,dA,\qquad
\boldsymbol\mu_1=-\sum_m\boldsymbol\nu_m\int_{\Gamma_m}e^{-\|\mathbf z\|^2/2}\,dA,\\
\mu_2=\mu_0I-\sum_m\Big(\int_{\Gamma_m}\mathbf z\,e^{-\|\mathbf z\|^2/2}\,dA\Big)\boldsymbol\nu_m^\top .
\end{gather*}
\end{lemma}
\begin{proof}
All three are the divergence theorem on $P'$.
The field $\mathbf z\,\vartheta(\|\mathbf z\|)$ is continuously differentiable on $\R^3$, since $\vartheta$ is a power series in $r^2$.
Since $(r^3\vartheta)'=r^2e^{-r^2/2}$, its divergence at $r=\|\mathbf z\|$ is $3\vartheta+r\vartheta'=e^{-r^2/2}$.
On $\Gamma_m$, $\langle\mathbf z,\boldsymbol\nu_m\rangle=d_m$.
This gives $\mu_0$.
Next, $\nabla e^{-\|\mathbf z\|^2/2}=-\mathbf z\,e^{-\|\mathbf z\|^2/2}$ gives $\boldsymbol\mu_1$.
Last, $\partial_j(z_ie^{-\|\mathbf z\|^2/2})=(\delta_{ij}-z_iz_j)e^{-\|\mathbf z\|^2/2}$, so $\int_{P'}z_iz_je^{-\|\mathbf z\|^2/2}d\mathbf z=\delta_{ij}\mu_0-\sum_m\nu_{m,j}\int_{\Gamma_m}z_ie^{-\|\mathbf z\|^2/2}\,dA$.
\end{proof}

\emph{From a polygon to its edges.} Fix a polygon $\Gamma=\Gamma_m$, with $\boldsymbol\nu=\boldsymbol\nu_m$ and $d=d_m$.
Let $B$ be a $3\times2$ matrix with orthonormal columns $B_1,B_2$ orthogonal to $\boldsymbol\nu$ such that $(B_1,B_2,\boldsymbol\nu)$ is positively oriented, and write the points of the plane as $\mathbf z=d\boldsymbol\nu+B\mathbf y$, $\mathbf y\in\R^2$.
Then $\|\mathbf z\|^2=d^2+\|\mathbf y\|^2$.
With
\begin{gather*}
J_0=\int_\Gamma e^{-\|\mathbf y\|^2/2}d\mathbf y,\qquad\mathbf J_1=\int_\Gamma\mathbf y\,e^{-\|\mathbf y\|^2/2}d\mathbf y,\\
J_\vartheta=\int_\Gamma\vartheta\big(\sqrt{d^2+\|\mathbf y\|^2}\big)d\mathbf y,
\end{gather*}
the integrals of Lemma~\ref{lem:poly-moments} are
\begin{gather*}
\int_\Gamma e^{-\|\mathbf z\|^2/2}dA=e^{-d^2/2}J_0,\qquad\int_\Gamma\vartheta(\|\mathbf z\|)\,dA=J_\vartheta,\\
\int_\Gamma\mathbf z\,e^{-\|\mathbf z\|^2/2}dA=e^{-d^2/2}(dJ_0\boldsymbol\nu+B\mathbf J_1).
\end{gather*}
Let the vertices of $\Gamma$ in the coordinates $\mathbf y$ be $\mathbf y_1,\dots,\mathbf y_n$, counter-clockwise.
For the edge $e$ from $\mathbf y_v$ to $\mathbf y_{v'}$ let $\mathbf t$ be its unit direction, $\mathbf n_e=(t_2,-t_1)$ its outer normal, $s_v=\langle\mathbf y_v,\mathbf t\rangle$, $s_{v'}=\langle\mathbf y_{v'},\mathbf t\rangle$ and $k_e=\langle\mathbf y_v,\mathbf n_e\rangle$.
The edge is $\{k_e\mathbf n_e+s\mathbf t:\ s_v\le s\le s_{v'}\}$, and $\|\mathbf y\|^2=k_e^2+s^2$ on it.

\begin{lemma}[Radial functions over a polygon]\label{lem:radial}
Let $f$ be continuous on $[0,\infty)$ and $F(r)=\int_0^rf(s)s\,ds$.
Then
\[
\int_\Gamma f(\|\mathbf y\|)\,d\mathbf y=\sum_ek_e\int_{s_v}^{s_{v'}}\frac{F\big(\sqrt{k_e^2+s^2}\big)}{k_e^2+s^2}\,ds .
\]
\end{lemma}
\begin{proof}
The field $\mathbf G(\mathbf y)=\mathbf y\,F(\|\mathbf y\|)/\|\mathbf y\|^2$ is continuously differentiable off the origin, with divergence $2F/r^2+r\,(F/r^2)'=F'/r=f$ at $r=\|\mathbf y\|$, and $\|\mathbf G(\mathbf y)\|\le\frac12\|\mathbf y\|\max_{[0,\|\mathbf y\|]}|f|$.
Apply the divergence theorem to $\Gamma$ minus a disc of radius $\varepsilon$ around the origin and let $\varepsilon\to0$; the flux through the circle tends to $0$.
On an edge, $\langle\mathbf G,\mathbf n_e\rangle=k_eF(\|\mathbf y\|)/\|\mathbf y\|^2$.
An edge whose line passes through the origin has $k_e=0$ and contributes nothing; the integrand of every other edge is continuous.
\end{proof}

We use the lemma twice.
With $f(r)=e^{-r^2/2}$ and $F(r)=1-e^{-r^2/2}$, it gives $J_0$.
With $f(r)=\vartheta(\sqrt{d^2+r^2})$ it gives $J_\vartheta$, where
\[
F(r)=\int_{|d|}^{\sqrt{d^2+r^2}}\vartheta(u)\,u\,du=\varsigma(|d|)-\varsigma\big(\sqrt{d^2+r^2}\big),\qquad
\varsigma(u)=\sqrt{\frac\pi2}\,\frac{\mathrm{erf}(u/\sqrt2)}{u},
\]
because $-\varsigma'(u)=u^{-2}\big(\sqrt{\pi/2}\,\mathrm{erf}(u/\sqrt2)-ue^{-u^2/2}\big)=u\vartheta(u)$.
A polygon with $d=0$ does not enter $\mu_0$.
The first moment is in closed form: by the divergence theorem with $\nabla e^{-\|\mathbf y\|^2/2}=-\mathbf y\,e^{-\|\mathbf y\|^2/2}$,
\[
\mathbf J_1=-\sum_e\mathbf n_e\,e^{-k_e^2/2}\int_{s_v}^{s_{v'}}e^{-s^2/2}ds
=-\sqrt{\frac\pi2}\sum_e\mathbf n_e\,e^{-k_e^2/2}\Big(\mathrm{erf}\frac{s_{v'}}{\sqrt2}-\mathrm{erf}\frac{s_v}{\sqrt2}\Big).
\]
The two integrands in $s$ that remain are $k_e(1-e^{-(k_e^2+s^2)/2})/(k_e^2+s^2)$ and $k_e\big(\varsigma(|d|)-\varsigma(\sqrt{d^2+k_e^2+s^2})\big)/(k_e^2+s^2)$.
Both are analytic in $s$ wherever $\operatorname{Re}(k_e^2+s^2)>0$ and $\operatorname{Re}(d^2+k_e^2+s^2)>0$, with the principal square root.
We enclose the integrals with the rigorous integrator of Arb~\cite{johansson2018integration} (Appendix~\ref{sec:arithmetic}).
On a complex ball where one of these two conditions is not certain, the program reports the integrand as not analytic.
Every integral converged to a finite enclosure.

\emph{The computation.} The input is the enclosure of $(a^\ast,\gamma^\ast)$ of Theorem~\ref{thm:cert-local}, read from the stored output of its certificate.
So every quantity that depends on the parameters is a ball that contains its value at $(a^\ast,b^\ast)$.
\begin{enumerate}
\item The program lists the $72$ elements of the symmetry group $G$ of Theorem~\ref{thm:sym} as matrices and as permutations of the codewords.
  The image of a codeword is a codeword; the program identifies it by checking that the squared distances to the other fifteen are positive.
\item The $120$ pairs of codewords form \FourHessOrbits{} orbits.
For one pair of each orbit, the program forms the rational data and $\eta_l$ of Lemma~\ref{lem:squeeze} and the polytopes $P^\pm$, and computes their moments by Lemmas~\ref{lem:poly-moments} and~\ref{lem:radial}.
It then encloses the moments of $P$ by Lemma~\ref{lem:squeeze} and the remarks after it, and lifts them by~\eqref{eq:facet-lift}.
In \FourHessFacetOrbits{} orbits, with \FourHessFacetPairs{} pairs in all, both polytopes have nonempty interior.
In the other orbits $P^+$ has empty interior.
\item The program carries the moments to all pairs by~\eqref{eq:facet-sym} and obtains the masses from Lemma~\ref{lem:facet-mass}.
Lemma~\ref{lem:hessian} with~\eqref{eq:facet-expand} then gives an enclosure of $H$ whose entries have radius at most \FourHessRadius.
\end{enumerate}
The computation uses \FourHessIntegrals{} integrals along edges, at \FourHessPrec{} bits.
It takes less than a second.

For Proposition~\ref{prop:strictmin}, let $A_{qr}=\mathbf e_q\mathbf e_r^\top-\mathbf e_r\mathbf e_q^\top$ for $q<r$.
The columns of $\Xi$ are the six rotation directions $(A_{qr}\mathbf c)_{\mathbf c\in C^\ast}$, enclosed over the parameter intervals, and $Q$ is a $64\times58$ matrix.
The two interval Cholesky factorizations of Appendix~\ref{sec:arithmetic} succeed.
The pivots of the factorization of $Q^\top HQ$ are at least \FourHessPivot.

\begin{proof}[Proof of Theorem~\ref{thm:local} for $p=4$]
By Theorems~\ref{thm:symcrit} and~\ref{thm:cert-local}, the codebook $C^\ast=\Cf(a^\ast,b^\ast)$ has sixteen distinct points, and $\nabla\bar\Delta(C^\ast)=0$.
So Lemma~\ref{lem:facet-mass} applies at $C^\ast$, and the matrix assembled above encloses the Hessian $H$ of $\bar\Delta$ at $C^\ast$: a pair without a facet has zero moments, which its enclosure contains.
The matrices $A_{qr}$ span the skew-symmetric matrices of $\R^4$, so the columns of $\Xi$ span all rotation directions.
By the two factorizations, the square matrix $[Q,\Xi]$ is nonsingular and $Q^\top HQ$ is positive definite.
Proposition~\ref{prop:strictmin} gives the claims for $H$, and $\mathcal H=H/4$.
\end{proof}

As a check, we compute the eigenvalues of the symmetrized midpoint of the enclosure in floating point.
Divided by $4$, the seventh smallest and the largest agree to six decimals with the two ends of the range in Section~\ref{sec:local}, which comes from an independent quadrature.

\subsection{Eight and Sixteen Dimensions}
\label{sec:k16-cert}
We enclose the Hessian of Lemma~\ref{lem:hessian} at $s^\ast$ in the ball arithmetic of Arb, at \KHessPrec{} bits.
All cells have mass $1/16$, and all facets are images of one facet under the symmetry group, so each block is given by the moments of one facet.
The codeword $s\mathbf v_i$ is nearest exactly when $x_i$ is the largest coordinate, and $\pm s\mathbf e_i$ exactly when $\pm x_i$ is the largest absolute value.
On the hyperplane $x_1=x_2=t$, the surface element is $\sqrt2\,dt\,dx_3\cdots dx_p$.
\begin{itemize}
\item \emph{Simplex.} The facet $\{x_1=x_2=t\ge x_k\}$ of $\R^{16}$ has moments that are integrals over $t\in\R$ of $\sqrt2\varphi(t)^2$ times $\Phi^{14}$, $t\Phi^{14}$, $-\varphi\Phi^{13}$, $t^2\Phi^{14}$, $-t\varphi\Phi^{13}$, $(\Phi-t\varphi)\Phi^{13}$ and $\varphi^2\Phi^{12}$: its mass, the two values of its first moment (on the coordinates $1,2$ and on the others) and the four values of its second moment (on the coordinates $1,2$, between them and the others, and on the diagonal and off the diagonal of the others).
\item \emph{Cross-polytope.} The facet $\{x_1=x_2=t\ge|x_k|\}$ of $\R^8$, $t\ge0$, has nonzero moments that are integrals over $t\ge0$ of $\sqrt2\varphi(t)^2$ times $(2\Phi-1)^6$, $t(2\Phi-1)^6$, $t^2(2\Phi-1)^6$ and $(2\Phi-1-2t\varphi)(2\Phi-1)^5$: its mass, its first moment on the coordinates $1,2$, and its second moment on the coordinates $1,2$ and on the diagonal of the others.
  The other moments vanish by symmetry.
\end{itemize}
We enclose these integrals on $[-10,10]$ or $[0,10]$.
Every integrand is at most $\sqrt2\varphi(t)^2(1+t^2)$ in absolute value for $|t|\ge2$, which bounds each tail by $10^{-43}$.
The radius $s^\ast$ is enclosed in the same way, on $[-14,14]$ and $[0,14]$ with explicit tail bounds.
The enclosure uses $\E\max_i\langle \mathbf X,\mathbf v_i\rangle=\sqrt{16/15}\,\E\max_iX_i$ with $\E\max_iX_i=\int16t\varphi\Phi^{15}\,dt$, and $\E\max_i|X_i|=\int_0^\infty(1-(2\Phi-1)^8)\,dt$.
The entries of the resulting Hessian enclosures have radius below $10^{-31}$.

The rotation directions $\Xi$ are exact: we form them with the integer vectors $16\mathbf e_i-\mathbf 1$ and $\pm \mathbf e_i$, which are the codewords divided by one positive factor per code.
The two interval Cholesky factorizations of Appendix~\ref{sec:arithmetic} succeed.
The least pivots of the factorization of $Q^\top HQ$ are above \KHessPivotSimplex{} (simplex, a complement of dimension $136$) and \KHessPivotCross{} (cross-polytope, dimension $100$).

\begin{proof}[Proof of Theorem~\ref{thm:local} for $p=8$ and $p=16$]
At $s=s^\ast$ both codes are Lloyd fixed points (Theorems~\ref{thm:symcrit} and~\ref{thm:k16-sym} and Proposition~\ref{prop:radius}), so $\nabla\bar\Delta=0$.
For C16\nobreakdash-8D in $\R^8$ and C16\nobreakdash-16D in $\R^{16}$, the computation above encloses the Hessian of Lemma~\ref{lem:hessian} and verifies the hypotheses of Proposition~\ref{prop:strictmin}.
The statement on $H_0$ follows from the Hessian in $\R^{16}$.
For codebooks in $H_0$, the squared error in $\R^{16}$ is the one in $H_0$ plus $1$.
So the Hessian in $H_0$ is the restriction of the Hessian in $\R^{16}$ to the perturbations $P$ that keep every codeword in $H_0$.
On $P$ it is positive semidefinite with kernel $\mathrm{span}(\Xi)\cap P$, because the Hessian in $\R^{16}$ is positive semidefinite with kernel $\mathrm{span}(\Xi)$.
A rotation direction $(A\mathbf c_i)_i$ lies in $P$ exactly when $AH_0\subset H_0$, because the codewords span $H_0$.
Since $A$ is skew, it then also preserves $H_0^\perp=\R\mathbf 1$ and vanishes there, so its restriction to $H_0$ is skew.
Conversely, every skew map of $H_0$ extends by zero on $\R\mathbf 1$ to a skew map of $\R^{16}$.
So $\mathrm{span}(\Xi)\cap P$ consists of the rotation directions of $H_0$.
Proposition~\ref{prop:strictmin} in $H_0$ concludes, with the columns of $Q$ a basis of a complement of these rotation directions in $P$.
\end{proof}

The least eigenvalues on the complement agree with an independent floating-point implementation of Lemma~\ref{lem:hessian}.
The computation takes seconds.

\section{Evaluation of the Distortion of the Four-Dimensional Family}
\label{app:family}

This appendix describes the floating-point quadrature that evaluates the distortion of the family $\Cf$ and its gradient in the numerical parts of the paper.
It carries no guarantee.
The quadrature starts from the formula for $\delta(a,b)$ of Appendix~\ref{sec:reduction}, with the folded angles $(\psi,\theta_1,\theta_2)$ and the functions $h_A$ and $h_P$.
The validated computations of Appendix~\ref{app:certified} start from the same formula, but they use their own cubature.
Appendix~\ref{sec:finite-d} compares the quadrature with a quasi-Monte Carlo estimate.

For fixed angles, the expectation over $R\sim\chi_4$ has a closed form.
On each radial interval on which one term attains the maximum, it is a combination of the two tail functionals $\Pr(R\ge t)=e^{-t^2/2}(1+t^2/2)$ and $\E[R\,\mathbf 1\{R\ge t\}]=\sqrt2\,\Gamma(5/2,t^2/2)$, where $\Gamma(\cdot,\cdot)$ is the upper incomplete gamma function.
The three angular integrals use Gauss--Legendre rules.
The $\psi$ integral is split where the best axis point changes plane, at $\tan\psi=\cos(\tfrac\pi3-\theta_1)/\cos(\tfrac\pi3-\theta_2)$.
It is also split where $h_P/h_A$ equals $a/b$ or $b/a$, which are the boundaries between the radial regimes of Appendix~\ref{sec:reduction}.
Between these angles, the sequence of orbits that attain the maximum as $R$ grows is fixed.
The partial derivatives $\partial_a\delta$ and $\partial_b\delta$ are integrals of the same kind.

The rule of Table~\ref{tab:radii} uses one panel of 256 nodes for each of $\theta_1$ and $\theta_2$ and 256 nodes on each piece of the $\psi$ split.
A second rule uses two panels of 128 nodes for each $\theta_i$ and 128 nodes on each $\psi$ piece.
It agrees with the first to \RadiiRuleDiff{} in the distortion and to \RadiiRuleDiffExcess{} in the excess column of the table.
For the Gaussian source, the quadrature with the rule of Table~\ref{tab:radii} finds a critical point of $\delta$ that rounds to the six-decimal parameters of C16\nobreakdash-4D.
Section~\ref{sec:lower} evaluates the shell-wise relaxation at this point.

\section{Floating-Point Computations and Cross-Checks}
\label{app:computation}
This appendix compares the enclosures of Appendix~\ref{app:certified} with independent floating-point computations and describes those behind Observations~\ref{obs:planar}--\ref{obs:search8}.

\subsection{Cross-Checks}
\label{sec:crosschecks}
This subsection checks the enclosures for the two four-dimensional families.
Appendixes~\ref{sec:planar-cert}, \ref{sec:full4-cert} and~\ref{sec:k16-cert} state the cross-checks of Theorems~\ref{thm:cert-planar} and~\ref{thm:local}, and Appendix~\ref{sec:hessquad} adds a check of Theorem~\ref{thm:cert-local} at the optimum.
For $\Cf$, the reference is the angular quadrature of Appendix~\ref{app:family}, with one panel of 256 nodes for each $\theta_i$, at \CrossPairsFam{} pairs of radii.
For the aligned family, it is an angular quadrature of the same kind, with closed-form derivatives, at \CrossPairsAl{} pairs.
It uses 80 nodes for each $\theta_i$ and on each $\psi$ piece.
Its $\psi$ integral is split where the best axis point changes plane and where the radial regime changes.
At each pair we compare the distortion and its two partial derivatives in $(a,b)$.

The enclosures of the distortion contain all reference values.
The enclosures of the derivatives contain the reference values except at \CrossGradMiss{} pairs of $\Cf$, the six-decimal parameters of C16\nobreakdash-4D and a pair with coincident shells.
At the six-decimal parameters ($a=1.697850$, $\gamma=1.208010$), where the derivatives nearly vanish, the reference values differ from the enclosures by at most \CrossGradGapOpt{}.
At coincident shells ($a=b=1.7$), where the integrand is least smooth, they differ by at most \CrossGradGapCoin{}.
We attribute both differences to the quadrature error of the reference derivatives.
With two panels of 256 nodes for each $\theta_i$ instead of one, these derivatives change by at least \RefRuleChangeOpt{} at the six-decimal parameters and by at least \RefRuleChangeCoin{} at coincident shells.
At both pairs, these changes exceed the distances to the enclosures.
With eight panels of 512 nodes for each $\theta_i$, the reference values of the distortion and of both derivatives lie inside the enclosures at both pairs.
This supports the attribution.

The argument of Appendix~\ref{sec:regularity} for the first derivatives assumes $a\ne b$, but the pair with coincident shells lies at $\omega=1$, where the piece structure changes and the band is empty (Appendixes~\ref{sec:reduction} and~\ref{sec:regularity}).
At $a=b$, the argument still applies to all angles with $h_A\ne h_P$.
For these angles, the axis term and the product term of the maximum agree only at $R=0$, and each of them is zero at one value of $R$.
Hence any two of the three terms agree for at most one $R$, as for $a\ne b$.
The angles with $h_A=h_P$ form a null set, because on the half domain they form the plane $\kappa=1$.
So the first derivatives of $\delta$ exist at $a=b$ and are given by the same formulas.
At this pair, the enclosures use the pieces of the case $a<b$, taken at $\omega=1$, where the band pieces have zero width.

At \CrossPairsMc{} of the pairs, we also estimated the distortion by Monte Carlo, with a nearest-codeword search over all sixteen codewords and without the reduction of Appendix~\ref{sec:reduction}.
Each estimate is the mean of 16 replicates of $2^{22}$ Gaussian points, with its standard error taken over the replicates.
These estimates lie between \CrossZLo{} and \CrossZHi{} standard errors from the enclosures.
All of them use the same Gaussian sample, so they are not independent of each other.

\subsection{Planar Quadrature and Search}
\label{sec:planarquad}
This subsection describes the floating-point computations behind Observation~\ref{obs:planar}, the values for the families T1S2 and T5 in Section~\ref{sec:symclass} and the Hessians at C16\nobreakdash-2D in Section~\ref{sec:local}.
They carry no guarantee and come from a separate program with its own quadrature.

The quadrature computes the distortion and its gradient for sixteen-point codebooks in the plane with distinct codewords.
Each Voronoi cell is clipped to the square $[-14,14]^2$, outside which the Gaussian mass is below $10^{-40}$.
The cell is written as a signed sum of triangles with apex at the origin over its edges.
Along an edge, the radial integrals have a closed form in the distance from the origin to the edge line, and the angular integral uses a Gauss--Legendre rule with 48 nodes.
The gradient follows from the cell masses and first moments by Lemma~\ref{lem:standard}(iii).
The $32\times32$ Hessian is computed by central differences, with step $10^{-6}$, of this gradient.

The search of Observation~\ref{obs:planar} minimizes the distortion in all 32 coordinates by L-BFGS from \PlanarSearchRuns{} starts: 1000 codebooks of independent points of $N(0,1.44\,I_2)$, 1000 $k$-means++ seeds drawn from a Gaussian sample of \num{20000} points, and 1400 perturbed ring structures, 100 for each of fourteen ways to distribute the sixteen points over concentric rings.
All runs ended with gradient entries below $10^{-7}$.
We identify two end points when their distortions agree to $10^{-10}$.

The best members of the families T1S2 and T5 that Section~\ref{sec:symclass} quotes come from \PlanarFamStarts{} local optimizations in each family.
They start from random parameters, run the Nelder--Mead method on the family distortion and finish with Newton's method on the family gradient.
As critical points of their families, both points are stationary in all 32 coordinates (Theorem~\ref{thm:symcrit}).
There the floating-point Hessian of the distortion has negative eigenvalues, so they are saddle points of the unrestricted problem.
In the family T3S1, the same procedure finds the critical point of $\delta_2$ that Appendix~\ref{sec:planar-cert} compares with the enclosures.
The floating-point Hessians of Section~\ref{sec:local} are computed at this point.

\subsection{Hessian Quadrature in Four Dimensions}
\label{sec:hessquad}
This subsection describes the floating-point quadrature of Section~\ref{sec:local}.
It computes the population distortion $\Delta$, its gradient and its full $64\times64$ Hessian for sixteen-point codebooks with distinct codewords.
The Voronoi cells are clipped to the box $\max_l|x_l|\le9$, outside of which the Gaussian mass is below $10^{-17}$.
Each clipped cell is written as a signed sum of cones with apex at the origin over its facets, and the radial integrals are evaluated in closed form.
Each facet of a clipped cell, which may lie on a face of the box, is a bounded three-dimensional polytope whose boundary is split into triangles.
The facet is written in turn as a signed sum of cones over these triangles, with apex at the point of its hyperplane nearest to the origin.

We use two facet quadrature rules of different order.
The coarser rule subdivides the triangles until the diameter of each is at most $0.7$ times the larger of 1 and a lower bound on its distance from the origin.
It integrates over each triangle with a collapsed Gauss--Legendre rule of $8\times8$ nodes, and it uses 20 Gauss--Legendre nodes on each panel of the integrals along the cones that are not evaluated in closed form.
The finer rule uses the factor $0.5$, $10\times10$ nodes and 24 nodes, and Section~\ref{sec:local} reports its values.

At C16\nobreakdash-4D, the two rules agree to \HessRuleDiff{} in the distortion and in the Hessian eigenvalues.
Translating, scaling and rotating the whole codebook give exact identities that relate the Hessian to cell moments, and the computed Hessian satisfies them to about $\HessIdentities$.
The critical point of $\delta$ computed with this quadrature ($a=\HessRho$, $\gamma=\HessGamma$) and its distortion ($\HessD$) lie inside the certified enclosures.

\subsection{Multistart Search in Four Dimensions}
\label{app:search}
The search of Observation~\ref{obs:search} uses the host and the implementation of Appendix~\ref{sec:setup}.
Each run is an over-relaxed Lloyd iteration on one of two fixed training samples of $2^{21}$ Gaussian points.
The relaxation factor starts at 1.
After each step it grows by 0.1, up to $1.8$, except when an over-relaxed step would raise the distortion on the training sample or empty a cell.
In that case, the run takes the step with factor 1 instead, and the factor returns to 1.
Empty cells are reseeded at random training points, which also returns the factor to 1.
On a finite sample, Lloyd iteration drifts along rotations, which leave the population distortion unchanged.
We therefore remove the rotational component of each step.
A run stops when the largest step falls below $10^{-8}$, or after $3000$ passes.
The sample distortion of an end point is its distortion on a third sample of $2^{22}$ points, common to all runs.

The search has two phases.
In the first phase, \SearchRestart{} runs started from \SearchFamilies{} families of starting points.
Of these, \SearchRandomFamilies{} families, with \SearchRandomPerFamily{} runs each, are random: codebooks drawn by Forgy and by $k$-means++ seeding from a separate sample of $2^{15}$ Gaussian points, Gaussian points at three scales, uniform points in balls of two radii, and one family of points on one to three random spheres.
The other families are structured: perturbations of C16\nobreakdash-4D, lattice and product codebooks, points on concentric spheres, and perturbed copies of the RSLM1 table and of a four-dimensional Lloyd codebook.
The second phase has \SearchHop{} runs.
Each began at one of twelve end points of the first phase with low sample distortion, with independent Gaussian noise added to every coordinate.
The noise has standard deviation $0.1$, $0.2$, $0.35$ or $0.5$, each for a quarter of these runs.
All twelve end points are copies of C16\nobreakdash-4D, up to orthogonal transformations and sampling error.
The second phase therefore probes only the neighborhood of C16\nobreakdash-4D.

We grouped the end points into \SearchClusters{} clusters, by their sample distortion and by their norms and pairwise distances.
We take the end points in order of increasing sample distortion.
Each joins the first cluster whose first member differs from it by less than $2\times10^{-5}$ in sample distortion and by less than $0.06$ in each sorted norm and each sorted pairwise distance.
Otherwise it starts a new cluster.
From each of the \SearchPolished{} clusters with the lowest sample distortion, we polished the best end point for each training sample present in the cluster by Newton's method on the population distortion, computed with the quadrature of Appendix~\ref{sec:hessquad}.
The minima of Table~\ref{tab:minima}, C16\nobreakdash-4D included, are polished points.
We attribute each run in these clusters to the polished point of its cluster and training sample.
The remaining \SearchUnpolRuns{} runs of Observation~\ref{obs:search} ended in the \SearchUnpolClusters{} clusters that were not polished.

At \SearchOtherPoints{} of the polished points, the Newton iteration had not converged.
For these points, we restarted the Lloyd iteration on fresh samples of $2^{22}$ points.
The restarts began at the polished point and at two copies displaced by $\pm0.05$ along the unit eigenvector of the smallest Hessian eigenvalue off the rotation directions.
We then polished the end points again.
Of the \SearchFollowRuns{} restarts, \SearchFollowFail{} did not pass the checks of Observation~\ref{obs:search} (gradient and Hessian), and each of the \SearchOtherPoints{} points has at least one restart that passed.
After the restarts, \SearchFollowC{} of the \SearchOtherPoints{} points leads to C16\nobreakdash-4D, and the other \SearchFollowM{} lead to the minimum M3 of Table~\ref{tab:minima}.

\subsection{Search in Eight Dimensions}
\label{app:search8}
The search of Observation~\ref{obs:search8} runs batched Lloyd passes in PyTorch~2.14 on a GPU (NVIDIA RTX A5000) of the host of Appendix~\ref{sec:setup}.
It keeps the codebooks in single precision, with sums in double precision.

Each of the \LloydEightRuns{} runs is a Lloyd iteration on one fixed training sample of $2^{\LloydEightTrainExp}$ float32 points of $N(0,I_8)$.
The program regenerates this sample from a fixed seed in every pass instead of storing it.
The runs start from $k$-means++ seedings of sixteen points, drawn from a separate sample of $2^{16}$ points of $N(0,I_8)$.
The runs go in batches of 32, which share each pass over the training sample.
From the seventh pass on, a batch stops when, for every codebook in it, the distortion on the training sample decreases in one pass by at most $10^{-7}$ times its value.
Otherwise it stops after 1000 passes.
In our search, every batch ran the full 1000 passes.

The \LloydEightKept{} end points with the lowest training distortion in the last pass, computed before its centroid update, are evaluated on a fresh sample of $2^{\LloydEightTestExp}$ points, common to all of them.
The standard error of each of these distortions is that of the mean over the points of this sample.
An end point counts as a cross-polytope up to rotation and sampling error if it passes three tests.
The norms of its codewords are within $1\%$ of the radius $s^\ast$ of C16\nobreakdash-8D.
Every codeword makes an angle of cosine below $-0.99$ with exactly one other codeword.
For every other pair of codewords, the cosine of the angle has absolute value below $0.02$.
All \LloydEightKept{} end points pass these tests, and their distortions on the fresh sample lie within two standard errors of \KCrossD.

\section{Correspondence With the Configuration of Ballinger et al.}
\label{app:ballinger}
This appendix shows that the fifteen nonzero codewords of C16\nobreakdash-4D have the directions of a fifteen-point configuration of Ballinger et al.~\cite{ballinger2009energy}, the set $\mathcal U_{15}$ below.
Ballinger, Blekherman, Cohn, Giansiracusa, Kelly and Sch\"urmann~\cite[Section~3.1]{ballinger2009energy} analyze a two-parameter family of sixteen-point configurations in $S^4\subset\R^5$ (their Table~6).
One member of the family, with nonzero parameters, arises as a local minimum of the energy for the potential $r\mapsto(4-r)^{12}$, where $r$ is the squared distance between two points.
This member is distinct from the universally optimal five-dimensional hemicube discussed alongside it.
Remove the first point of their Table~6, which is $(1,0_4)$ in the coordinates below, and set both parameters to zero instead.
The remaining fifteen points form a configuration in $S^3$, listed in their Table~3.
In our coordinates its directions are
\[
\mathcal U_{15}=\{(\mathbf u_j,0),(0,\mathbf u_j)\}_{j<3}\cup\{(-\mathbf u_j,-\mathbf u_k)/\sqrt2\}_{j,k<3}.
\]

The product point $(-\mathbf u_j,-\mathbf u_k)/\sqrt2$ has inner product $-1/\sqrt2$ with $(\mathbf u_j,0)$ and $(0,\mathbf u_k)$, and $1/(2\sqrt2)$ with the other four axis points.
Two product points have inner product $1/4$ when exactly one index agrees and $-1/2$ when neither agrees.
These are the entries $d$, $c$, $g$ and $f$ of their Table~6 when both of its parameters vanish.

More directly, with first coordinates $c_A,c_P\in(-1,1)$, the points
\[
(1,0_4),\quad (c_A,\sqrt{1-c_A^2}(\mathbf u_j,0)),\quad (c_A,\sqrt{1-c_A^2}(0,\mathbf u_j)),\quad
(c_P,-\sqrt{(1-c_P^2)/2}\,(\mathbf u_j,\mathbf u_k))
\]
realize the sixteen-point family of their Table~6 in $S^4\subset\R^5$, with $c_A$ and $c_P$ in the role of its two parameters.
Dropping the first coordinate and multiplying by $t>0$ yields $\Cf(a,b)$ with $a=t\sqrt{1-c_A^2}$ and $b=t\sqrt{1-c_P^2}$.
Conversely, any $a,b>0$ arise for $t>\max(a,b)$.
This is an algebraic correspondence.
We do not claim that the resulting first coordinates minimize energy.

\section{Distortion Comparisons}
\label{sec:experiments}

This appendix compares the distortion of C16\nobreakdash-4D and C16\nobreakdash-2D with that of other codebooks, for the Gaussian source and for the exact marginal of a block after a random rotation.
Appendix~\ref{app:experiments} gives the details.

\subsection{Block Quantization After a Random Rotation}
\label{sec:block}
Many vector compression methods rotate a vector at random and quantize the rotated coordinates in blocks (Section~\ref{sec:related-vc}).
For a dimension $D$ divisible by $p$, the rotated vector is split into $D/p$ blocks.
Each block is encoded independently with a sixteen-point codebook, which gives $4D/p$ payload bits.
Norms, scales and any padding are counted separately.
For example, a two-byte scale adds $16/D$ bits per dimension.

After a Haar rotation, every block follows the same known distribution, whatever the vector.
One fixed codebook can therefore serve all vectors.
Let $\mathbf x\in\R^D$ be a fixed unit vector and $\Omega$ a Haar-distributed orthogonal matrix.
If $\mathbf Z$ consists of $p$ coordinates of $\Omega \mathbf x$, then $\mathbf X=\sqrt D\,\mathbf Z$ has unit variance per coordinate.
For $D>p$ it can be sampled exactly as
\[
\mathbf X=R\boldsymbol\Theta,\qquad \boldsymbol\Theta\sim\mathrm{Unif}(S^{p-1}),\qquad \frac{R^2}{D}\sim\mathrm{Beta}\!\left(\frac p2,\frac{D-p}{2}\right),
\]
with $R$ and $\boldsymbol\Theta$ independent.
We call this distribution the \emph{exact marginal} at dimension $D$.
The Gaussian source is its limit as $D\to\infty$.
We quantize $\sqrt D \mathbf Z$ and reconstruct with $Q_C(\sqrt D \mathbf Z)/\sqrt D$.
Summing the block errors shows that the expected squared error of the whole unit vector equals $\Delta_P(C)$, where $P$ is the exact marginal.
This does not require the blocks to be independent.

Structured randomized Hadamard transforms are not Haar rotations.
For a fixed finite codebook, a composition of three such transforms gives the expected squared error of the Gaussian limit up to a term of order $D^{-1/2}$~\cite[Theorem~7]{benbasat2026rht}.
Our statements on the exact marginal assume a Haar rotation.

\subsection{Distortion and Finite Dimensions}
\label{sec:distortion}
Table~\ref{tab:codebooks} compares C16\nobreakdash-4D and C16\nobreakdash-2D with scalar quantizers, with Lloyd codebooks that we trained, and with the RSLM tables~\cite{lenhardt2026rslm,rslmnotebook}.
It reports the distortion per dimension on holdout samples, for the Gaussian source and for the exact marginal at $D=\CbDim$.
The absolute values in the table carry sampling noise.
Sixteen-point codebooks of the same block size quantize the same samples, so the differences between them are paired and more precise than the table entries.

We first consider the Gaussian source.
At one bit per dimension, the three four-dimensional codebooks improve on the scalar quantizer by \GainOverScalar{}, and they are close to each other.
The Lloyd codebook lies \LloydFourExcess{} above C16\nobreakdash-4D (95\% interval $\LloydFourExcessCi$), and the RSLM1 table lies \RslmExcessCb{} above it ($\RslmExcessCbCi$).
So both reach the population distortion of C16\nobreakdash-4D to within \WithinFour{} (\WithinFourPct).
Here \WithinFour{} is the larger of the two upper ends of these intervals, rounded up.
The percentage is \WithinFour{} divided by the distortion of C16\nobreakdash-4D, again rounded up.
At two bits per dimension, C16\nobreakdash-2D is \GainTwoScalar{} below the four-level scalar quantizer.
Our two-dimensional Lloyd codebook lies \LloydTwoExcessCb{} above C16\nobreakdash-2D ($\LloydTwoExcessCbCi$), and the RSLM2 table lies \RslmTwoExcessCb{} above it ($\RslmTwoExcessCbCi$).

\begin{table}[t]
\centering
\caption{Distortion per Dimension on Holdout Samples}
\label{tab:codebooks}
\small
\setlength{\tabcolsep}{4pt}
\begin{threeparttable}
\begin{tabular}{lcllllc}
\toprule
& & \multicolumn{2}{c}{Gaussian} & \multicolumn{2}{c}{Exact marginal, $D=\CbDim$} & \\
\cmidrule(lr){3-4}\cmidrule(lr){5-6}
Codebook & $p$ & Distortion & 95\% interval & Distortion & 95\% interval & Published \\
\midrule
\multicolumn{7}{l}{\emph{1 bit per dimension}} \\
Scalar, $K=2$ & 1 & 0.363414 & [0.363323, 0.363505] & 0.361761 & [0.361686, 0.361836] & --- \\
Lloyd, $K=4$ & 2 & 0.363363 & [0.363317, 0.363409] & 0.361832 & [0.361772, 0.361891] & 0.363380 \\
Lloyd, $K=16$ & 4 & 0.341586 & [0.341549, 0.341623] & 0.340186 & [0.340144, 0.340228] & --- \\
RSLM1 table & 4 & 0.341595 & [0.341558, 0.341632] & 0.340196 & [0.340153, 0.340238] & --- \\
C16-4D & 4 & 0.341582 & [0.341544, 0.341619] & 0.340181 & [0.340139, 0.340223] & --- \\
C16-4D, parameters for $D$ & 4 & --- & & 0.340181 & [0.340139, 0.340223] & --- \\
\multicolumn{7}{l}{\emph{2 bits per dimension}} \\
Scalar, $K=4$ & 1 & 0.117494 & [0.117459, 0.117529] & 0.116538 & [0.116506, 0.116569] & --- \\
Lloyd, $K=16$ & 2 & 0.107605 & [0.107590, 0.107620] & 0.106742 & [0.106728, 0.106757] & 0.107485$^\dagger$ \\
RSLM2 table & 2 & 0.108027 & [0.108012, 0.108042] & 0.107167 & [0.107152, 0.107182] & --- \\
C16-2D & 2 & 0.107605 & [0.107590, 0.107620] & 0.106745 & [0.106731, 0.106760] & --- \\
C16-2D, parameters for $D$ & 2 & --- & & 0.106741 & [0.106727, 0.106755] & --- \\
 
\bottomrule
\end{tabular}
\tablenote{Distortion per dimension over $\CbHoldReps$ holdout replicates of $\CbHoldN$ blocks, with the codewords themselves as reconstructions (no rescaling); 95\% intervals over the replicates.
$K$: number of codewords; $p$: block size.
Scalar, $K=2$: the one-bit quantizer of TurboQuant, EDEN and RaBitQ, which differ only in the reconstruction scale.
Lloyd: codebooks that we trained, those with $p=2$ as in BlockQuant.
Parameters for $D$: the best family parameters found for that $D$.
In the exact-marginal columns, the scalar and Lloyd codebooks are fitted to the exact marginal, and the C16 codes and the RSLM tables keep their Gaussian parameters except in the rows ``parameters for $D$''.
Published: Gaussian-limit values of BlockQuant~\cite[Appendix~H.1]{ann2026blocksphere}; $\dagger$: we could not reproduce this value (Section~\ref{sec:conjecture} and Appendix~\ref{sec:bq-value}).
The certified Gaussian values of C16\nobreakdash-4D and C16\nobreakdash-2D are $\CertDFour$ and $\CertDTwo$ after rounding (Theorems~\ref{thm:cert-local} and~\ref{thm:cert-planar}).}
\end{threeparttable}
\end{table}

At $D=\CbDim$ these comparisons come out the same way, with one exception.
The two-dimensional Lloyd codebook is slightly below C16\nobreakdash-2D there: the paired difference is \FixedTwoLloyd{}.
The reason is that the Lloyd and scalar baselines are fitted to the exact marginal at this $D$, whereas the C16 codes and the RSLM tables keep their Gaussian parameters.
With the best family parameters found for $D=\CbDim$ (rows ``parameters for $D$''), C16\nobreakdash-2D is \DspecTwoLloyd{} below the Lloyd codebook.

\section{Experimental Details}
\label{app:experiments}

\subsection{Experimental Setup}
\label{sec:setup}
Unless stated otherwise, all experiments run on one host (Intel Xeon Gold 6418H, Linux 6.8, GCC 14.3, Python 3.12 with NumPy 2.5) and use the six-decimal parameters of Section~\ref{sec:construction}.
Section~\ref{sec:local}, Table~\ref{tab:planar-params} and Appendixes~\ref{app:family}, \ref{sec:planarquad} and~\ref{app:search} name the computations that use floating-point critical points instead.
The certificates (Appendix~\ref{sec:arithmetic}) are compiled with GCC~16.2.
The distortion comparisons are implemented in NumPy with float64 nearest-codeword search.
The multistart searches in four dimensions run their Lloyd passes in a C++ kernel on stored float32 training samples, with codebooks and sums in double precision.
Appendixes~\ref{sec:planarquad} and~\ref{app:search8} describe the searches in two and eight dimensions.
Intervals are 95\% Student-$t$ intervals over independent replicates.
The code and the result files of all computations, and the run logs of the certificates, are available at the address given in Section~\ref{sec:computer}.

At one bit per dimension we compare C16\nobreakdash-4D with four baselines:
\begin{itemize}
  \item the one-bit scalar quantizer with centroids $\pm\E|X_1|$.
    It encodes the sign of each coordinate, as TurboQuant~\cite{zandieh2025turboquant} at one bit per dimension and the sign quantizers of EDEN~\cite{vargaftik2022eden} and RaBitQ~\cite{gao2024rabitq} do;
  \item a two-dimensional Lloyd codebook with four codewords, as in BlockQuant~\cite{ann2026blocksphere} with $p=2$.
    Our Lloyd codebook is a square up to sampling error, that is, the product of two one-bit scalar quantizers up to a rotation.
    The distortion of a square equals that of the scalar quantizer, and BlockQuant's published value $\BqPubOne$ equals $1-2/\pi$;
  \item an unconstrained four-dimensional Lloyd codebook with sixteen codewords;
  \item the official RSLM1 table~\cite{lenhardt2026rslm,rslmnotebook}.
\end{itemize}
At two bits per dimension we compare C16\nobreakdash-2D with three baselines:
\begin{itemize}
  \item the scalar quantizer with four levels, fitted by Lloyd's algorithm to the training sample (TurboQuant at two bits per dimension uses the optimal one);
  \item an unconstrained two-dimensional Lloyd codebook with sixteen codewords, as in BlockQuant with $p=2$ at two bits per dimension;
  \item the official RSLM2 table.
\end{itemize}
The Lloyd codebooks are our own.
They are trained on one sample of $\CbTrain$ points per source, with \CbStarts{} starts from random training points (Forgy initialization).
A run stops when the relative decrease of the distortion is at most $10^{-10}$, or after \CbMaxIter{} iterations.
We keep the start with the lowest distortion on the training sample.
The selected four-dimensional Gaussian run stopped at the cap of \CbMaxIter{} iterations.

Apart from the scalar quantizers and the four-point Lloyd codebook, each compared codebook has exactly sixteen codewords per block, so each block is stored as a four-bit index.

\subsection{Finite Dimensions}
\label{sec:finite-d}
After a random rotation in dimension $D$, a block of $p$ coordinates follows the exact marginal of Appendix~\ref{sec:block}, not the Gaussian.
The two differ only in the radial law, $R^2/D\sim\mathrm{Beta}(p/2,(D-p)/2)$.
We recompute the family optimum of each code for this law by local optimization.
For C16\nobreakdash-4D we replace the two tail functionals of the quadrature by regularized incomplete beta functions (Appendix~\ref{app:family}).
With this quadrature, nine starts reach the same point under a coarse rule, and finer rules refine it.
For C16\nobreakdash-2D we use the planar quadrature of Appendix~\ref{sec:planarquad}, with the closed-form radial moments of the Beta law in place of those of the Gaussian.
We keep the best of \PlanarFamStarts{} random starts and one start at the Gaussian parameters.
Except for the Gaussian case (Theorems~\ref{thm:global-planar} and~\ref{thm:cert-global}), we did not certify that these parameters minimize the distortion over the whole family.
At finite $D$, ``family optimum'' means the best parameters found.
Tables~\ref{tab:radii} and~\ref{tab:planar-params} report the results.

For C16\nobreakdash-4D the Gaussian parameters are almost as good as the best family parameters found at every tested $D$.
Using them instead of the best parameters found for $D$ costs \RadiiLossSixteen{} per dimension at $D=16$, \RadiiLossOneTwentyEight{} at $D=128$, and \RadiiLossLarge{} at $D=256$, less at the larger tested $D$.
For comparison, consider the one-bit scalar quantizer, whose optimal centroids for the exact marginal are $\pm\E|X_1|$.
Its analogous loss is $(\E|X_1|-\sqrt{2/\pi})^2$, where $\sqrt{2/\pi}$ is the value of $\E|X_1|$ for the Gaussian source.
This loss equals \ScalarLossSixteen{} at $D=16$ and \ScalarLossOneTwentyEight{} at $D=128$.
We therefore use the Gaussian parameters for every $D$.

A computation that does not use the quadrature confirms the loss at $D=16$.
We quantize randomized quasi-Monte Carlo points, namely scrambled Sobol sequences mapped to the exact marginal at $D=16$, by exhaustive nearest-codeword search.
Paired over the same points, the distortion with the Gaussian parameters exceeds the distortion with the best parameters found for $D=16$ by \RqmcDiff{} per dimension.
The 95\% interval over \RqmcScrambles{} scramblings of $\RqmcPoints$ points is $[\RqmcLo,\RqmcHi]\times10^{-8}$, and it contains the quadrature value \RadiiLossSixteen{}.

For C16\nobreakdash-2D the loss is larger, because its best family parameters depend more strongly on $D$.
At $D=16$ the outer radius $s_2$ is visibly smaller than its Gaussian value (Table~\ref{tab:planar-params}).
In contrast, the parameters $a$ and $\gamma$ of C16\nobreakdash-4D stay within \FiniteMoveRho{} of their Gaussian values at every tested $D$ (Table~\ref{tab:radii}).
Using the Gaussian parameters of C16\nobreakdash-2D costs \PlanarLossSixteen{} per dimension at $D=16$, \PlanarLossSixtyFour{} at $D=64$ and \PlanarLossOneTwentyEight{} at $D=128$.
At the tested $D\ge128$ the relative loss is at most $10^{-4}$.
For small $D$ a dimension-specific variant is worthwhile.

For C16\nobreakdash-4D, the local analysis of Section~\ref{sec:optimality} also carries over in floating point.
The Hessian and the searches are costlier than the optimization within the family, so we ran them at four of the seven dimensions of Table~\ref{tab:radii}, $D\in\{16,64,200,768\}$.
For these exact marginals, the family optimum of C16\nobreakdash-4D moves by at most \FiniteMoveRho{} in $a$ and \FiniteMoveGamma{} in $\gamma$.
The Hessian at the best parameters found is again positive definite modulo rotations, with smallest eigenvalue between \FiniteEigLo{} and \FiniteEigHi{}.
Reduced multistart searches with the protocol of Appendix~\ref{app:search} (\FiniteSearchRuns{} runs per $D$) found nothing better.

At small $D$, other configurations come closer to C16\nobreakdash-4D.
At $D=16$, an origin-free configuration has a distortion only \FiniteCompetitorSixteen{} per dimension above that of the family optimum of C16\nobreakdash-4D at this $D$.
All codewords of this configuration have norm above 1.
Of the runs that started from random codebooks, \FiniteBasinSixteen{} end in clusters whose representative lies at a root-mean-square distance less than $0.3$ from the family optimum of C16\nobreakdash-4D at $D=16$, after the best alignment by permutation and orthogonal map that our search found.
We did not test $D<16$.

\begin{table}[t]
\centering
\caption{Best Parameters Found in the Family of C16\nobreakdash-4D for the Exact Marginal at Dimension $D$}
\label{tab:radii}
\small
\begin{threeparttable}
\begin{tabular}{rcccc}
\toprule
$D$ & $a_D$ & $\gamma_D$ & Distortion & Excess \\
\midrule
16 & 1.698580 & 1.207355 & 0.32425272 & \num{9.1e-08} \\
64 & 1.698017 & 1.207794 & 0.33728271 & \num{7.7e-09} \\
128 & 1.697934 & 1.207898 & 0.33942703 & \num{2.0e-09} \\
200 & 1.697904 & 1.207937 & 0.34019708 & \num{8.5e-10} \\
256 & 1.697892 & 1.207953 & 0.34049627 & \num{5.2e-10} \\
768 & 1.697864 & 1.207990 & 0.34120800 & \num{6.0e-11} \\
1536 & 1.697857 & 1.208000 & 0.34138580 & \num{1.6e-11} \\
$\infty$ (Gaussian) & 1.697850 & 1.208010 & 0.34156355 & --- \\
 
\bottomrule
\end{tabular}
\tablenote{Parameters from the 256-node quadrature of Appendix~\ref{app:family}, rounded to six decimals.
The second rule described there gives the same six decimals.
Distortion: distortion per dimension at $(a_D,\gamma_D)$ for the exact marginal.
Excess: excess distortion of the Gaussian parameters over these parameters at the same $D$.
Only the Gaussian row is certified as the minimum over the family (Theorem~\ref{thm:cert-global}); at finite $D$, a lower minimum over the family would only increase the excess.}
\end{threeparttable}
\end{table}

\begin{table}[t]
\centering
\caption{Best Parameters Found in the Family of C16\nobreakdash-2D for the Exact Marginal at Dimension $D$}
\label{tab:planar-params}
\small
\begin{threeparttable}
\begin{tabular}{rccccccc}
\toprule
$D$ & $s_0$ & $s_1$ & $s_2$ & $x$ & $y$ & Distortion & Excess \\
\midrule
16 & $-$0.889784 & 0.939260 & 1.897619 & 1.393667 & 1.138320 & 0.09728921 & \num{7.4e-04} \\
64 & $-$0.891179 & 0.951956 & 1.975351 & 1.431993 & 1.170708 & 0.10498543 & \num{4.2e-05} \\
128 & $-$0.891343 & 0.954140 & 1.989057 & 1.438358 & 1.176112 & 0.10628912 & \num{1.0e-05} \\
200 & $-$0.891396 & 0.954932 & 1.994050 & 1.440645 & 1.178057 & 0.10675981 & \num{4.3e-06} \\
256 & $-$0.891415 & 0.955241 & 1.996000 & 1.441534 & 1.178813 & 0.10694304 & \num{2.6e-06} \\
768 & $-$0.891460 & 0.955978 & 2.000663 & 1.443650 & 1.180612 & 0.10737973 & \num{2.9e-07} \\
1536 & $-$0.891470 & 0.956163 & 2.001834 & 1.444179 & 1.181061 & 0.10748900 & \num{7.2e-08} \\
$\infty$ (Gaussian) & $-$0.891481 & 0.956348 & 2.003005 & 1.444707 & 1.181511 & 0.10759830 & --- \\
 
\bottomrule
\end{tabular}
\tablenote{Parameters from Newton iteration on the family gradient, rounded to six decimals.
Distortion: distortion per dimension at these parameters for the exact marginal.
Excess: excess distortion of the unrounded Gaussian parameters over these parameters at the same $D$.
Only the Gaussian row is certified as the minimum over the family (Theorem~\ref{thm:global-planar}); at finite $D$, a lower minimum over the family would only increase the excess.}
\end{threeparttable}
\end{table}

\subsection{Details of the Distortion Comparison}
\label{sec:distortion-details}
Before the evaluation of Table~\ref{tab:codebooks}, the Lloyd codebooks and the RSLM tables are rotated toward the C16 code by the alignment of Section~\ref{sec:tables}, without rescaling.
This does not change their distortion, and it reduces the variance of the paired differences.

\subsubsection{Paired Comparison With the Published Tables}
The Pag\`es--Printems tables of Section~\ref{sec:tables} are closer to the C16 codes than the RSLM tables (Appendix~\ref{sec:distortion}).
A paired Monte Carlo evaluation puts the four-dimensional table \PpGap{} per dimension above C16\nobreakdash-4D (95\% interval $[\PpGapLo,\PpGapHi]\times10^{-6}$).
By quadrature, the planar table is \PpPlanarGap{} per dimension above C16\nobreakdash-2D.

\subsubsection{The Published Two-Bit Value of BlockQuant}
\label{sec:bq-value}
BlockQuant reports Gaussian-limit distortions of its codebooks.
It obtains them by Lloyd optimization for $N(0,I_p)$ and calls them near-minimum values~\cite[Appendix~H.1]{ann2026blocksphere}.
For $p=2$ at two bits per dimension, that is, for sixteen points in the plane, the reported value is $\BqPubTwo$ (marked $\dagger$ in Table~\ref{tab:codebooks}).
This is \BqPubTwoGap{} below the certified distortion of C16\nobreakdash-2D (Theorem~\ref{thm:cert-planar}).
Section~\ref{sec:conjecture} explains why the reported value contradicts no theorem of this paper and what it would mean for Conjecture~\ref{conj:global}.

We could not reproduce the value.
BlockQuant lists no codebook, and its supplementary code does not show how the value was computed.
No planar sixteen-point codebook whose Gaussian distortion we evaluated lies below C16\nobreakdash-2D.
The closest ones are our Lloyd codebook, which is \LloydTwoExcessCb{} above C16\nobreakdash-2D (Appendix~\ref{sec:distortion}), and the Pag\`es--Printems table, which is \PpPlanarGap{} above it.
None of the \PlanarSearchRuns{} runs of Observation~\ref{obs:planar} ended below C16\nobreakdash-2D.

We see two possible causes for the reported value.
An estimate from a finite sample has a sampling error.
At a finite dimension, the distortion is smaller than in the Gaussian limit: the optimum of the C16\nobreakdash-2D family at $D=1536$ lies \BqPubTwoGapFinite{} above the reported value (Table~\ref{tab:planar-params}).
We therefore do not use the published two-bit value in our comparisons.

\clearpage
\section*{Acknowledgment}
\textbf{Use of generative AI.} Claude models of Anthropic (Claude Opus~5.5, Claude Fable~5.1 and Claude Fable~5.2), through Claude Code, proposed the proof strategies, drafted the proofs in Sections~\ref{sec:triangle} and~\ref{sec:optimality} and in the appendixes, wrote the programs, and drafted the text of all sections.
GPT models of OpenAI, through Codex, were used in early discussions of the problem (GPT-6 Astra) and to review the proofs and the programs (GPT-6.2 Astra).
The first author selected the problems, chose the proof strategies among the candidates, directed the work, decided which results to claim, and revised the paper.
The second author checked and revised the paper.
The authors take full responsibility for the content.

\bibliographystyle{IEEEtran}
\bibliography{refs}

\end{document}